\documentclass[a4paper,fleqn]{cas-sc}

\usepackage[authoryear]{natbib}

\def\tsc#1{\csdef{#1}{\textsc{\lowercase{#1}}\xspace}}
\tsc{WGM}
\tsc{QE}
\usepackage{algorithm}
\usepackage{algpseudocode}
\usepackage{tabularx,booktabs}
\usepackage{siunitx}
\newcolumntype{Y}{>{\raggedright\arraybackslash}X}

\usepackage{float}
\usepackage{capt-of}
\usepackage{graphicx}
\usepackage[section]{placeins} 

\usepackage{microtype}
\usepackage{lineno}
\usepackage{tikz}
\usepackage{xcolor}
\usetikzlibrary{shapes.geometric,arrows.meta,positioning,calc,backgrounds,fit}
\usepackage{draftwatermark}
\SetWatermarkText{Preprint not peer-reviewed}
\SetWatermarkScale{0.47}      
\SetWatermarkColor[gray]{0.93} 

\usepackage{hyperref}
\usepackage[nameinlink,capitalize]{cleveref}

\makeatletter
\AtBeginDocument{%
  \renewenvironment{figure}[1][]%
    {\par\medskip\noindent\begin{minipage}{\linewidth}\def\@captype{figure}}%
    {\end{minipage}\par\medskip}%
  \renewenvironment{table}[1][]%
    {\par\medskip\noindent\begin{minipage}{\linewidth}\def\@captype{table}}%
    {\end{minipage}\par\medskip}%
}
\makeatother

\begin{document}
\let\WriteBookmarks\relax
\renewcommand{\topfraction}{0.9}
\renewcommand{\bottomfraction}{0.8}
\renewcommand{\textfraction}{0.07}
\renewcommand{\floatpagefraction}{0.75}
\setcounter{topnumber}{3}
\setcounter{bottomnumber}{2}
\setcounter{totalnumber}{5}

\shorttitle{In situ ML framework to accelerate transient flow simulations}    

\shortauthors{B. Madiega et~al.}

\title [mode = title]{In situ machine-learned initial guess for accelerating transient incompressible flow solvers}  



%

\author[ulaval]{Blaise Madiega} [orcid=0009-0008-1342-612X]


\fnmark[1]




\credit{Writing (original draft), Visualization, Validation, Software, Methodology, Investigation, 
Formal analysis, Data curation, Conceptualization, Writing (review and editing)}

\affiliation[ulaval]{organization={Mechanical Engineering, Université Laval},
            state={Québec},
            country={Canada}}
\author[vcdc]{Pierre-Olivier Descoteaux}

\fnmark[2]

\credit{Writing (review and editing), Methodology, Formal analysis, Investigation}

\affiliation[vcdc]{organization={Tensoris Inc.},
            state={Québec},
            country={Canada}}
\author[vcdc]{Alexandre Vachon}

\fnmark[3]

\credit{Writing (review and editing), Supervision, Methodology, Formal analysis, Investigation, Software, Funding acquisition}

\author[ulaval]{Mathieu Olivier}[orcid=0000-0001-5826-8147]

\fnmark[4]

\cormark[1]
\cortext[1]{Corresponding author}

\ead{mathieu.olivier@gmc.ulaval.ca}

\credit{Writing (review and editing), Supervision, Methodology, Formal analysis, Investigation, Software, Funding acquisition}



\begin{abstract}
Most transient incompressible flow solvers initialize each time step from the converged fields of the previous one, even though this starting state governs the number of outer iterations needed to converge. This study introduces a framework that embeds a cell-level neural network directly inside the pressure-velocity coupling loop of a finite-volume solver to predict pressure and velocity increments in situ, avoiding precursor simulations and offline training datasets. A residual-based safeguard accepts a prediction only when initial continuity and momentum residuals do not degrade beyond prescribed thresholds, while model training is distributed across MPI ranks. Through a diagnostic upper-bound analysis, we show that achievable speedup results primarily from reducing outer iterations, provided the face flux, including its Rhie-Chow contribution, is initialized consistently. Evaluation is carried out on laminar two- and three-dimensional cylinder flows at Courant numbers from $1$ to $10$, reporting classical speedup, effective speedup (accounting for all machine learning overheads), and a training amortization factor. Across these configurations, the proposed method reduces outer iterations by up to $88\%$ in 2D and $66\%$ in 3D, achieving effective speedups of up to $5\times$ and $3\times$ while recovering its training cost within less than one vortex-shedding cycle on the largest meshes. Gains hold across Reynolds numbers from $50$ to $150$, under non-stationary inflows via online adaptation, and in parallel runs without altering the converged solution. Classical speedup alone, however, can overestimate the net practical gain by more than a factor of two.
\end{abstract}


\maketitle

\section{Introduction}
\label{sec:intro}
\subsection*{Motivation and background}
In incompressible flow solvers based on projection methods, each time step requires the solution of a coupled and non-linear system for the velocity and pressure fields. The widely used PIMPLE algorithm, implemented in OpenFOAM \citep{Weller1998, OF}, combines the PISO (Pressure-Implicit with Splitting of Operators, \cite{Issa1986}) and SIMPLE (Semi-Implicit Method for Pressure-Linked Equations, \cite{Patankar1972}) methods. It resolves pressure-velocity coupling through an outer loop of non-linear corrector iterations, in which the momentum equations are solved first, followed by one or more large, sparse, symmetric linear systems for the pressure. This pressure solve typically dominates the cost of each iteration, accounting for more than 60\% of the time per iteration in SIMPLE-type solvers \citep{Piscaglia2023} and for up to 80\% of the total computational time in incompressible flow simulations \citep{Caron2024}. The cost of a time step is thus governed by two factors: the cost per outer iteration and the number of outer iterations required for convergence.

The second factor depends directly on the starting point of the time step. The closer the initial velocity and pressure fields are to the converged state, the fewer outer iterations are required. Inner linear solvers, such as algebraic multigrid (AMG, \cite{Stuben2001}; implemented as GAMG in OpenFOAM) and preconditioned conjugate gradient (PCG, \cite{Hestenes1952}), are sensitive to their initial guess. A more accurate starting state can therefore reduce both the number of outer iterations and the inner linear iterations performed within each step. In practice, however, most production CFD codes simply initialize each time step with the converged fields of the previous one. Such zeroth-order temporal extrapolation discards the transient history of the flow and slows convergence, particularly in highly unsteady simulations or at high Courant numbers \citep{Ferziger2020}.

\subsection*{Limitations of existing approaches}
Several classical techniques have been proposed to improve upon zeroth-order initialization, falling broadly into three families: polynomial extrapolation, subspace projection, and Krylov subspace recycling. Polynomial extrapolation projects fields forward in time from recent solutions, although high-order variants are prone to error amplification and spurious oscillations at large time steps \citep{Austin2021}. Stabilized variants based on least-square fitting or sparse mock-Chebyshev sampling remove this instability without inter-process communication, yet their effectiveness drops markedly as the time step $\Delta t$ approaches the Courant number limit \citep{Austin2021}. In segregated algorithms such as PISO and PIMPLE, pressure oscillations across consecutive correctors within a time step pose an additional challenge. \cite{Ye2020} addressed this behavior with Weighted Group Extrapolation (WGE), grouping pressure fields across correctors into separate lanes and reducing runtime by up to 61.3\%. Nevertheless, WGE remains a purely algebraic combination of past pressure solutions; it incorporates no governing flow physics and does not adapt to the Courant number, so its accuracy still degrades at large time steps, much like Lagrange extrapolation \citep{Austin2021}.

Subspace projection methods, introduced for incompressible flow spectral solvers by \cite{Fischer1998} and later extended through Proper Orthogonal Decomposition (POD) and Galerkin reduced-order models \citep{Markovinovic2006, TromeurDervout2006}, project the pressure system onto an orthogonalized basis of past solutions so that the initial residuals never exceed that of the previous step. These theoretical guarantees, however, carry substantial overhead: storing $L$ solution vectors of size $m$ requires $\mathcal{O}(mL)$ memory, periodic basis restarts cause iteration spikes, and distributed inner products introduce global MPI reductions at each linear solve. Moreover, projection quality deteriorates at large $\Delta t$ as the true solution departs from the linear span of recent snapshots \citep{Fischer1998}. Comparing both families, \cite{Austin2021} found stabilized polynomial extrapolation to be generally competitive with subspace projection at half the memory cost and without global MPI reductions.

Krylov subspace recycling follows a complementary strategy by retaining recurring search spaces across successive solves to deflate slow-converging eigenspaces rather than reducing the initial residuals $r_0$ \citep{Parks2006, Amritkar2015}, though it still requires storing dozens of high-dimensional Krylov vectors. Beyond their individual drawbacks, these classical techniques share two fundamental limitations: first, they typically target single linear systems in isolation rather than predicting the full velocity-pressure state at the start of the outer non-linear loop, second, they rely on linear combinations of past snapshots, which cannot capture non-linear flow evolution at high Courant numbers.

\subsection*{Machine learning paradigms for solver acceleration}
Machine learning provides non-linear predictors capable of overcoming these limitations and has been applied across CFD, from learned discretizations to reduced-order and turbulence modeling \citep{Brunton2020, Vinuesa2022, Kochkov2021}. Among methods aimed at accelerating the solver itself, two paradigms predominate. The first replaces the iterative solver with an end-to-end neural surrogate, such as Fluid Net \citep{Tompson2017}, graph and convolutional Poisson solvers \citep{Xiao2020, Chen2022}, or neural operators \citep{Lu2021}. While these surrogates deliver fast inference, they often generalize poorly to unseen flow regimes or complex geometries \citep{Vinuesa2022} and do not strictly enforce mass and momentum conservation. Intermediate strategies alternate between surrogate steps and CFD solver corrections to control error accumulation, as in RePIT \citep{Jeon2024} and XRePIT \citep{Baral2026}. Although XRePIT achieves speedup up to $2.91\times$ on a three-dimensional buoyancy-driven flow with relative $L_2$ errors of order $10^{-3}$, steps advanced solely by the surrogate are not converged by the solver, allowing, by construction, trajectory drift within the residual tolerance.

The second paradigm, adopted in the present study, avoids trajectory drift by keeping the CFD solver in control of the final solution, while machine learning supplies an improved initial guess. Because every time step iterates to the same solver tolerance, discrete conservation properties, spatial discretization, and the converged solution remain unchanged. Neural preconditioners and hybrid relaxation solvers follow a similar philosophy of accelerating rather than replacing iterative linear solvers \citep{Li2023, Lan2024, Zhang2024, Ajuria2022}. For learned initial guesses, reported gains vary widely with solver choice and problem scale. On two-dimensional buoyant plumes, a cell-level multilayer perceptron (MLP) accelerated up the first pressure corrector by a mean factor of $3$ with Gauss-Seidel, but only $1.25$ with GAMG, excluding inference overhead \citep{Caron2024}. For a two-dimensional laminar cylinder, DLpisoFoam reported up to an eightfold runtime reduction \citep{Sousa2024}. A later variant predicting the pressure increment cut pressure-correction iterations by up to 20\% \citep{Sousa2026}. Related warm-start strategies instead initialize the flow field once at $t = 0$. Using this approach, the DoMINO neural operator \citep{Ranade2025} halved the time to reach statistical stationarity in automotive aerodynamics at industrial scales up to $17$ million cells \citep{Sharpe2025}.

\subsection*{The cost-benefit paradox and in situ learning}
The claimed performance gains may not always represent the real costs of the learning process. Often, reported performance measures only inference time, neglecting data generation and offline training costs. RePIT framework illustrates how much this omission can matter: its acceleration factor falls from 11 to 1.9, a nearly sixfold reduction, once the time spent updating the network is taken into account \citep{Jeon2024}. In high-performance computing (HPC), an acceleration technique yields a net benefit only if the total wall-clock time, including precursor simulations, dataset extraction, GPU training, and online inference, remains strictly lower than that of the baseline solver. Offline supervised approaches can struggle to meet this condition because building a representative training dataset may require several full-scale precursor CFD simulations and offline training may take days of compute time.

Offline training also tends to produce over-specialized models, valid only for the flow regimes, boundary conditions, or grid topologies represented in the training set. Even large operator networks such as DoMINO depend on extensive training data, for instance, the 500-geometry Driv\-Aer\-ML corpus \citep{Sharpe2025}, whose generation required hundreds of precursor simulations. This combination of high preparation costs and limited transferability leads to a cost-benefit paradox, in which a method intended to accelerate the simulation may lengthen the overall workflow once the preparation of the model is counted. The paradox is most acute in design studies, where geometries and operating conditions change continuously.

In situ learning resolves this paradox by training and querying the network directly during the simulation on solver-generated fields, eliminating offline dataset storage and ensuring that the model adapts to the exact flow being solved. Infrastructures such as SmartSim \citep{Balin2023, Partee2022, Maric2025} and large-scale reinforcement learning couplings \citep{Kurz2022} have demonstrated the feasibility of distributed in-memory solver-ML coupling on HPC architectures, though primarily for turbulence modeling rather than solver acceleration.

Taken together, this review points to three requirements for an effective initial guess predictor in transient iterative solvers: (i) capturing non-linear flow evolution at high Courant numbers, (ii) avoiding offline data generation and training so that all learning costs are amortized within the target simulation, and (iii) maintaining low memory, interface Python (ML)-C++ (CFD solver) and communication overheads relative to the solver. In addition, without a diagnostic reference for the maximum outer-loop acceleration attainable in projection solvers such as PIMPLE and the role of face-flux consistency, it remains unclear how closely an initial guess predictor can approach practical speedup upper-bounds. This raises a central question: can an in situ machine learning framework meet these requirements, preserve convergence robustness, and deliver a genuine net wall-clock speedup ? 

\subsection*{Contributions}
To address these challenges, we introduce \texttt{DeepLPIMPLE}, a framework that embeds in situ neural network training and inference directly inside the PIMPLE loop of a finite-volume CFD solver (OpenFOAM). At each time step, a local, cell-level MLP, trained with a composite loss function incorporating PDE residuals, predicts the pressure and velocity increments $\delta p = p^{n} - p^{n-1}$ and $\delta\mathbf{u} = \mathbf{u}^{n} - \mathbf{u}^{n-1}$ from solver-generated features. Table~\ref{tab:comparison_ml_cfd} positions \texttt{DeepLPIMPLE} relative to existing ML-CFD approaches along five capability axes.

We focus on transient laminar flows, which provide a controlled benchmark free of turbulence closure coupling to isolate the impact of initial guess accuracy and face-flux consistency on the outer PIMPLE loop, leaving turbulent extensions for future work. The main contributions of this work are as follows:

\begin{enumerate}
    \item \textbf{A fully in situ ML-CFD framework for the PIMPLE algorithm with a residual-based safeguard.} The network is trained and queried inside the solver during execution, eliminating precursor simulations and offline datasets. To protect convergence against inaccurate predictions, a prediction is accepted only if its initial continuity and momentum residuals do not exceed those of the standard PIMPLE initialization scaled by prescribed safety factors, falling back to the standard guess otherwise. Network updates are synchronized across MPI ranks via data-parallel gradient averaging, leaving the solver's domain decomposition unchanged.
    
    \item \textbf{A diagnostic upper-bound analysis of outer-loop acceleration.}
    We conduct a diagnostic upper-bound analysis to establish a practical ceiling on outer-loop acceleration under nearly ideal initialization and to isolate the role of face-flux consistency. This analysis shows that accurate cell-centered velocity and pressure predictions alone are insufficient unless the face flux, including its Rhie-Chow correction \citep{Rhie1983}, is initialized consistently. Accordingly, \texttt{DeepLPIMPLE} transports this contribution from the previous converged time step via a deferred correction applied solely to initialize the face flux from the previous fields, with its isolated impact quantified under fixed baseline solver settings.

    \item \textbf{A net cost-benefit assessment accounting for all machine learning overheads.}
    To address incomplete runtime reporting in prior studies, performance is assessed using three complementary metrics: the classical speedup $S$ (baseline solver time only, enabling direct comparison with prior literature), the effective speedup $S_{\mathrm{eff}}$ (including data sampling, training, and inference overheads), and the training amortization factor $F$ (ratio of cumulative training cost to cumulative solver compute savings).
    
    \item \textbf{Validation and parallel scalability on two- and three-dimensional laminar benchmarks.} The framework is evaluated on a 2D circular cylinder ($Re \in [50, 150]$, three mesh resolutions) and a 3D circular cylinder ($Re = 300$, mode~B wake transition \citep{Williamson1996, Williamson1996b}), across Courant numbers from $1$ to $10$, including non-stationary inflow tests and a strong-scaling MPI study. \texttt{DeepLPIMPLE} achieves effective speedup $S_{\mathrm{eff}}$ of up to $5\times$ in 2D and $3\times$ in 3D while preserving the converged fields and solver tolerances, confirming that classical speedup alone can overestimate net practical gains by more than a factor of two.
\end{enumerate}
\begin{table}
\centering
\small
\caption{Comparison of existing ML-CFD approaches with the proposed \texttt{DeepLPIMPLE} framework. PISO/PIMPLE: used within a pressure-velocity coupling algorithm; In situ: trained during the CFD simulation; PDE loss: PDE residuals included in the training loss; Initial guess: the prediction initializes the solver, which computes the solution; Converged solution: every time step is converged by the solver so that the trajectory does not drift from the numerical solution. $\checkmark$: yes; $\blacktriangle$: partial; $\times$: no; n/a: not applicable, the criterion presupposes a component that the approach does not use.}
\label{tab:comparison_ml_cfd}
\setlength{\tabcolsep}{3pt}
\footnotesize

\begin{tabularx}{\textwidth}{@{}>{\raggedright\arraybackslash}p{4.5cm}*{5}{>{\centering\arraybackslash}X}@{}}
\toprule
\textbf{Approach} &
\textbf{PISO/\allowbreak PIMPLE} &
\textbf{In situ} &
\textbf{PDE loss} &
\textbf{Initial guess} &
\textbf{Converged}\newline\textbf{solution} \\
\midrule
Neural surrogates \citep{Tompson2017} & $\times$ & $\times$ & $\blacktriangle$ & n/a & $\times$ \\
RANS/LES ML closures \citep{Brunton2020, Kurz2022} & n/a & $\blacktriangle$ & $\times$ & n/a & n/a \\
PINNs \citep{Raissi2019} & $\times$ & n/a & $\checkmark$ & n/a & n/a \\
DLpisoFoam \citep{Sousa2024} & $\checkmark$ & $\times$ & $\times$ & $\checkmark$ & $\blacktriangle$ \\
DLpisoFoam \citep{Sousa2026} & $\checkmark$ & $\times$ & $\times$ & $\checkmark$ & $\checkmark$ \\
XRePIT \citep{Baral2026} & $\checkmark$ & $\checkmark$ & $\times$ & $\times$ & $\blacktriangle$ \\
\midrule
\textbf{\texttt{DeepLPIMPLE}} (this work) & $\checkmark$ & $\checkmark$ & $\checkmark$ & $\checkmark$ & $\checkmark$ \\
\bottomrule
\end{tabularx}
\end{table}
The remainder of the paper is organized as follows. \Cref{sec:method} presents the PIMPLE algorithm and the DeepLPIMPLE framework. \Cref{sec:setup} describes the two test cases and validation. \Cref{sec:results} reports speedup, training cost amortization, and parallel scalability results. \Cref{sec:discussion} discusses key findings, compares them with prior work, and outlines current limitations.

\section{Methodology}
\label{sec:method}
\subsection{Pressure-velocity coupling in PIMPLE}
\label{sec:method:pimple}
We consider the incompressible Navier-Stokes equations,
\begin{equation}
\label{eq:NS_momentum}
\frac{\partial \mathbf{u}}{\partial t} + \nabla \cdot (\mathbf{u} \otimes \mathbf{u}) = -\nabla p + \nu \nabla^2\mathbf{u},
\end{equation}
\begin{equation}
\label{eq:NS_continuity}
\nabla \cdot \mathbf{u} = 0,
\end{equation}
where $\mathbf{u}$ is the velocity field, $p$ the kinematic pressure field and $\nu$ the kinematic viscosity.

Once~\cref{eq:NS_momentum} is discretized on a collocated finite-volume mesh, with the convective term linearized using the most recent face fluxes, the momentum equation can be written in the semi-discrete form
\begin{equation}
    \label{eq:momentum_matrix}
    A \mathbf{u} = \mathbf{H}(\mathbf{u}) - \nabla p
\end{equation}
where $A$ is the diagonal part of the momentum matrix and $\mathbf{H} (\mathbf{u}) = \mathbf{b} - A_N \mathbf{u}_N$ gathers the off-diagonal contributions $A_N \mathbf{u}_N$ of the neighboring cells together with the source and transient terms contained in $\mathbf{b}$ \citep{Ferziger2020}. 

The PIMPLE algorithm, implemented in the \texttt{pimpleFoam} solver of OpenFOAM~\citep{OF}, combines the predictor-corrector strategy of PISO \citep{Issa1986} with the under-relaxed outer iterations of SIMPLE \citep{Patankar1972}. This combination allows stable time integration at Courant number $\mathrm{Co} = |\mathbf{u}|\, \Delta t/ \Delta x$ larger than unity. The algorithm is organized as a two-level iterative procedure. The outer (PIMPLE) loop handles the non-linearity of the convective term by reassembling and solving the momentum system at each outer iteration $k = 1, \dots , N_{\mathrm{outer}}$. The assembled matrix is first under-relaxed implicitly with a factor $\alpha_{\mathbf{u}}$, which increases its diagonal coefficients, and the momentum predictor then solves the full linearized system implicitly,
\begin{equation}
    \label{eq:momentum_predictor}
    A \mathbf{u}^{*} = \mathbf{H}\bigl(\mathbf{u}^{*}\bigr) - \nabla p^{(k-1)},
\end{equation}
to obtain a predicted velocity $\mathbf{u}^{*}$ that does not yet satisfy continuity. Within each outer iteration, an inner (PISO) loop of $N_{\mathrm{corr}}$ pressure corrections then enforces mass conservation. At each corrector $l = 1, \dots, N_{\mathrm{corr}}$, the operator $\mathbf{H}$ is re-evaluated with the most recent velocity $\mathbf{u}^{(k,l-1)}$, with $\mathbf{u}^{(k,0)} = \mathbf{u}^{*}$, and the pressure is obtained from the Poisson equation
\begin{equation}
    \label{eq:pressure_poisson}
    \nabla \cdot \left( \frac{1}{A} \nabla p^{(k,l)} \right) = \nabla \cdot \left [ \frac{\mathbf{H} \bigl (\mathbf{u}^{(k,l-1)}\bigr)}{A} \right]
\end{equation}
where $(k, l)$ indexes the $l$-th PISO corrector within the $k$-th outer iteration. The face fluxes are then corrected to satisfy discrete continuity,
\begin{equation}
    \label{eq:flux_corrector}
    \phi_f = \mathbf{S}_f \cdot \left ( \frac{\mathbf{H} (\mathbf{u}^{(k,l-1)})}{A} \right)_{f} - \left( \frac{|\mathbf{S}_f|}{A} \right)_{f} \nabla_{n} p_f^{(k,l)},
\end{equation}
where $\mathbf{S}_f$ is the face-area vector, the subscript $f$ denotes interpolation to the cell faces, and $\nabla_n$ is the face-normal gradient. The pressure is subsequently under-relaxed explicitly with respect to its value at the start of the outer iteration, $p^{(k,l)} \leftarrow \alpha_p\, p^{(k,l)} + (1-\alpha_p)\, p^{(k-1)}$, and the relaxed pressure is used to correct the cell-centered velocity,
\begin{equation}
    \label{eq:momentum_corrector}
    \mathbf{u}^{(k,l)} = \frac{\mathbf{H} \bigl(\mathbf{u}^{(k,l-1)}\bigr)}{A} - \frac{1}{A} \nabla p^{(k,l)}.
\end{equation}
This sequence follows the implementation of the \texttt{pimpleFoam} solver \citep{OF}. The outer loop stops when the residuals of both the velocity and the pressure equations fall below prescribed tolerances $\varepsilon_{\mathbf{u}}$ and $\varepsilon_p$, or when $k = N_{\mathrm{outer}}$. \Cref{alg:pimple} summarizes the complete procedure.
\begin{algorithm}
\caption{PIMPLE algorithm for transient incompressible flows}
\label{alg:pimple}
\begin{algorithmic}[1]
\State \textbf{Input:} $\mathbf{u}^{n-1}, \; p^{n-1}, \; \phi_f^{n-1}$; \quad
                        $\varepsilon_{\mathbf{u}}, \; \varepsilon_p$; \quad
                        $N_{\mathrm{outer}}, \; N_{\mathrm{corr}}$; \quad
                        $\alpha_p, \; \alpha_{\mathbf{u}}$
\Statex
\While{$t < t_{\mathrm{end}}$} \Comment{Time loop}
    \State $t \leftarrow t + \Delta t$
    \State Initialize: \; $\mathbf{u}^{(0)} \leftarrow \mathbf{u}^{n-1}, \; p^{(0)} \leftarrow p^{n-1}, \; \phi_f^{(0)} \leftarrow \phi_f^{n-1}$ \hfill $\triangleright$ \textit{Initial guess}
    \Statex
    \For{$k=1$ to $N_{\mathrm{outer}}$} \Comment{PIMPLE outer loop}
    \State Assemble momentum matrix $A$ with $\phi_f^{(k-1)}$; under-relax with $\alpha_{\mathbf{u}}$
    \State \textbf{Momentum predictor:} \; solve implicitly for $\mathbf{u}^{*}$
    \Statex \hspace{3.5em}
    $A \mathbf{u}^{*} = \mathbf{H} (\mathbf{u}^{*}) - \nabla p^{(k-1)}$
    \State $\mathbf{u}^{(k,0)} \leftarrow \mathbf{u}^{*}$
    \Statex
    \For{$l = 1$ to $N_{\mathrm{corr}}$} \Comment{PISO inner loop}
    \State \textbf{Pressure equation:} \; solve for $p^{(k,l)}$
    \Statex \hspace{5.5em}
    $\displaystyle \nabla \cdot \Bigl(\frac{1}{A} \nabla p^{(k,l)} \Bigr) = \nabla \cdot \Bigl[ \frac{\mathbf{H} (\mathbf{u}^{(k,l-1)})}{A} \Bigr]$
    \State \textbf{Flux correction:}
    \Statex \hspace{5.5em}
    $\displaystyle \phi_f^{(k,l)} \leftarrow \mathbf{S}_f \cdot \Bigl ( \frac{\mathbf{H} (\mathbf{u}^{(k,l-1)})}{A} \Bigr)_f \; - \;  \Bigl( \frac{|\mathbf{S}_f|}{A} \Bigr)_f \nabla_{n} p_f^{(k,l)}$
    \State $p^{(k,l)} \leftarrow \alpha_p\, p^{(k,l)} + (1-\alpha_p)\, p^{(k-1)}$ \hfill $\triangleright$ Relax pressure
    \State \textbf{Momentum correction:}
    \Statex \hspace{5.5em}
    $\displaystyle \mathbf{u}^{(k,l)} \leftarrow \frac{\mathbf{H} (\mathbf{u}^{(k,l-1)})}{A} \; - \; \frac{1}{A} \nabla p^{(k,l)}$
    \EndFor
    \Statex
    \State $\mathbf{u}^{(k)} \leftarrow \mathbf{u}^{(k,N_\mathrm{corr})}$, \; $p^{(k)} \leftarrow p^{(k,N_\mathrm{corr})}$, \; $\phi_f^{(k)} \leftarrow \phi_f^{(k,N_\mathrm{corr})}$
    \Statex
    \State \textbf{if}\; $||r_{\mathbf{u}}^{(k)}|| < \varepsilon_{\mathbf{u}}$ \; \textbf{and} \; $||r_{p}^{(k)}|| < \varepsilon_p$ \textbf{then break} \hfill $\triangleright$ Converged
    \EndFor
    \Statex
    \State $\mathbf{u}^{n} \leftarrow \mathbf{u}^{(k)}$, \; $p^{n} \leftarrow p^{(k)}$, \; $\phi_f^{n} \leftarrow \phi_f^{(k)}$ \hfill $\triangleright$ Store converged fields
\EndWhile
\Statex
\State \textbf{Output:}\; $\mathbf{u}^{n}, \; p^{n}, \; \phi_f^{n}$ for all $n$.
\end{algorithmic}
\end{algorithm}

The initialization in line~4 of~\cref{alg:pimple} is the starting point of this work. The standard choice \begin{equation}
    \label{eq:naive_guess}
    p^{(0)} = p^{n-1},
    \qquad
    \mathbf{u}^{(0)}  = \mathbf{u}^{n-1},
    \qquad
    \phi_f^{(0)}  = \phi_f^{n-1},
\end{equation}
amounts to a zeroth-order temporal extrapolation, which ignores the recent evolution of the flow. This choice is adequate at low Courant numbers, where the solution changes little between consecutive time steps, but it becomes increasingly inaccurate as $\mathrm{Co}$ increases, since the solution, especially the pressure, can then change substantially over a single time step. The consequence for the pressure solver follows directly from the definition of the residual. Let the discrete pressure equation be written as $\mathcal{L}\,p = s$, where $\mathcal{L}$ and $s$ are the discrete counterparts of the left- and right-hand sides of \cref{eq:pressure_poisson}. Denoting by $\hat{p}$ its exact solution, the initial residual obtained with the guess $p^{n-1}$ reads
\begin{equation}
    \label{eq:initial_residual}
    r_p^{(0)} = s - \mathcal{L}\, p^{n-1} = \mathcal{L}\,\bigl(\hat{p} - p^{n-1}\bigr).
\end{equation}
The initial residual is thus the image, through the pressure operator, of the error of the initial guess. Since $\mathcal{L}$ is non-singular once the pressure level is fixed by a boundary condition or a reference value, this residual vanishes only when the guess coincides with the solution, and a larger error generally produces a larger residual. A large initial residual therefore could increase the number of outer iterations needed to converge, and possibly the number of iterations of each pressure solve, performed here with the GAMG solver. Since every outer iteration repeats the assembly and solution of the momentum system and the full set of pressure corrections, the number of outer iterations largely sets the computational cost of a time step, as confirmed by the decomposition of~\cref{sec:results:bounds}.

A more accurate initial guess is therefore expected to reduce the overall solver cost, provided that the cost of producing this guess remains small compared with the savings it generates. This cost-benefit condition is the central design constraint of the \texttt{DeepLPIMPLE} framework presented in \cref{sec:method:framework}.

\subsection{DeepLPIMPLE framework}
\label{sec:method:framework}
The DeepLPIMPLE framework (\cref{fig:concept}) replaces the zeroth-order initialization in the PIMPLE algorithm (\cref{alg:pimple}) with a learned prediction of the field increments between consecutive time steps. Instead of setting $p^{(0)} = p^{n-1}$, the initial pressure is constructed as
\begin{equation}
    \label{eq:ml_guess_p}
    p^{(0)} = p^{n-1} + \widetilde{\Delta p}_{\theta},
\end{equation}
where $\widetilde{\Delta p}_{\theta}$ is the pressure increment predicted by a MLP with trainable parameters $\theta$. The velocity and the face flux are initialized consistently,
\begin{equation}
    \label{eq:ml_guess_u}
    \mathbf{u}^{(0)} = \mathbf{u}^{n-1} + \widetilde{\Delta \mathbf{u}}_{\theta},
    \qquad
    \phi_f^{(0)} = \mathcal{F}\bigl(\mathbf{u}^{(0)}\bigr) + \delta\phi_f,
\end{equation}
where $\mathcal{F}$ denotes the face-flux interpolation operator, implemented in OpenFOAM by the \texttt{fvc::flux} function, and $\delta\phi_f$ is a deferred correction defined in \cref{sec:method:flux}.

\definecolor{p1h}{HTML}{1976D2}\definecolor{p1f}{HTML}{E3F2FD}
\definecolor{p2h}{HTML}{F57C00}\definecolor{p2f}{HTML}{FFF3E0}
\definecolor{p3h}{HTML}{2E7D32}\definecolor{p3f}{HTML}{E8F5E9}
\definecolor{gate}{HTML}{FFE082}
\begin{figure}
\centering
\resizebox{0.97\linewidth}{!}{%
\begin{tikzpicture}[font=\large,
  box/.style={draw=#1, line width=0.8pt, fill=white, rounded corners=1.5mm,
    align=flush center, text width=4.4cm, minimum height=10mm, inner sep=3pt},
  buf/.style={draw=#1, line width=0.8pt, fill=#1!18, cylinder, shape border rotate=90,
    aspect=0.25, align=center, minimum width=2.4cm, minimum height=2.5cm, font=\footnotesize},
  arr/.style={-{Stealth[length=2mm]}, line width=0.7pt, draw=black!70},
  lane/.style={fill=#1, draw=#1!60!gray, line width=0.6pt, rounded corners=2mm},
  head/.style={fill=#1, rounded corners=2mm},
  lbl/.style={font=\footnotesize\bfseries}]

\coordinate (G1) at (5.65,0); \coordinate (G2) at (11.55,0); \coordinate (R) at (23.0,0);
\draw[lane=p1f] (0,0) rectangle (5.4,-19);
\draw[lane=p2f] (5.9,0) rectangle (11.3,-19);
\draw[lane=p3f] (11.8,0) rectangle (23.4,-19);
\fill[head=p1h] (0,0) rectangle (5.4,-1);
\fill[head=p2h] (5.9,0) rectangle (11.3,-1);
\fill[head=p3h] (11.8,0) rectangle (23.4,-1);
\node[white, font=\normalsize\bfseries] at (2.7,-0.5) {Phase 1: Data collection};
\node[white, font=\normalsize\bfseries] at (8.6,-0.5) {Phase 2: Warm-up training};
\node[white, font=\normalsize\bfseries] at (17.6,-0.5) {Phase 3: Online prediction and training};
\node[box=p1h] (a1) at (2.7,-2.4) {Run baseline PIMPLE (no ML)\\for the first $K$ cycles\\$(t_s \le t<t_{\mathrm{warm}})$};
\node[box=p1h, below=14mm of a1] (a2) {Store converged fields\\$p^{n},\ \mathbf{u}^{n}$};
\node[box=p1h, below=14mm of a2] (a3) {Build training pairs $(\mathbf{x}^{n},\mathbf{y}^{n})$\\$\mathbf{y}^{n}=(\Delta p^{n},\Delta\mathbf{u}^{n})$};
\node[buf=p1h, below=14mm of a3] (a4) {\textbf{Replay buffer}\\Fixed capacity};
\draw[arr] (a1) -- (a2); \draw[arr] (a2) -- (a3); \draw[arr] (a3) -- (a4);
\node[box=p2h] (b1) at (8.6,-2.2) {Buffer contains $K$ cycles};
\node[box=p2h, below=14mm of b1] (b2) {Normalize inputs and targets\\(zero mean, unit variance)};
\node[box=p2h, below=14mm of b2] (b3) {Pre-train compact MLP\\on $(\mathbf{x}^{n},\mathbf{y}^{n})$};
\node[box=p2h, below=14mm of b3] (b4) {Initial parameters $\theta_{0}$\\and normalization statistics};
\node[box=p2h, below=14mm of b4] (b5) {Pass model and statistics\\to the online phase};
\foreach \i/\j in {b1/b2,b2/b3,b3/b4,b4/b5} \draw[arr] (\i) -- (\j);
\node[font=\large, text=p3h] (t3) at (17.3,-1.35) {For each time step $t>t_{\mathrm{warm}}$};
\node[box=p3h, text width=4.8cm] (c1) at (17.3,-2.55) {Predict increments $\widetilde{\Delta p}_{\theta},\ \widetilde{\Delta\mathbf{u}}_{\theta}$\\at every cell};
\node[box=p3h, text width=4.8cm, below=5mm of c1] (c2) {Assemble initial guess\\$p^{(0)}=p^{n-1}+\widetilde{\Delta p}_{\theta}$,\quad $\mathbf{u}^{(0)}=\mathbf{u}^{n-1}+\widetilde{\Delta\mathbf{u}}_{\theta}$};
\node[box=p3h, text width=4.8cm, below=5mm of c2] (c3) {Flux correction\\$\phi_f^{(0)}=\mathcal{F}\bigl(\mathbf{u}^{(0)}\bigr)+\delta\phi_f$};
\node[diamond, aspect=2.4, draw=orange!80!black, fill=gate, line width=0.8pt, align=flush center,
  inner sep=0pt, text width=3.2cm, font=\footnotesize, below=5mm of c3] (g)
{\textbf{Acceptance gate}\\$r_{0}^{\mathrm{ML}}/r_{0}^{\mathrm{CFD}}$\\cont.\ $\le\alpha$\\mom.\ $\le\beta$\,?};
\node[box=p3h, text width=3.0cm, minimum height=8mm, anchor=north] (y) at ([xshift=-3.5cm,yshift=-1.35cm]g.center) {Use ML guess};
\node[box=red!60!black, text width=3.6cm, minimum height=8mm, anchor=north] (n) at ([xshift=3.5cm,yshift=-1.35cm]g.center) {Fallback guess\\$p^{(0)}=p^{n-1}$\\$\mathbf{u}^{(0)}=\mathbf{u}^{n-1}$\\$\phi_f^{(0)}=\phi_f^{n-1}$};
\node[box=p3h, text width=4.8cm, anchor=north] (c6) at ([yshift=-10mm]g.center |- n.south) {Solve time step with PIMPLE\\(\cref{alg:pimple})};
\node[box=p3h, text width=4.8cm, below=5mm of c6] (c7) {Converged solution\\new pair $(\mathbf{x}^{n},\mathbf{y}^{n})$};
\node[box=p3h, text width=4.8cm, below=5mm of c7] (c8) {Online update of $\theta$\\composite loss $\mathcal{L}(\theta)$};
\node[buf=p3h, minimum width=2.0cm, minimum height=2.0cm] (c9) at ([xshift=4.2cm]c7.center) {Append to\\buffer};

\foreach \i/\j in {c1/c2,c2/c3,c3/g,c6/c7,c7/c8} \draw[arr] (\i) -- (\j);
\draw[arr] (g.west) -| node[lbl, text=p3h, above left, pos=0.3]{Yes} (y.north);
\draw[arr] (g.east) -| node[lbl, text=red!70!black, above right, pos=0.3]{No} (n.north);
\draw[line width=0.7pt, draw=black!70] (y.south) |- ([yshift=4mm]c6.north);
\draw[arr] (n.south) |- ([yshift=4mm]c6.north) -- (c6.north);
\draw[arr] (c7.east) -- (c9.west);
\draw[arr, dashed, draw=p3h] (c8.east) -- (c8.east -| R) |- (c1.east);
\node[rotate=90, fill=p3f, font=\large\itshape, text=p3h, inner sep=1pt]
  at ($(R |- c1)!0.5!(R |- c8)$) {continuous adaptation};
\draw[arr] (a4.east) -- (a4.east -| G1) |- (b1.west);
\draw[arr] (b5.east) -- (b5.east -| G2) |- (c1.west);
\draw[-{Stealth[length=3mm]}, line width=1.5pt, draw=black!70] (0,-19.4) -- (23.4,-19.4)
  node[midway, below=2mm, font=\large\bfseries] {Simulation time};
\end{tikzpicture}}
\caption{Concept diagram of the \texttt{DeepLPIMPLE} framework. Phase~1 collects converged fields during the first $K$ cycles after the initial transient ($t_s \le t < t_{\mathrm{warm}}$). Phase~2 pre-trains the MLP on the buffered pairs. Phase~3 (\cref{alg:deeplpimple}) predicts the pressure and velocity increments, corrects the face flux, and applies the residual-based acceptance gate before the PIMPLE loop; the model is then updated online at every time step.}
\label{fig:concept}
\end{figure}
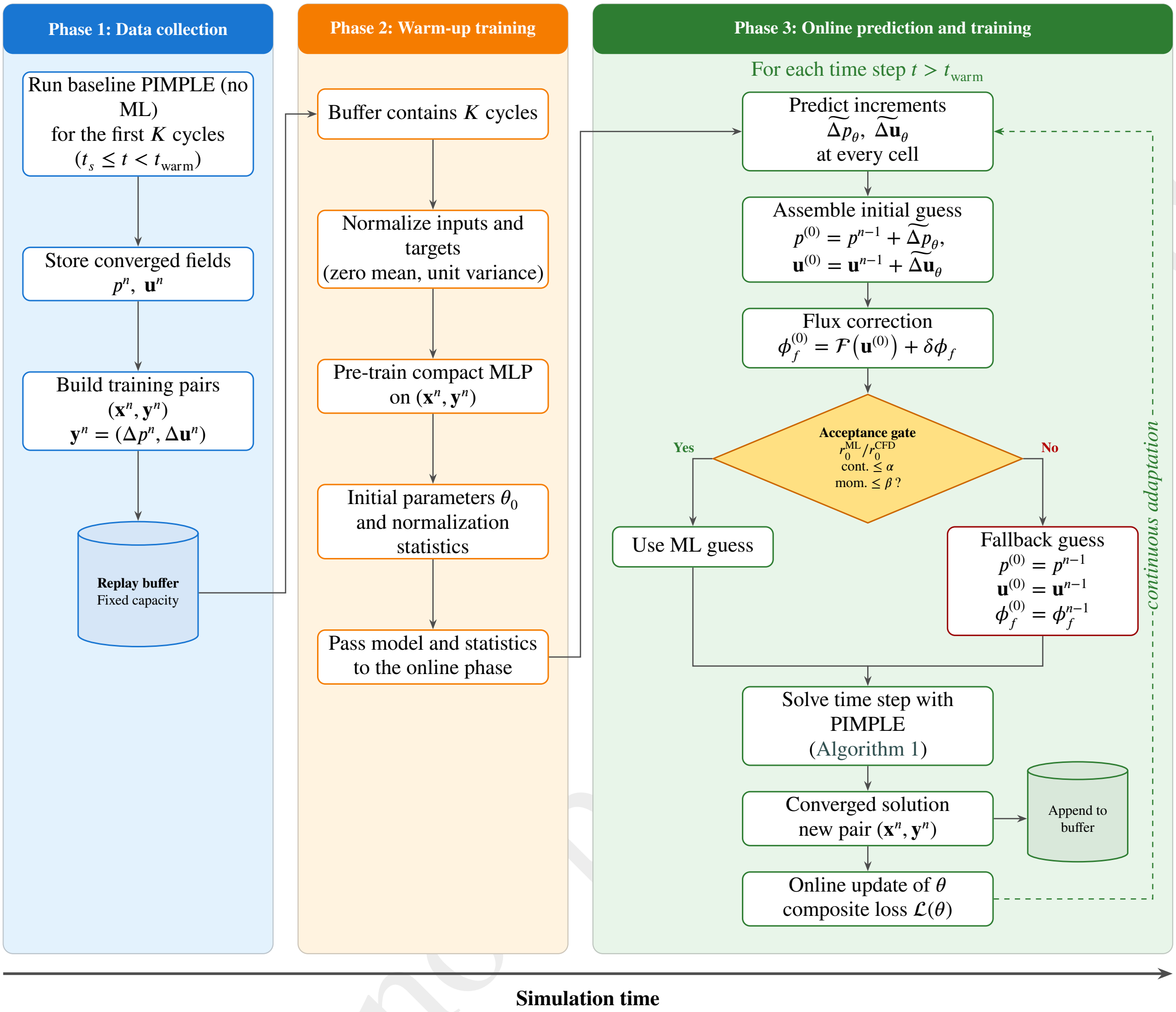

The flux term deserves particular attention. On a collocated grid, the face flux must carry the Rhie-Chow contribution \citep{Rhie1983}, which couples the pressure and velocity fields and prevents spurious pressure oscillations. A naive interpolation of the predicted velocity breaks this coupling; the deferred correction $\delta\phi_f$ of \cref{sec:method:flux} restores it, and the upper-bound analysis of \cref{sec:results:bounds} shows that this consistency is a key condition for an effective initial guess.

The prediction of increments rather than absolute fields follows our previous work \citep{Madiega2026}, in which a U-Net-LSTM architecture trained offline predicted the increments of unsteady flows, improved the long-term stability of the predictions, and was proposed as an initializer for the pressure-velocity coupling of projection-based solvers. The present work realizes this use within the solver, with a cell-level network in place of the U-Net-LSTM (\cref{sec:method:architecture}). In this setting, the formulation offers an additional benefit: when the predicted increments vanish, the initial guess reduces to the standard zeroth-order guess, which provides a natural fallback for a poorly trained model.

\subsubsection*{Overview of the three operating phases}
The framework operates in three sequential phases, illustrated in \cref{fig:concept}.

\paragraph{Phase 1: Data collection.}
The simulation first goes through a startup transient, during which the flow adapts to the initial condition. Let $t_s$ denote the end of this transient, identified by the onset of the lift coefficient oscillations. Data are collected during the first $K$ cycles after $t_s$ (for $t_s \le t < t_{\mathrm{warm}}$), while the solver runs without any ML intervention. A cycle is defined as the characteristic period of the simulated flow, namely the vortex shedding period for the cylinder cases considered here. Starting the collection at $t_s$ ensures that the warm-up data describe the developing wake rather than the startup transient or a fully established periodic regime. Unlike the startup transient, which depends on the initial condition, the evolution from the onset of vortex shedding to the periodic von K\'arm\'an street is governed by the intrinsic dynamics of the wake \citep{Noack2003}. At each time step, the converged fields $p^{n}$ and $\mathbf{u}^{n}$ are stored together with the corresponding input features. They form training pairs $(\mathbf{x}^{n}, \mathbf{y}^{n})$, with $\mathbf{y}^{n} = (\Delta p^{n}, \Delta \mathbf{u}^{n})$, which are accumulated in a replay buffer of fixed capacity. Apart from the storage of these samples, this phase adds no computational overhead.

\paragraph{Phase 2: Warm-up training.}
Once the buffer contains $K$ cycles of data, the inputs and targets are normalized to zero mean and unit variance, and a compact MLP is pre-trained on the collected pairs. This warm-up produces an initial set of parameters $\theta_{0}$ that captures the dominant increment patterns of the current flow regime. The network weights and the normalization statistics are then passed to the online phase.

\paragraph{Phase 3: Online prediction and training.}
For all subsequent time steps ($t > t_{\mathrm{warm}}$), the framework repeats the following steps:
\begin{enumerate}
    \item \textit{Predict.}
    The MLP evaluates $\widetilde{\Delta p}_{\theta}$ and $\widetilde{\Delta \mathbf{u}}_{\theta}$ at every cell, and the initial guess, including the face flux, is assembled through \cref{eq:ml_guess_p,eq:ml_guess_u}.

    \item \textit{Evaluate.}
    The quality of the ML guess is assessed with the acceptance criterion of \cref{sec:method:acceptance}. If the criterion is satisfied, the ML guess is retained; otherwise, the solver reverts to the standard initialization of \cref{eq:naive_guess}.

    \item \textit{Solve.}
    The PIMPLE algorithm proceeds as in \cref{alg:pimple}, starting from the retained initial guess.

    \item \textit{Update.}
    After convergence, the new pair $(\mathbf{x}^{n}, \mathbf{y}^{n})$ is added to the buffer, and the model parameters are updated through a composite loss function so that the model adapts continuously to the evolving flow.
\end{enumerate}
The network architecture, the training procedure, and the composite loss are detailed in \cref{sec:method:architecture,sec:method:insitu}.

\subsubsection*{Residual-based acceptance criterion}
\label{sec:method:acceptance}
An inaccurate prediction could start the PIMPLE loop further from the solution than the standard guess. To prevent this, the framework compares, at each time step, the initial residuals of the ML guess with those of the standard guess. For each candidate $(\mathbf{u}^{\star}, p^{\star}, \phi^{\star})$, the momentum equation $\mathbf{A}_{\mathbf{u}}\mathbf{u} = \mathbf{b}_{\mathbf{u}} - \nabla p$, where $\mathbf{A}_{\mathbf{u}}$ is the full momentum matrix, and the pressure equation $\mathbf{A}_{p}\, p = \mathbf{b}_{p}$, built from $\mathbf{H}(\mathbf{u}^{\star})$ and $\mathbf{A}^{-1}$, are assembled but not solved, and the initial residuals are evaluated in absolute $L_1$ form,
\begin{equation}
    \label{eq:acceptance_residuals}
    r_{0}^{\mathrm{mom}} = \max_{i} \big\lVert \mathbf{b}_{u_i} - \mathbf{A}_{\mathbf{u}}\, u_i^{\star} - \partial_i p^{\star} \big\rVert_{1},
    \qquad
    r_{0}^{\mathrm{cont}} = \big\lVert \mathbf{b}_{p} - \mathbf{A}_{p}\, p^{\star} \big\rVert_{1},
\end{equation}
where the maximum is taken over the velocity components $u_i$. The ML guess is accepted only if
\begin{equation}
    \label{eq:acceptance}
    r_{0}^{\mathrm{cont,ML}} \leq \alpha \, r_{0}^{\mathrm{cont,CFD}}
    \qquad \text{and} \qquad
    r_{0}^{\mathrm{mom,ML}} \leq \beta \, r_{0}^{\mathrm{mom,CFD}},
    \qquad
    \alpha, \beta \in (0, 1],
\end{equation}
where $\alpha$ and $\beta$ are user-defined safety factors for continuity and momentum; otherwise, the time step starts from the standard guess. Separate factors allow the two equations, which the prediction does not necessarily improve to the same extent, to be controlled independently, and values below one require the ML guess to lower the corresponding residual to at most that fraction of its baseline value. The test requires one additional assembly of the momentum and pressure equations for each of the two candidates, and its cost is included in the inference time. The sensitivity to $\alpha$ and $\beta$ is examined in Appendix~\ref{app:alpha}.

The criterion thus prevents the PIMPLE loop from starting with larger initial residuals than the standard initialization, although a smaller initial residual does not strictly guarantee fewer outer iterations, whose actual count is assessed in \cref{sec:results}. A rejected time step still provides a training pair for subsequent predictions.

\subsection{Network architecture}
\label{sec:method:architecture}
The predictor is a cell-level MLP that operates independently on each cell of the computational mesh, with the same parameters $\theta$ shared by all cells. This locality is inspired by the finite-volume discretization, in which the discrete equations of a cell involve only that cell and its immediate neighbors; the present network uses an even more compact stencil, restricted to the cell itself. Three considerations motivate this choice over hierarchical or multi-scale architectures such as U-Nets or graph neural networks.

First, the computational overhead must remain low. In an in situ configuration, both training and inference take place during the simulation so that their cost is paid at every time step and directly reduces the net acceleration. Hierarchical models can capture larger spatial structures and may improve the predictive accuracy for complex flows, but their training and inference costs are generally higher, and this overhead can consume the gain that the method seeks. \citet{Caron2024} adopted a similar compact cell-level network and argued that such local approaches are promising for scalability, generalizability, and data efficiency.

Second, the cell-level formulation does not depend on the mesh topology or on the domain geometry. Because the network maps local inputs to local outputs, it can be evaluated without modification on any computational domain, mesh size, or cell count, in the same way that a finite-volume discretization applies locally regardless of the global mesh structure.

Third, the inference is inherently parallel. Since the network requires no information beyond the cell itself, the prediction introduces no additional MPI communication in distributed-memory execution: each processor evaluates the network on its own partition of the standard OpenFOAM domain decomposition. Communication is introduced mainly by the training, through the gradient synchronization of the distributed data-parallel updates (\cref{sec:method:insitu}); the only other collective operations are a one-time reduction of the normalization statistics and the global residual norms of the acceptance test.

\paragraph{Features and targets.}
At time step $t^{n}$, the network input at a given cell is the most recent increment of the local fields,
\begin{equation}
    \label{eq:mlp_input}
    \mathbf{x}^{n} = \bigl[ \Delta \mathbf{u}^{n-1}, \; \Delta p^{n-1} \bigr] \in \mathbb{R}^{4},
\end{equation}
where
\begin{equation}
    \label{eq:increments_def}
    \Delta \mathbf{u}^{n-1} = \mathbf{u}^{n-1} - \mathbf{u}^{n-2},
    \qquad
    \Delta p^{n-1} = p^{n-1} - p^{n-2}.
\end{equation}
The output is the predicted increment of the same fields over the current time step,
\begin{equation}
    \label{eq:mlp_output}
    \widetilde{\mathbf{y}}^{n} = \bigl[ \widetilde{\Delta \mathbf{u}}_{\theta}, \; \widetilde{\Delta p}_{\theta} \bigr] \in \mathbb{R}^{4},
\end{equation}
which is then used to assemble the initial guess through \cref{eq:ml_guess_p,eq:ml_guess_u}.

The network consists of an input layer of dimension 4, three fully connected hidden layers of 96 neurons each with ReLU activation, and a linear output layer of dimension 4. The prediction at each cell therefore reads
\begin{equation}
    \label{eq:mlp_forward}
    \widetilde{\mathbf{y}}^{n} = \mathbf{W}_4\,
    \sigma\Bigl(\mathbf{W}_3\,
    \sigma\bigl(\mathbf{W}_2\,
    \sigma(\mathbf{W}_1\,
    \mathbf{x}^{n} + \mathbf{b}_1) + \mathbf{b}_2\bigr)
    + \mathbf{b}_3\Bigr) + \mathbf{b}_4,
\end{equation}
where $\sigma(\cdot) = \max(0, \cdot)$ is the ReLU activation, and $\mathbf{W}_i$ and $\mathbf{b}_i$ denote the weight matrix and the bias vector of layer $i$, which together form $\theta$. Inputs and targets are normalized with statistics computed during the warm-up phase and updated online (\cref{sec:method:insitu}).

The resulting model is compact, with \num{19492} trainable parameters. Its memory footprint is therefore negligible compared with that of the solver fields, and its evaluation cost scales linearly with the number of cells, as $\mathcal{O}(N_{\mathrm{cells}})$. The resulting inference overhead $\eta$ and the amortization of the total cost of the model are reported in \cref{sec:results:speedup}.

\subsection{In situ learning protocol}
\label{sec:method:insitu}
After the warm-up training of \cref{sec:method:framework}, the model enters the fully online phase. At every time step, the network provides the initial guess, the solver converges the fields, and the new data are used to update the network parameters $\theta$. The C++ solver is interfaced with the Python implementation of the network through \texttt{pybind11} \citep{Jakob2017}. \Cref{alg:deeplpimple} summarizes this procedure as executed in parallel by every MPI rank.

\begin{algorithm}
    \caption{\texttt{DeepLPIMPLE} online phase ($t > t_{\mathrm{warm}}$), executed by every MPI rank $k$ on its partition $\Omega_k$.}
    \label{alg:deeplpimple}
    \begin{algorithmic}[1]
    \State \textbf{Input:} warm-up parameters $\theta_{0}$, identical on all ranks; \quad
    buffer depth $W$; \quad cells per step $N_c$ (total over all ranks); \quad safety factors $\alpha, \, \beta$; \quad loss weights $\lambda_{\mathrm{data}},\,\lambda_{\mathrm{CFD}}$; \quad learning rate $\gamma$; \quad epochs $N_{\mathrm{ep}}$
    \Statex
    \While{$t < t_{\mathrm{end}}$}
        \State $t \leftarrow t + \Delta t$
        \State \textbf{Predict} on $\Omega_k$: \hfill $\triangleright$ local, no communication
        \Statex \hspace{3.5em}
        $p^{(0)} \leftarrow p^{n-1} + \widetilde{\Delta p}_{\theta}$, \qquad $\mathbf{u}^{(0)} \leftarrow \mathbf{u}^{n-1} + \widetilde{\Delta \mathbf{u}}_{\theta}$
        \State \textbf{Initialize flux} with the deferred correction:
        \Statex \hspace{3.5em}
        $\phi_f^{(0)} \leftarrow \mathcal{F}\bigl(\mathbf{u}^{(0)}\bigr) + \delta\phi_f$, \quad $\delta\phi_f = \phi_f^{n-1} - \mathcal{F}\bigl(\mathbf{u}^{n-1}\bigr)$
        \State \textbf{Acceptance test:} \textbf{if} \cref{eq:acceptance} is violated \textbf{then} \hfill $\triangleright$ global residual norms
        \Statex \hspace{3.5em}
        $\mathbf{u}^{(0)} \leftarrow \mathbf{u}^{n-1}$, \; $p^{(0)} \leftarrow p^{n-1}$, \; $\phi_f^{(0)} \leftarrow \phi_f^{n-1}$
        \State \textbf{Solve:} run the PIMPLE loop of \cref{alg:pimple}
        \Statex \hspace{3.5em}
        $\Rightarrow$ converged fields $\mathbf{u}^{n}, \, p^{n}, \, \phi_f^{n}$
        \State \textbf{Update buffer:} select $N_c/P$ cells of $\Omega_k$ \hfill $\triangleright$ local
        \Statex \hspace{3.5em}
        80\% highest residuals, 20\% random
        \Statex \hspace{3.5em}
        push $(\mathbf{x}^{n}, \mathbf{y}^{n})$ into the FIFO buffer $\mathcal{D}_k$ of capacity $W \times N_c/P$
        \State \textbf{Train} (DDP): $N_b \leftarrow \texttt{all\_reduce\_MIN}(N_b^{k})$
        \Statex \hspace{3.5em}
        $N_b^{k}$: number of local mini-batches on rank $k$
        \For{$e = 1$ to $N_{\mathrm{ep}}$}
            \For{$b = 1$ to $N_b$}
                \State $\mathcal{L}_k \leftarrow \lambda_{\mathrm{data}}\, \mathcal{L}_{\mathrm{data}}(\mathcal{B}_k;\theta) + \lambda_{\mathrm{CFD}}\, \mathcal{R}_{\mathrm{CFD}}(\mathcal{B}_k;\theta)$ \hfill $\triangleright$ local mini-batch
                \State $\overline{\nabla_{\theta}\mathcal{L}} \leftarrow \frac{1}{P}\, \texttt{all\_reduce\_SUM}\bigl(\nabla_{\theta}\mathcal{L}_k\bigr)$ \hfill $\triangleright$ gradient averaging
                \State $\theta \leftarrow \mathrm{Adam}\bigl(\theta,\, \overline{\nabla_{\theta}\mathcal{L}},\, \gamma\bigr)$ \hfill $\triangleright$ identical on all ranks
            \EndFor
        \EndFor
    \EndWhile
    \Statex
    \State \textbf{Output:} converged fields $\mathbf{u}^{n},\, p^{n},\, \phi_f^{n}$ for all $n$; \; adapted parameters $\theta$
    \end{algorithmic}
\end{algorithm}

\subsubsection{Sliding-window replay buffer}
The online training draws its samples from a sliding-window buffer, which stores the samples of the $W$ most recent time steps in a first-in, first-out (FIFO) manner; each online update trains the model on the whole buffer content. A buffer spanning several time steps, inspired by the experience replay of deep reinforcement learning \citep{Mnih2015}, decorrelates the training samples and limits the forgetting of earlier flow states, known as catastrophic forgetting \citep{Kirkpatrick2017}, but its training cost grows linearly with $W$. In the present cases, a depth of $W = 1$ gives the best effective speedup: larger depths can raise the classical speedup, but they increase the training cost by more than they save. Forgetting is also less critical here, since the model only needs to predict the next increment of a flow that evolves continuously in time so that the most recent time steps carry the most relevant training data. The sliding window is nonetheless retained in the framework, since it may become beneficial for flows in which earlier states recur or in which the dynamics change abruptly.

\subsubsection{Residual-guided cell sampling}
Storing every cell of the mesh at every buffered time step would be memory intensive and computationally wasteful, since large regions of the domain, such as the far field, carry near-zero increments. Instead, a subset of $N_c$ cells is selected at each time step with an 80/20 ratio: 80\% of the retained cells are those with the highest local residuals, and the remaining 20\% are drawn uniformly at random over the domain. The residual-guided fraction concentrates the training effort on the regions where the initial guess is least accurate, typically the near wake, whereas the random fraction preserves a global coverage and prevents the model from overfitting to a single flow region. The buffer thus holds a fixed number of $W \times N_c$ samples.

\subsubsection{Parallel training with distributed data parallelism}
In parallel runs, the framework follows the domain decomposition of the solver. Each MPI rank $k = 0, \dots, P-1$ owns the cells of its partition $\Omega_k$, evaluates the network on these cells, and applies the residual-guided sampling within $\Omega_k$, selecting $N_c/P$ cells per time step, to fill a local replay buffer $\mathcal{D}_k$ of capacity $W \times N_c/P$. The total number of samples per time step therefore remains $N_c$ regardless of the number of ranks. The prediction and the data collection therefore require no communication. The local selection also keeps the amount of training data balanced across the ranks. Every rank holds a copy of the network with identical parameters $\theta$, and the training relies on distributed data parallelism (DDP) \citep{Li2020}, in which the gradients are averaged across MPI ranks through \texttt{mpi4py} backend \citep{Dalcin2021}. At each optimization step, rank $k$ computes the gradient of the loss on a local mini-batch $\mathcal{B}_k \subset \mathcal{D}_k$, whose size is the global mini-batch size divided by $P$ so that the model quality does not degrade with the number of ranks,
\begin{equation}
    \label{eq:ddp_local_grad}
    \nabla_{\theta} \mathcal{L}_k = \frac{1}{|\mathcal{B}_k|} \sum_{i \in \mathcal{B}_k} \nabla_{\theta}\, \ell\bigl(\widetilde{\mathbf{y}}_i(\theta), \mathbf{y}_i\bigr),
\end{equation}
where $\ell$ is the contribution of sample $i$ to the composite loss of \cref{eq:composite_loss}. The local gradients are then averaged over all ranks by a collective all-reduce operation, and every rank applies the same update,
\begin{equation}
    \label{eq:ddp_update}
    \overline{\nabla_{\theta} \mathcal{L}} = \frac{1}{P} \sum_{k=0}^{P-1} \nabla_{\theta} \mathcal{L}_k,
    \qquad
     \theta \leftarrow \mathrm{Adam}\bigl(\theta,\, \overline{\nabla_{\theta} \mathcal{L}},\, \gamma\bigr),
\end{equation}
where $\gamma$ is the learning rate of the Adam optimizer. The parameters thus remain identical on all ranks without any explicit broadcast.

Since the all-reduce is a collective operation, every rank must perform the same number of backward passes; a rank with more mini-batches would otherwise wait indefinitely for the others, which would cause a deadlock. The number of mini-batches per epoch is therefore set to the minimum over all ranks through an all-reduce operation, which also avoids reusing samples on the ranks that hold fewer data. Apart from a one-time reduction of the normalization statistics and the global residual norms for acceptance test, these collective operations, which occur only during training, are the supplementary communication added by the framework. The halo exchanges and global reductions performed within the PIMPLE loop, for instance to evaluate the residual norms, are those of the baseline solver.

\subsubsection{Composite loss function}
The parameters are updated by minimizing a physics-informed loss,
\begin{equation}
    \label{eq:composite_loss}
    \mathcal{L}(\theta) = \lambda_{\mathrm{data}} \, \mathcal{L}_{\mathrm{data}}(\theta) + \lambda_{\mathrm{CFD}} \, \mathcal{R}_{\mathrm{CFD}}(\theta),
\end{equation}
where the data term is the mean-squared error (MSE) between the predicted and the converged increments over a mini-batch $\mathcal{B}$ of buffered samples,
\begin{equation}
    \label{eq:loss_data}
    \mathcal{L}_{\mathrm{data}}(\theta) = \frac{1}{|\mathcal{B}|} \sum_{i \in \mathcal{B}} \bigl\| \widetilde{\mathbf{y}}_{i}(\theta) - \mathbf{y}_{i} \bigr\|_2^2,
\end{equation}
and $\mathcal{R}_{\mathrm{CFD}}$ measures the discrete continuity and momentum residuals evaluated on the fields reconstructed from the prediction. The weights $\lambda_{\mathrm{data}}$ and $\lambda_{\mathrm{CFD}}$ balance data fidelity against physical consistency. The residual term penalizes predictions that are accurate in the mean-squared sense but violate mass or momentum conservation, since such predictions would raise the initial residuals of the PIMPLE loop and could be rejected by the acceptance criterion of \cref{sec:method:acceptance}.

The model is trained for $N_{\mathrm{ep}} = 2$ epochs per update. This small number of epochs keeps the training cost per time step low and avoids overfitting the most recent buffer content.

\subsubsection{Flux initialization}
\label{sec:method:flux}
When the predicted velocity is applied, the face flux must be initialized consistently. A naive interpolation of the predicted velocity, $\phi_f^{\mathrm{lin}} = \mathcal{F}(\mathbf{u}^{(0)})$ could reintroduce the pressure-velocity decoupling discussed in \cref{sec:method:framework}. The framework therefore applies a deferred flux correction,
\begin{equation}
    \label{eq:flux_deferred}
    \phi_f^{(0)} = \phi_f^{\mathrm{lin}} + \underbrace{\bigl( \phi_f^{n-1} - \mathcal{F}(\mathbf{u}^{n-1})\bigr)}_{\textstyle \delta\phi_f},
\end{equation}
where $\delta \phi_f$ is the difference between the converged flux of the previous time step and the linear interpolation of the previous velocity. This term carries the Rhie-Chow contribution of the latest converged state and produces a flux field near-consistent with the collocated pressure-velocity coupling.

\subsection{Upper-bound analysis of initial-guess acceleration}
\label{sec:method:perfPimple}
\FloatBarrier
Before assessing a learned initial guess, it is useful to know the maximum acceleration that any initial-guess strategy can deliver. To this end, we introduce a diagnostic solver that injects the exact converged solution of each time step as the initial guess, referred to as the \emph{perfect guess}. The framework quantifies the upper bound of the attainable speedup, identifies which fields should be predicted to maximize the gain, and establishes an experimental reference for the test cases. It also serves as a decision aid, since it indicates, for a given simulation case, solver configuration, and Courant number, whether a ML-based guess can be profitable before any model is trained. Since the procedure relies only on field storage and reinjection, it can be applied to other iterative solvers.

\begin{figure}
\centering
\resizebox{0.93\linewidth}{!}{%
\begin{tikzpicture}[font=\small,
  proc/.style={draw, line width=0.6pt, rounded corners=2mm, align=center,
    minimum height=8mm, inner sep=5pt, text width=#1},
  proc/.default=4.0cm,
  file/.style={draw=gray!55, line width=0.5pt, rounded corners=1mm, fill=white,
    align=center, minimum height=6mm, inner xsep=5pt, inner ysep=2pt,
    font=\footnotesize\ttfamily, text width=#1},
  file/.default=3.6cm,
  frame/.style={draw=#1, line width=0.8pt, rounded corners=4mm, dashed},
  frame/.default=gray!50,
  flow/.style={->, >=Stealth, line width=0.6pt, color=gray!70},
  flowk/.style={->, >=Stealth, line width=0.7pt, color=gray!50},
  p1/.style={proc=4.0cm, fill=gray!10, draw=gray!50},
  p2/.style={proc=4.4cm, fill=teal!8, draw=teal!40!gray}]
\node[frame=gray!45, fill=gray!6, minimum width=5.0cm, minimum height=6.2cm] (P1) {};
\node[font=\bfseries\normalsize, text=black!65, anchor=north] at ([yshift=-3mm]P1.north)
  {Phase 1 \textendash{} Baseline};
\node[p1, anchor=north] (p1a) at ([yshift=-1.0cm]P1.north)
  {Store converged fields\\[-0.5mm]{\small$\mathbf{u}^{n},\;p^{n},\;\phi_f^{n}$}};
\node[file, below=3mm of p1a] (file1) {fields\_history.bin};
\node[p1, below=5mm of file1] (p1b)
  {Record wall-clock time\\[-0.5mm]{\small\textit{T}\textsubscript{base}}};
\node[file, below=3mm of p1b] (file2) {metrics\_baseline.csv};
\draw[flow] (p1a.south) -- (file1.north);
\draw[flow] (file1.south) -- (p1b.north);
\draw[flow] (p1b.south) -- (file2.north);
\node[frame=teal!45!gray, fill=teal!4, minimum width=5.4cm, minimum height=6.2cm,
  right=8mm of P1] (P2) {};
\node[font=\bfseries\normalsize, text=teal!50!black, anchor=north] at ([yshift=-3mm]P2.north)
  {Phase 2 \textendash{} Guess injection};
\node[p2, anchor=north] (p2a) at ([yshift=-1.0cm]P2.north) {Reload fields from history};
\node[p2, below=5mm of p2a] (p2b)
  {Inject "perfect" initial guess\\[-0.5mm]
   {\scriptsize\texttt{GUESS\_P} \;|\; \texttt{GUESS\_UP} \;|\;
    \texttt{GUESS\_UP\_RC} \;|\; \texttt{GUESS\_UP\_DC}}};
\node[p2, below=5mm of p2b] (p2c)
  {Run PIMPLE from injected guess\\[-0.5mm]
   Record wall-clock time {\small\textit{T}\textsubscript{perf}}};
\draw[flow] (p2a.south) -- (p2b.north);
\draw[flow] (p2b.south) -- (p2c.north);
\draw[flowk] (file1.east) -- ++(3mm,0) |- (p2a.west);
\node[proc=2.6cm, fill=white, draw=gray!50, minimum height=1.8cm, right=8mm of P2] (OUT)
  {Compute\\[1mm]$S_{\mathrm{obs}} = \dfrac{T_{\mathrm{base}}}{T_{\mathrm{perf}}}$};
\draw[flowk] (p2c.east) -| (OUT.south);
\end{tikzpicture}}
\caption{
  Architecture of the upper-bound framework.  Phase~1 runs the baseline simulation, stores the converged fields in a binary history file, and records the wall-clock time $T_{\mathrm{base}}$.  Phase~2 reloads the exact converged fields and injects them as the initial guess before the PIMPLE loop for each of the four injection modes, and records the resulting wall-clock time $T_{\mathrm{perf}}$.
}
\label{fig:perfpimple}
\end{figure}
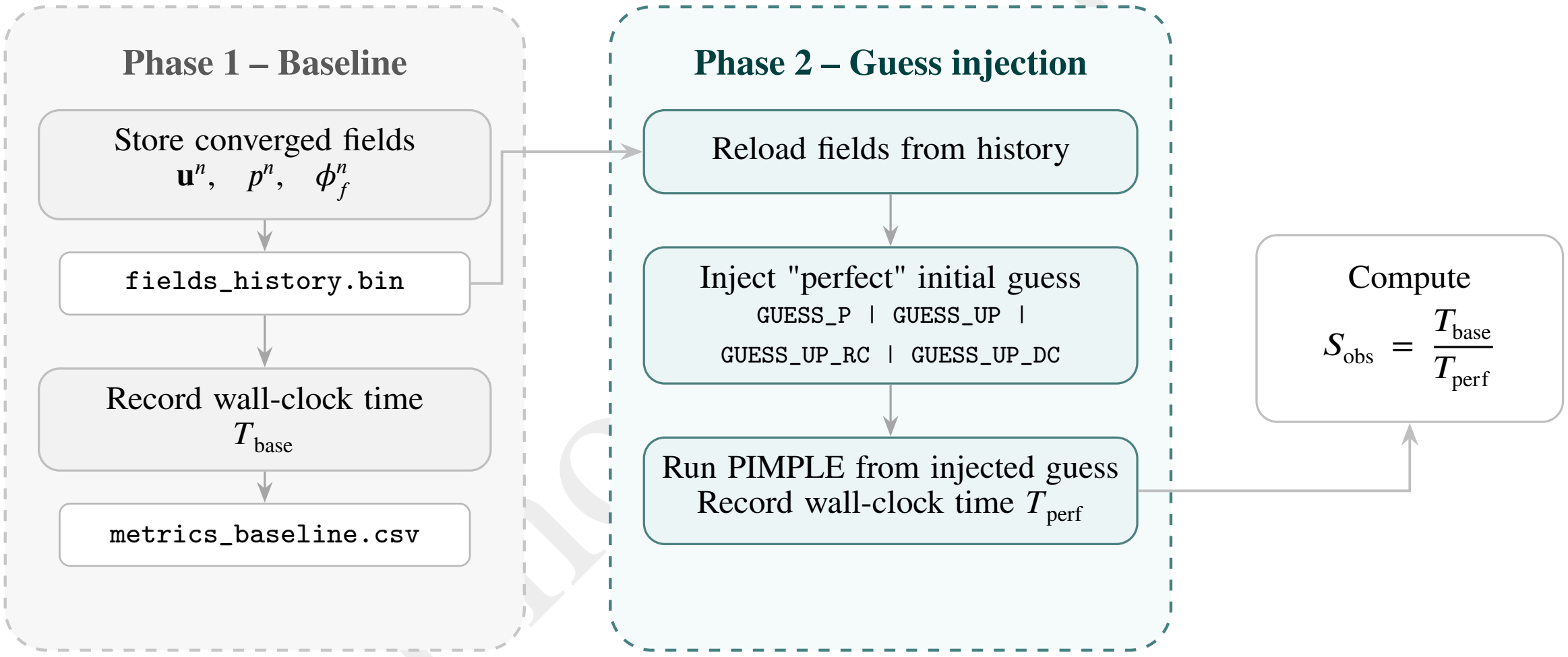

The procedure comprises two phases, illustrated in \cref{fig:perfpimple}. In the first phase, a complete baseline simulation is performed. At each time step, the converged fields $\mathbf{u}^{n}$, $p^{n}$, and $\phi_f^{n}$ are written to a binary history file, and the wall-clock time $T_{\mathrm{base}}$ is recorded. In the second phase, the simulation is repeated with identical numerical settings, but the stored fields are injected as the initial guess before the PIMPLE loop, and the wall-clock time $T_{\mathrm{perf}}$ is recorded. Four modes are considered: \texttt{GUESS\_P}, which injects the converged pressure only; \texttt{GUESS\_UP}, which injects the converged pressure and velocity and reconstructs the flux by naive linear interpolation, $\phi_f^{\mathrm{lin}} = \mathcal{F}(\mathbf{u}^{(0)})$, without any Rhie-Chow contribution; \texttt{GUESS\_UP\_RC}, which injects the same fields and corrects the flux with the flux corrector of \cref{eq:flux_corrector}, evaluated with the injected velocity and pressure; and \texttt{GUESS\_UP\_DC}, which applies the deferred correction of \cref{eq:flux_deferred}. An exact-flux reference, in which the converged flux of the baseline is injected together with the converged fields, is also run. Whereas the four modes correct the flux from the injected fields, as a learned guess of $\mathbf{u}$ and $p$ must do, this reference bypasses the correction and therefore isolates the effect of flux consistency on the attainable acceleration.
The first metric is a model-based estimate built on Amdahl's law \citep{Amdahl1967}, which bounds the speedup of a program in which a fraction $f$ of the execution time is accelerated by a factor $a$:
\begin{equation}
    \label{eq:amdahl_classic}
    S_{\mathrm{limit}} = \frac{1}{(1-f) + \dfrac{f}{a}},
    \qquad
    S_{\max} = \lim_{a \to \infty} S_{\mathrm{limit}} = \frac{1}{1-f}.
\end{equation}

For PIMPLE, the gain combines the reduction of the baseline outer-iteration count $N_{\mathrm{base}}$ with the acceleration of two iterative solves within the first outer corrector: the GAMG pressure solve, which accounts for a fraction $f_p$ of the wall-clock time, and the momentum predictor solve, which accounts for a fraction $f_{\mathbf{u}}$, both measured relative to the same total wall-clock time. The injected guess reduces the outer-iteration count to $N_{\mathrm{perf}}$ and divides the iteration counts of the two solves by the factors $s_p$ and $s_{\mathbf{u}}$, defined as the ratios of the baseline to the injected iteration counts. The resulting estimate reads
\begin{equation}
\label{eq:amdahl_pimple}
    S_{\mathrm{Amdahl}} = \frac{N_{\mathrm{base}}}{N_{\mathrm{perf}}} \times \frac{1}{f_o + \dfrac{f_p}{s_p} + \dfrac{f_{\mathbf{u}}}{s_{\mathbf{u}}}},
    \qquad
    f_o = 1 - f_p - f_{\mathbf{u}}.
\end{equation}
The first factor accounts for the suppression of outer iterations and scales linearly with their number, since each suppressed iteration removes one momentum solve and one full set of pressure corrections; it is expected to grow with $\mathrm{Co}$. The second factor is Amdahl's law of \cref{eq:amdahl_classic}, with the accelerated fraction split into two parts that each have their own acceleration factor; it captures the gains on the GAMG and the momentum predictor solves of the first outer corrector and remains active even when $N_{\mathrm{base}} = N_{\mathrm{perf}}$. The two fractions enter a single factor rather than separate ones because they refer to the same total time. Both fractions measure only the cost of the iterative solves because the matrix assembly operations (which corresponds to functions \texttt{fvm::ddt}, \texttt{fvm::div}, \texttt{fvm::laplacian} in OpenFOAM) cannot be avoided by any initial guess and remain in the non-accelerable fraction $f_o$. In the limit $s_p, s_{\mathbf{u}} \to \infty$, the second factor tends to $1/f_o$, which is the largest gain that the first outer corrector can provide.

The second metric is the measured counterpart of \cref{eq:amdahl_pimple}, defined as the ratio of the total wall-clock times of the two phases. Since the diagnostic solver must store the converged fields of every time step and read them back during the injected run, a storage cost that grows with the length of the window, these times are measured over a window of only four shedding periods rather than over the full-measurement window of \cref{sec:method:metrics}, and the learned guess is compared with the bounds over the same window (\cref{sec:results:ml_vs_bound}), $S_{\mathrm{obs}} = T_{\mathrm{base}}/{T_{\mathrm{perf}}}$.

Since the injected guess is exact, no strategy that predicts the same fields can start closer to the solution, and $S_{\mathrm{obs}}$ therefore provides an empirical upper bound on the attainable speedup, up to the variability of wall-clock measurements. The comparison between $S_{\mathrm{Amdahl}}$ and $S_{\mathrm{obs}}$ in \cref{sec:results:bounds} verifies the consistency of the decomposition, and the position of the trained model relative to these bounds is examined in \cref{sec:results:ml_vs_bound}.

\subsection{Performance metrics}
\label{sec:method:metrics}
The cost-benefit assessment relies on three complementary metrics, all evaluated over the measurement window $[t_{\mathrm{warm}}, t_{\mathrm{end}}]$. This window starts once the $K$ cycles of data collection are complete (\cref{sec:method:framework}). The startup transient and the collection cycles are excluded because both solvers run them identically, without any ML intervention, and because the duration of the transient depends on the initial condition rather than on the method; the value of $t_s$ is nevertheless reported for each case in \cref{sec:setup}. The final time $t_{\mathrm{end}}$ is fixed in advance and is the same for the baseline and the hybrid runs. Within this window, let $T_{\mathrm{CFD}}$ denote the wall-clock time of the baseline solver, $T_{\mathrm{Hybrid}}$ the solver time of the ML-assisted run, and $T_{\mathrm{ML}}$ the total ML overhead. The latter includes every ML-related cost, namely data sampling and storage, including the storage performed during the collection cycles, warm-up training, online training, and inference.

The classical speedup compares the solver times only,
\begin{equation}
    \label{eq:speedup_classic}
    S = \frac{T_{\mathrm{CFD}}}{T_{\mathrm{Hybrid}}}.
\end{equation}
This is the quantity most commonly reported in the literature. It measures the algorithmic benefit of the improved guess but ignores the cost of producing it.

The training amortization factor relates the ML overhead to the solver time saved,
\begin{equation}
    \label{eq:amortization}
    F = \frac{S}{S-1} \times \frac{T_{\mathrm{ML}}}{T_{\mathrm{CFD}}} = \frac{T_{\mathrm{ML}}}{T_{\mathrm{CFD}} - T_{\mathrm{Hybrid}}}.
\end{equation}
It expresses the fraction of the savings that the ML workload consumes, and values below unity indicate that the overhead is amortized within the measurement window.

The effective speedup includes all computational costs,
\begin{equation}
    \label{eq:speedup_eff}
    S_{\mathrm{eff}} = \frac{T_{\mathrm{CFD}}}{T_{\mathrm{Hybrid}} + T_{\mathrm{ML}}} = \frac{S}{1 + F(S-1)}.
\end{equation}
The second equality follows directly from \cref{eq:speedup_classic,eq:amortization}. For $S > 1$, a net acceleration ($S_{\mathrm{eff}} > 1$) is therefore obtained if and only if $F < 1$. $S_{\mathrm{eff}}$ is thus the metric of practical relevance, and the gap between $S$ and $S_{\mathrm{eff}}$ quantifies the omitted cost discussed in \cref{sec:intro}.

Two derived quantities complete the assessment in the result tables. The break-even time $\tau^{*}$ is the number of cycles after $t_{\mathrm{warm}}$ at which the cumulative amortization factor, evaluated with the times accumulated since $t_{\mathrm{warm}}$, first drops below unity; beyond $\tau^{*}$, the simulation yields a net gain. The inference overhead $\eta = 100\times T_{\mathrm{inf}} / T_{\mathrm{CFD}}$, where $T_{\mathrm{inf}}$ is the part of $T_{\mathrm{ML}}$ spent in inference, reports the cost of the predictions as a percentage of the baseline solver time.

\section{Test cases and numerical setup}
\label{sec:setup}
\subsection{Flow configurations}
\label{sec:setup:cases}
Two canonical configurations are considered, both based on the laminar flow past a circular cylinder of diameter $D$ in a free stream of velocity $U_\infty$. Their parameters are summarized in \cref{tab:sim_params}. The first configuration is the two-dimensional cylinder at Reynolds numbers $Re = U_\infty D/\nu$ from 50 to 150. In this range, the wake sheds vortices periodically and remains two-dimensional, since three-dimensional instabilities appear only above $Re \approx 190$ \citep{Williamson1996}. Three meshes of increasing resolution, with 12\,k, 50\,k, and 200\,k cells, are used on the domain $[-10D, 20D] \times [-4.5D, 4.5D]$.

The second configuration is the three-dimensional cylinder at $Re = 300$. At this Reynolds number, the wake has undergone the mode~B transition and contains small-scale streamwise vortex structures \citep{Williamson1996}, so that this case adds three-dimensional dynamics and a larger problem size to the assessment. Two meshes are used. The coarse mesh, with 630\,k cells, covers the domain $[-10D, 20D] \times [-4.5D, 4.5D]$ with a spanwise extent of $5D$ and is used for serial runs. The fine mesh, with 1.94\,M cells, covers the larger domain $[-10D, 30D] \times [-12D, 12D]$ with a spanwise extent of $\pi D$ and is used for validation in \cref{sec:setup:validation} and MPI scalability study, since its cost would be prohibitive on a single CPU core.

In both configurations, a uniform velocity $\mathbf{u} = (U_\infty, 0, 0)$ is imposed at the inlet, a zero-gradient condition is applied to the velocity at the outlet, a no-slip condition is enforced on the cylinder wall, and the lateral boundaries are treated as symmetry planes. The two configurations differ in the treatment of the out-of-plane boundaries. In 2D, the front and back planes are empty patches so that the problem is solved on a single layer of cells. In 3D, the spanwise boundaries are periodic.

The 2D cases and the coarse 3D case start from the uniform field $\mathbf{u} = (U_\infty, 0, 0)$. For the fine 3D case, a divergence-free perturbation is added to this field to shorten the startup transient on the largest mesh. Confined to the near wake and vanishing on the cylinder wall, it combines a planar vortex of maximum velocity $0.10\,U_\infty$, which breaks the symmetry of the wake and triggers the vortex shedding earlier, with a seed of streamwise vorticity, of maximum velocity $0.05\,U_\infty$, built from periodic Fourier modes of wavelengths $L_z/n$, $n = 1, \dots, 8$, with equal weights in the cross-stream velocity and random phases. Mode $n = 4$, of wavelength $0.785D$, lies close to the mode~B wavelength of $0.822D$ \citep{Barkley1996}.

\subsubsection*{Non-stationary inflow configurations}
\label{sec:cases:forced}
\begin{figure}
\centering
\includegraphics[width=0.93\linewidth,height=0.72\textheight,keepaspectratio]{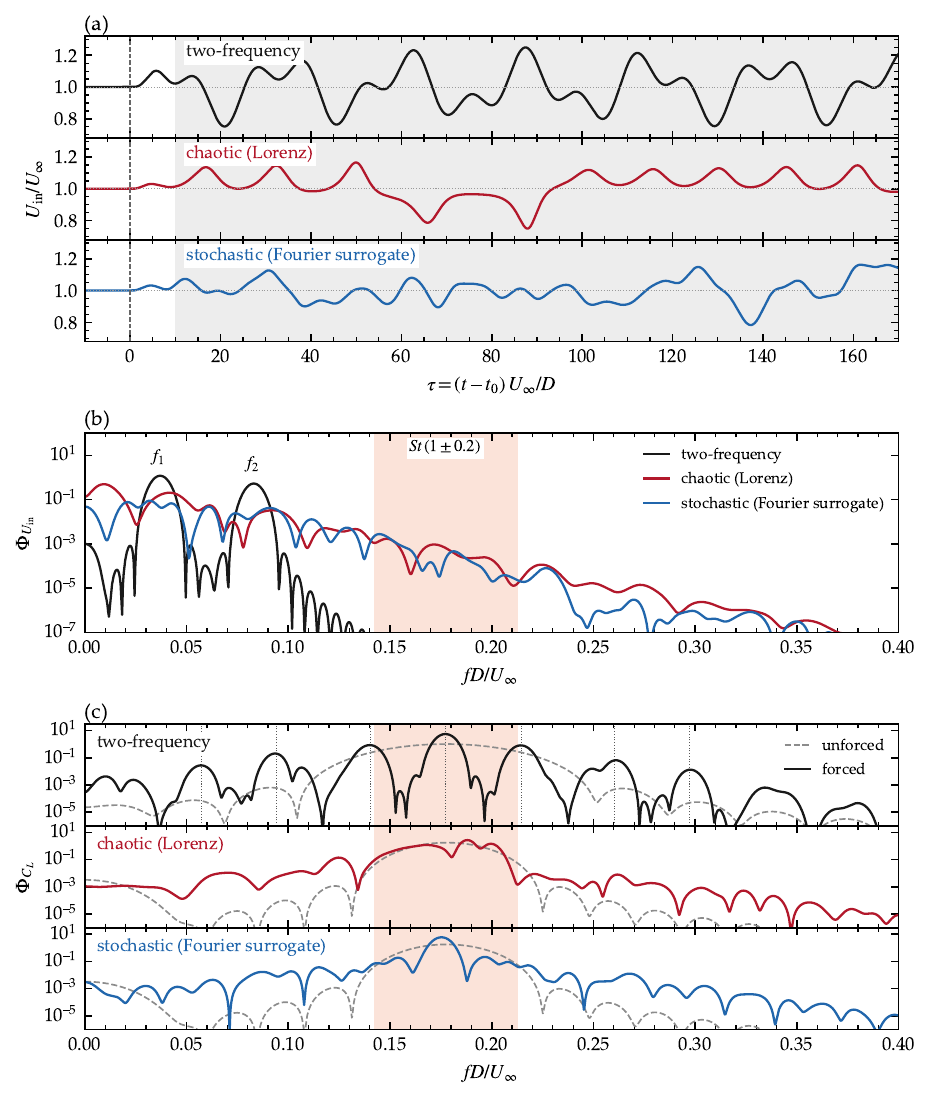}
\caption{Non-stationary inflow forcings.
(a) Inlet velocity $U_{\mathrm{in}}/U_\infty$ versus time since forcing onset,
$\tau = t - t_0$, for the two-frequency, chaotic (Lorenz) and stochastic
(Fourier surrogate) signals; the shaded area is the analysis window.
(b) Power spectral density of the imposed inlet velocity over the analysis window.
(c) Power spectral density of the lift coefficient on \texttt{pimpleFoam} reference runs, before (dashed) and during forcing (solid); dotted lines mark the predicted
modulation sidebands $St$, $St\pm f_1$, $St\pm f_2$ and $St\pm(f_1+f_2)$.
The shaded band is the synchronization band $St(1\pm0.2)$.}
\label{fig:inflow_forcings}
\end{figure}

Three additional configurations are derived from the 2D cylinder by imposing a time-dependent inlet velocity of the common form
\begin{equation}
  U_{\mathrm{in}}(t) = U_\infty\left[\,1 + A\, r(\tau)\, s(\tau)\right],
  \qquad \tau = t - t_0 ,
  \label{eq:forcing}
\end{equation}
where $s(\tau)$ is a zero-mean signal normalized so that $\max_\tau |s| \le 1$, $r(\tau)$ is a ramp, and $A = 0.25$ is the peak relative amplitude, which keeps the inlet velocity within $0.75 \le U_{\mathrm{in}}/U_\infty \le 1.25$ and excludes flow reversal. The three configurations differ only in the signal $s(\tau)$, chosen with increasing complexity: a two-frequency signal, which is deterministic and periodic; a chaotic signal, which is deterministic but aperiodic; and a stochastic signal, which has no deterministic structure (\cref{fig:inflow_forcings}).

The forcing starts at $t_0 = 130$, once the wake is fully established, with a shedding amplitude constant to within $0.5\,\%$, and once the warm-up training is complete. It is introduced through the quintic smooth step.
\begin{equation}
  r(\tau) = 10\xi^3 - 15\xi^4 + 6\xi^5,
  \qquad \xi = \min\!\left(1, \tau/\tau_{\mathrm{r}}\right),
  \qquad \tau_{\mathrm{r}} = 10 ,
  \label{eq:ramp}
\end{equation}
whose first and second derivatives vanish at both ends of the interval. A linear ramp would make $\mathrm{d}U_{\mathrm{in}}/\mathrm{d}t$ discontinuous and cause a spurious jump of the drag through the pressure gradient and added-mass forces. The simulations are run up to $t = 300$, and all statistics are computed over the window $t \in [140, 300]$, which starts after the end of the ramp.

The frequency content of $s$ must avoid lock-in, in which the vortex shedding synchronizes with the forcing and the wake spectrum collapses onto a single frequency. The unforced shedding frequency is $St = 0.177$, and the synchronization band is conservatively taken as $St(1\pm0.20)$, so that all three signals concentrate their energy below about $St/2$ (\cref{fig:inflow_forcings}b).

\begin{table}
    \centering
    \small
    \setlength{\tabcolsep}{4pt}
    \caption{Simulation parameters of the two test cases. All cases use the \texttt{pimpleFoam} solver of OpenFOAM with the GAMG pressure solver and a DIC smoother. Machine learning parameters are common to all cases.}
    \label{tab:sim_params}
\begin{tabular}{lccc}
\toprule
\textbf{Parameter} & \textbf{2D} & \textbf{3D coarse} & \textbf{3D fine} \\
\midrule
\multicolumn{4}{l}{\textit{Geometry and mesh}} \\
\midrule
Reynolds number $Re$ & $[50,\,150]$ & $300$ & $300$ \\
Domain $x/D$ & $[-10,\,20]$ & $[-10,\,20]$ & $[-10,\,30]$ \\
Domain $y/D$ & $[-4.5,\,4.5]$ & $[-4.5,\,4.5]$ & $[-12,\,12]$ \\
Span $L_z$ & --- & $5D$ & $\pi D$ \\
Cells & 12\,k / 50\,k / 200\,k & 630\,k & 1.94\,M \\
Use & serial; MPI (200\,k) & serial & MPI\\
\midrule
\multicolumn{4}{l}{\textit{Temporal discretization}} \\
\midrule
Time scheme & \multicolumn{3}{c}{second-order backward} \\
$\mathrm{Co}$ & $[1,\,10]$; $4$ (MPI) & $[1,\,10]$ & $4$ \\
\midrule
\multicolumn{4}{l}{\textit{PIMPLE and pressure solver}} \\
\midrule
Max.\ outer correctors & \multicolumn{3}{c}{$200$} \\
PISO correctors & \multicolumn{3}{c}{$2$} \\
Pressure abs.\ tolerance & \multicolumn{3}{c}{$10^{-6}$} \\
Pressure rel.\ tolerance & \multicolumn{3}{c}{$0$} \\
Outer-loop tolerances $\varepsilon_{\mathbf{u}}$, $\varepsilon_p$ & \multicolumn{3}{c}{$10^{-4}$} \\
\midrule
\multicolumn{4}{l}{\textit{Simulation protocol}} \\
\midrule
Initial field & uniform & uniform & perturbed \\
End of transient $t_s U_\infty/D$ & $70$ & $100$ & $5$ \\
Warm-up cycles $K$ & $2$ & $2$ & $2$ \\
Cycles after $t_s$ & $20$ & $40$ & $40$ \\
\midrule
\multicolumn{4}{l}{\textit{Machine learning}} \\
\midrule
MLP size (hidden layers \& neurons per layer) & \multicolumn{3}{c}{$3\times 96$} \\
Safety factors $\alpha$, $\beta$ & \multicolumn{3}{c}{$1$, $1$} \\
Buffer depth $W$ & \multicolumn{3}{c}{$1$} \\
Sampled cells $N_c$ & \multicolumn{3}{c}{30\% of the cells} \\
Optimizer, learning rate $\gamma$ & \multicolumn{3}{c}{Adam, $10^{-3}$} \\
Global mini-batch size & \multicolumn{3}{c}{$1024$} \\
Warm-up train/validation split ratio (\%) & \multicolumn{3}{c}{80/20} \\
Warm-up epochs & \multicolumn{3}{c}{$10$, with early stopping} \\
Online epochs $N_{\mathrm{ep}}$ & \multicolumn{3}{c}{$2$} \\
$\lambda_{\mathrm{data}}$, $\lambda_{\mathrm{CFD}}$ & \multicolumn{3}{c}{$1$, $1$} \\
\bottomrule
\end{tabular}
\end{table}

\paragraph{Two-frequency forcing.}
The reference signal is the sum of two sinusoids,
\begin{equation}
  s(\tau) = \frac{1}{A}\left[A_1\sin(2\pi f_1\tau) + A_2\sin(2\pi f_2\tau)\right],
  \qquad A = A_1 + A_2,
  \label{eq:forcing_2f}
\end{equation}
with $f_1=0.037$, $A_1=0.15$, $f_2=0.083$ and $A_2=0.10$. Since $\gcd(f_1,f_2) = 10^{-3}$, the composite signal repeats only every $10^{3}$ convective units, far beyond the simulated duration, whereas the beating period $|f_2-f_1|^{-1}\simeq 22$ allows about seven beats within the analysis window. The second-order products $f_2-f_1 = 0.046$, $2f_1 = 0.074$ and $f_1+f_2 = 0.120$ lie outside the synchronization band. Only the harmonic $2f_2 = 0.166$ falls inside it, but it is not imposed and is of second order in $A_2$.

\paragraph{Chaotic forcing.}
The second signal is the $x$ component of the Lorenz system \citep{Lorenz1963},
\begin{equation}
  \dot x = \sigma (y - x), \qquad
  \dot y = x(\rho - z) - y, \qquad
  \dot z = x y - \beta z ,
  \label{eq:lorenz}
\end{equation}
in its classical chaotic regime $\sigma = 10$, $\rho = 28$, $\beta = 8/3$. 

The system is integrated from $(x,y,z) = (1,1,1)$ with an eighth-order Runge-Kutta scheme (tolerances $10^{-10}$), and a transient of 50 Lorenz time units is discarded so that the trajectory lies on the attractor. The Lorenz time $\theta$ is mapped onto the convective time through $t_{\mathrm{L}} = t_{\mathrm{L},0} + c\,\tau$, with $c = f_{\mathrm{d}}/f_{\mathrm{L}}$, where $f_{\mathrm{L}} \simeq 1.3$ is the frequency of the oscillation around either lobe of the attractor, in Lorenz units, and $f_{\mathrm{d}} = 0.06 \approx St/3$ is the target frequency in convective units. The signal is then centered and normalized, $s = (x - \bar x)/\max|x - \bar x|$. With this scaling, the largest Lyapunov exponent, $\lambda_1 \simeq 0.91$, computed with the method of \citet{Benettin1980}, corresponds to a Lyapunov time of about 24 convective units. The analysis window thus spans about seven Lyapunov times, over which the forcing is deterministic but cannot be predicted from its own history. Its signature is the alternation of nearly periodic oscillations around one lobe with intermittent switches to the other, which produce deep, isolated excursions of the inlet velocity ($\tau \approx 66$ and 88 in \cref{fig:inflow_forcings}a).

\paragraph{Stochastic forcing.}
The third signal is a Fourier surrogate \citep{Theiler1992} of the chaotic signal. The amplitude spectrum of the chaotic record $s_{\mathrm{L}}$, tapered by a Tukey window $w$ of taper ratio $0.1$ to limit leakage, is retained, and its phases are replaced by independent random variables,
\begin{equation}
  \hat s_k = \left|\widehat{(w\,s_{\mathrm{L}})}_k\right| e^{\mathrm{i}\varphi_k},
  \qquad \varphi_k \sim \mathcal{U}[0,2\pi),
  \label{eq:surrogate}
\end{equation}
after which the inverse transform is centered and normalized to unit peak. The surrogate thus shares the power spectrum, and hence the autocorrelation, of the chaotic signal, but it has no attractor, no recurrence, and a nearly Gaussian rather than bimodal distribution of values. Any difference in the response of the method between the chaotic and stochastic cases can, therefore, be attributed to the determinism and the amplitude distribution of the forcing rather than to its frequency content. Over the analysis window, the two sample spectra differ only by the variability of a single realization (\cref{fig:inflow_forcings}b).

\Cref{tab:forcings} summarizes the properties of the three signals. They have comparable amplitudes and rates of change, and each keeps about $1\,\%$ or less of the forcing variance in the synchronization band, but the two-frequency signal has a discrete spectrum of two lines, whereas the chaotic and stochastic signals are broadband.

\begin{table}
\centering
\caption{Properties of the inflow forcing signals over the analysis window
$t \in [140,300]$. $\sigma_U$ is the standard deviation of
$U_{\mathrm{in}}/U_\infty$; $E_{\mathrm{sync}}$ is the fraction of the forcing
variance at $f > 0.8\,St$.}
\label{tab:forcings}
\begin{tabular}{lccc}
\toprule
 & Two-frequency & Chaotic & Stochastic \\
\midrule
Deterministic & yes & yes & no \\
Periodic & yes ($T = 10^3$) & no & no \\
Spectrum & 2 lines & broadband & broadband \\
$U_{\mathrm{in}}/U_\infty$ range & $[0.752,\,1.249]$ & $[0.750,\,1.166]$ & $[0.783,\,1.163]$ \\
$\sigma_U$ & 0.126 & 0.084 & 0.076 \\
$\max|\mathrm{d}U_{\mathrm{in}}/\mathrm{d}t|$ & 0.087 & 0.073 & 0.059 \\
$\max|\mathrm{d}^2U_{\mathrm{in}}/\mathrm{d}t^2|$ & 0.035 & 0.062 & 0.042 \\
$E_{\mathrm{sync}}$ & $<10^{-4}\,\%$ & $0.4\,\%$ & $1.1\,\%$ \\
\bottomrule
\end{tabular}
\end{table}

\paragraph{Wake response.}
The resulting regimes are characterized on reference runs without the learned guess, from lift spectra computed over the unforced window $t \in [86.4, 130]$ and over the forced window (\cref{fig:inflow_forcings}c). Under the two-frequency forcing, the response is not a superposition of the shedding peak and the two imposed frequencies: the wake is modulated in amplitude, and energy moves from the central peak into sidebands at $St\pm f_1$, $St\pm f_2$ and $St\pm(f_1+f_2)$. All six sidebands lie within $6\times10^{-4}$ of their predicted frequencies, and the shedding peak within $0.2\,\%$ of its unforced value, which confirms the absence of lock-in. The forcing increases the peak-to-peak amplitude of $C_L$ by $45\,\%$ and the mean drag coefficient by about $3\,\%$.

Under the chaotic and stochastic forcings, the lift spectrum shows no discrete sidebands but a continuous broadening around $St$, since the shedding frequency follows the instantaneous inlet velocity, and it never collapses onto a forcing component. The root-mean-square lift coefficient increases by $17\,\%$ and $8\,\%$, respectively. The three configurations therefore provide a continuously evolving flow state, with discrete or broadband spectral content, while leaving the underlying shedding mechanism unchanged.

\subsection{Numerical setup}
\label{sec:setup:numerics}
All simulations use the \texttt{pimpleFoam} solver of OpenFOAM with the second-order implicit backward time scheme. The pressure equation is solved with a GAMG solver, with an absolute tolerance of $10^{-6}$ and a relative tolerance set to zero. The zero relative tolerance converges every pressure solve to the same absolute level, so that a better initial guess translates into fewer iterations, which a purely relative criterion would not ensure. This choice follows the studies of initial-guess methods, which converge each linear solve to an absolute tolerance identical for the baseline and the accelerated solver \citep{Amritkar2015, Ye2020}. Each time step allows up to 200 outer correctors, with two PISO correctors each, and the outer loop stops when the residuals of the velocity and pressure equations fall below $\varepsilon_{\mathbf{u}} = \varepsilon_p = 10^{-4}$. Several outer correctors with a residual control are the standard use of PIMPLE at Courant numbers above unity, since they converge the pressure-velocity coupling within each time step; the large limit ensures that the residual criterion, rather than the iteration cap, terminates the loop. Both solvers thus reach the same solution (\cref{sec:setup:validation}), and the number of outer iterations, hence the speedup, reflects only the quality of the initial guess.

All runs were performed on the Nibi cluster of the Digital Research Alliance of Canada, the parallel ones on a single compute node equipped with two Intel Xeon 6972P processors of 96 cores each at 2.4\,GHz and 768\,GB of DDR5 memory; that is, 192 cores organized in six NUMA memory domains.

\subsection{Simulation protocol}
\label{sec:setup:protocol}
Each simulation first goes through the startup transient described in \cref{sec:method:framework}, which ends at the times $t_s$ listed in \cref{tab:sim_params}. The data collection and the warm-up training then use $K = 2$ cycles, and the simulations extend over 20 cycles after $t_s$ in 2D and 40 cycles in 3D. The measurement window $[t_{\mathrm{warm}}, t_{\mathrm{end}}]$ of \cref{sec:method:metrics} starts at the end of the collection cycles. The same window is used for the baseline and the hybrid runs. The safety factors of the acceptance criterion are set to $\alpha = 1$ and $\beta=1$ in all runs (\cref{sec:method:acceptance}); with this value, every prediction was accepted. The effect of smaller values of $\alpha$ and $\beta$ is examined in Appendix~\ref{app:alpha}.

In serial runs, the Courant number is varied from 1 to 10. This range covers the low-Courant regime, in which zeroth-order initialization is already accurate, as well as the high-Courant regime, in which it becomes increasingly inaccurate (\cref{sec:method:pimple}). The MPI scalability study is then carried out at a single Courant number, $\mathrm{Co} = 4$, on the finest 2D mesh and on the fine 3D mesh. This value is selected because it yielded the highest effective speedup on the finest 2D mesh and in 3D among the serial runs (\cref{sec:results}). Fixing the Courant number isolates the effect of the number of MPI ranks on the acceleration.

\subsection{Validation of the numerical setup}
\label{sec:setup:validation}
\begin{figure}
\centering
\includegraphics[width=0.82\linewidth]{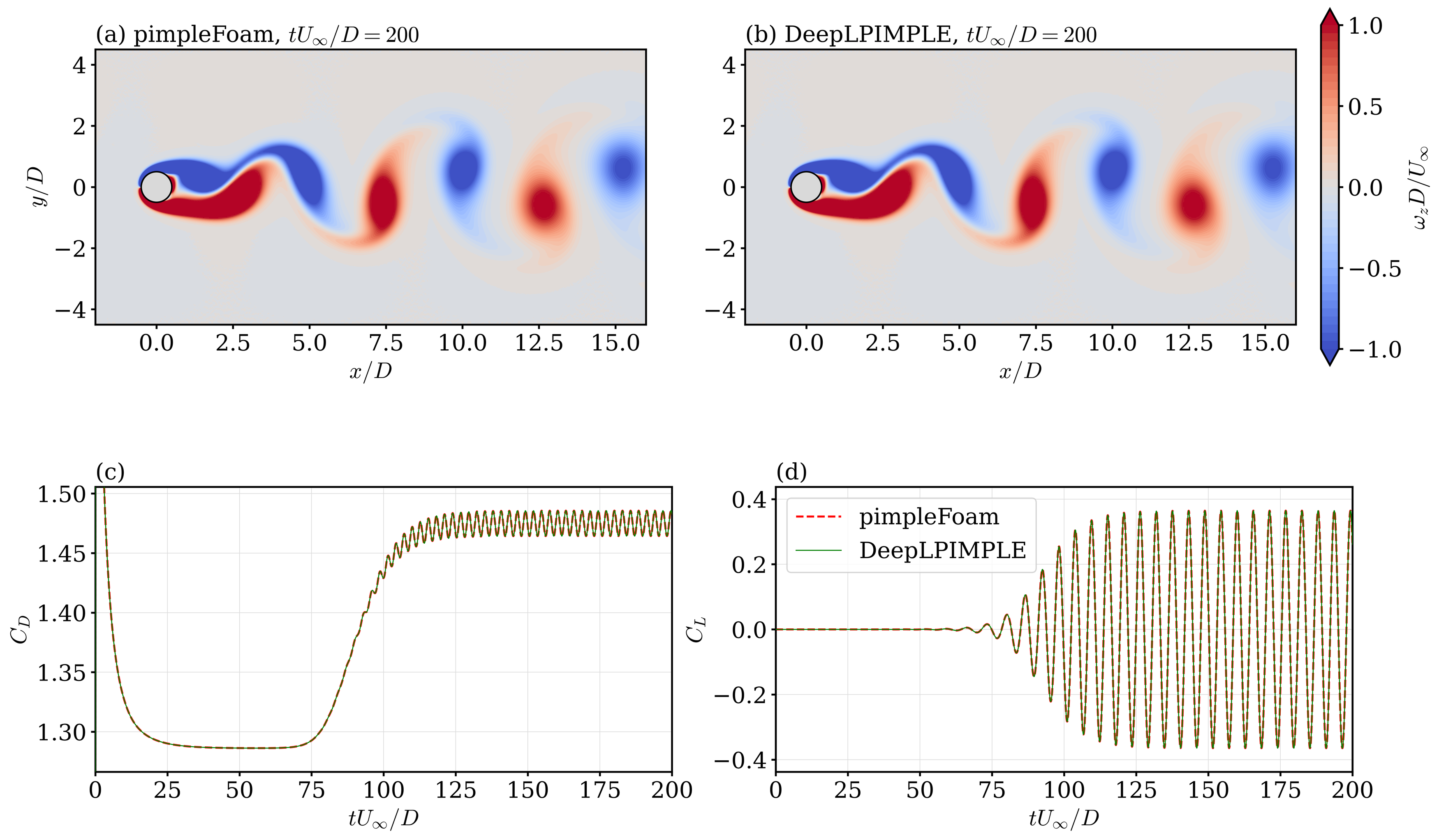}
\caption{Two-dimensional cylinder flow at $Re = 100$. (a)-(b) Instantaneous spanwise vorticity $\omega_z D/U_\infty$ at $tU_\infty/D = 200$, computed with (a) \texttt{pimpleFoam} and (b) DeepLPIMPLE (color scale clipped at $\pm 1$). (c) Drag and (d) lift coefficient histories.}
\label{fig:validation2D}
\end{figure}

\begin{figure}
\centering
\includegraphics[width=0.82\linewidth]{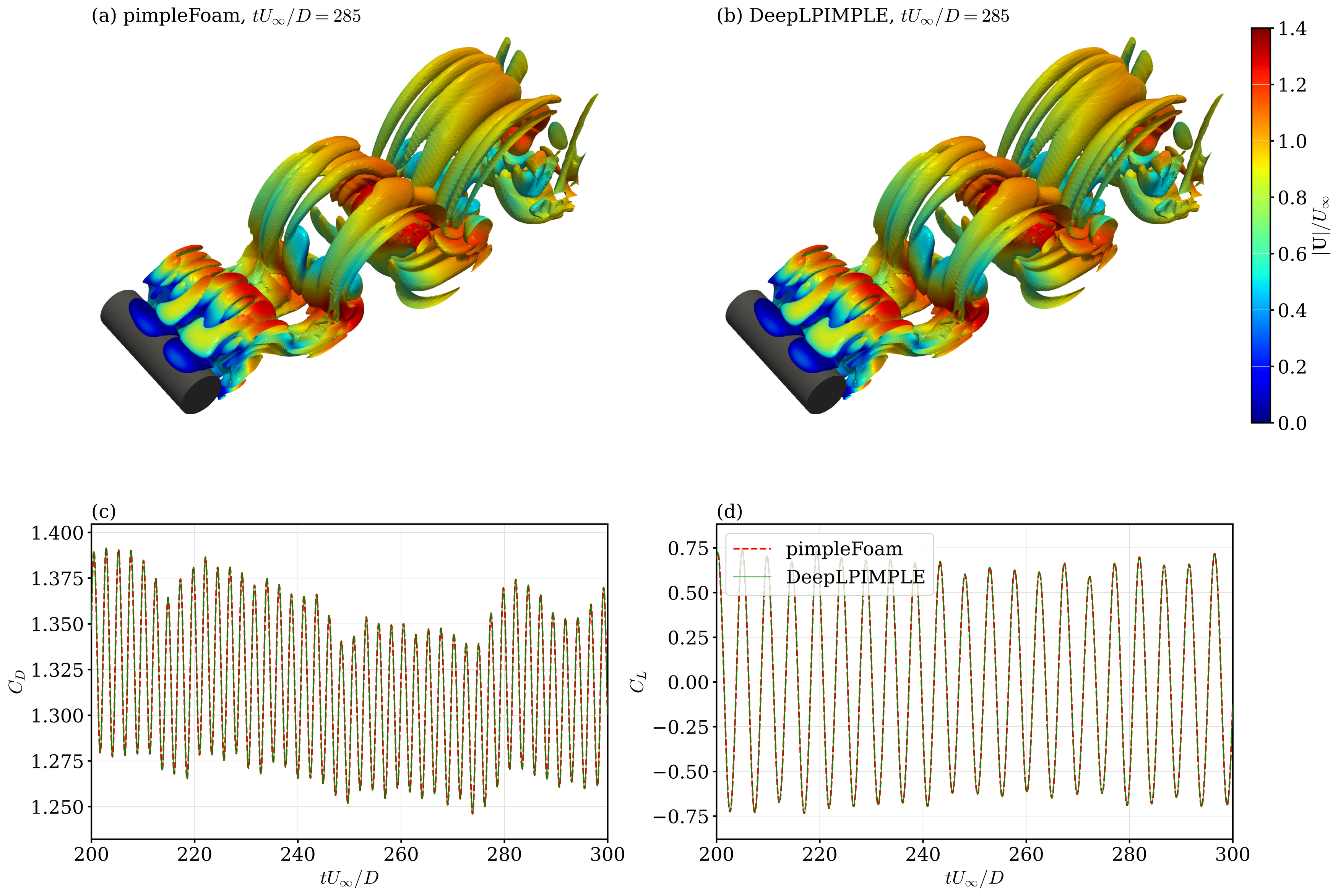}
\caption{Three-dimensional cylinder wake at $Re = 300$. (a)-(b) Instantaneous iso-surfaces of streamwise vorticity $\omega_x D/U_\infty = \pm 0.3$ colored by $|\mathbf{U}|/U_\infty$ at $tU_\infty/D = 285$, computed with (a) \texttt{pimpleFoam} and (b) \texttt{DeepLPIMPLE}. (c) Drag and (d) lift coefficient histories.}
\label{fig:validation3D}
\end{figure}

Before the acceleration is assessed, the baseline configuration is validated against reference data, and the hybrid solver is checked to reproduce the same flow. \Cref{tab:validation} compares the time-averaged drag coefficient $\overline{C}_D$, the lift fluctuation, and the Strouhal number $St$ obtained with \texttt{pimpleFoam} and \texttt{DeepLPIMPLE} with reference values, and \cref{fig:validation2D,fig:validation3D} show the corresponding flows computed by the two solvers. 
\begin{table}
    \centering
    \small
    \caption{Validation of the two test cases. $\hat{C}_L$ denotes the amplitude of the lift coefficient. The deviation is computed from the unrounded values as $|\texttt{DeepLPIMPLE} - \texttt{pimpleFoam}| / |\texttt{pimpleFoam}| \times 100$.}
    \label{tab:validation}
    \begin{tabular}{lcccc}
    \toprule
    \textbf{Metric} & \textbf{\texttt{pimpleFoam}} & \textbf{\texttt{DeepLPIMPLE}} & \textbf{Deviation (\%)} & \textbf{Reference} \\
    \midrule
    \multicolumn{5}{l}{\textit{2D circular cylinder, $Re = 100$; reference: \citet{Behr1995}}} \\
    \midrule
    $\overline{C}_D$ & $1.473$ & $1.473$ & $6.8 \times 10^{-4}$ & 1.455-1.473 \\
    $\hat{C}_L$ & $0.369$ & $0.369$ & $5.4 \times 10^{-3}$ & 0.388-0.395 \\
    $St$ & $0.174$ & $0.174$ & $0$ & 0.171-0.174 \\
    \midrule
    \multicolumn{5}{l}{\textit{3D circular cylinder, $Re = 300$; reference: \citet{Jiang2016}}} \\
    \midrule
    $\overline{C}_D$ & $1.308$ & $1.308$ & $7.6 \times 10^{-4}$ & $1.296$ \\
    $C_{L,\mathrm{rms}}$ & $0.480$ & $0.480$ & $8.3 \times 10^{-3}$ & $0.465$ \\
    $St$ & $0.205$ & $0.205$ & $0$ & $0.204$ \\
    $\lambda_z/D$ & $0.785$ & $0.785$ & $0$ & $0.82-0.86$\\
    \bottomrule
    \end{tabular}
\end{table}
In 2D, the reference is the study of \citet{Behr1995}, who quantified the influence of the lateral boundaries on the flow at $Re = 100$. Their narrowest domain, of total width $9D$ with slip lateral boundaries, matches the blockage ratio and the symmetry planes of the present configuration, so that the comparison is not biased by confinement, which at this blockage raises the drag and the Strouhal number by about 6\% and 5\%, respectively, relative to a domain of width $32D$. The drag coefficient and the Strouhal number lie within 0.3\% of the reference ranges, whereas the lift amplitude is about 5\% below the lower reference value. This quantity is more sensitive than the drag and the Strouhal number to the spatial resolution and to the numerical dissipation, which differ between the present finite-volume discretization and the stabilized finite-element formulation of \citet{Behr1995}, and a deviation of this order is therefore not unusual.

In 3D, the validation is carried out on the fine mesh, whose larger lateral extent reduces the confinement, and the primary reference is the three-dimensional DNS of \citet{Jiang2016} at $Re = 300$ (finite volume, blockage $2.5\,\%$, spanwise extent $12D$); the B-spline simulations of \citet{Kravchenko1999} (domain radius $30D$, spanwise extent $2D$) provide a second, independent reference, with $\overline{C}_D = 1.28$, $C_{L,\mathrm{rms}} = 0.40$, and $St = 0.203$. The spanwise wavelength of the mode~B structures is compared with the Floquet value $\lambda_z = 0.822D$ of \citet{Barkley1996} and the value $\lambda_z \approx 0.86D$ observed by \citet{Jiang2016}; since the spanwise extent of the present domain is $L_z = \pi D$, only the discrete wavelengths $\lambda_z = \pi D/n$ can develop. The dominant spanwise wavelength, $\lambda_z = \pi D/4 = 0.785D$, is the admissible value that is closest to the mode~B wavelength. Although this mode is also present in the initial perturbation (\cref{sec:setup:cases}), the perturbation excites all modes from $n = 1$ to $8$ with amplitudes that do not favor $n = 4$. Moreover, the spanwise spectrum of $\omega_x$ is dominated by $n = 1$ during the transient, and $n = 4$ emerges only once the wake has become fully three-dimensional. The selection of $n = 4$ is therefore governed by the wake instability rather than by the initial condition, whose main effect is to shorten the transient.

The deviation between the two solvers, finally, quantifies the effect of the learned initial guess on the converged flow. As expected, this deviation remains of the order of the outer-loop tolerance for all the quantities of \cref{tab:validation}, since the network only provides the initial guess and the PIMPLE loop then iterates until the same convergence criteria as in \texttt{pimpleFoam} are met. The guess therefore changes the number of outer iterations, not the converged solution.

\section{Results}
\label{sec:results}
\subsection{Upper bounds on the attainable speedup}
\label{sec:results:bounds}
\begin{figure}
\centering
\includegraphics[width=0.92\linewidth]{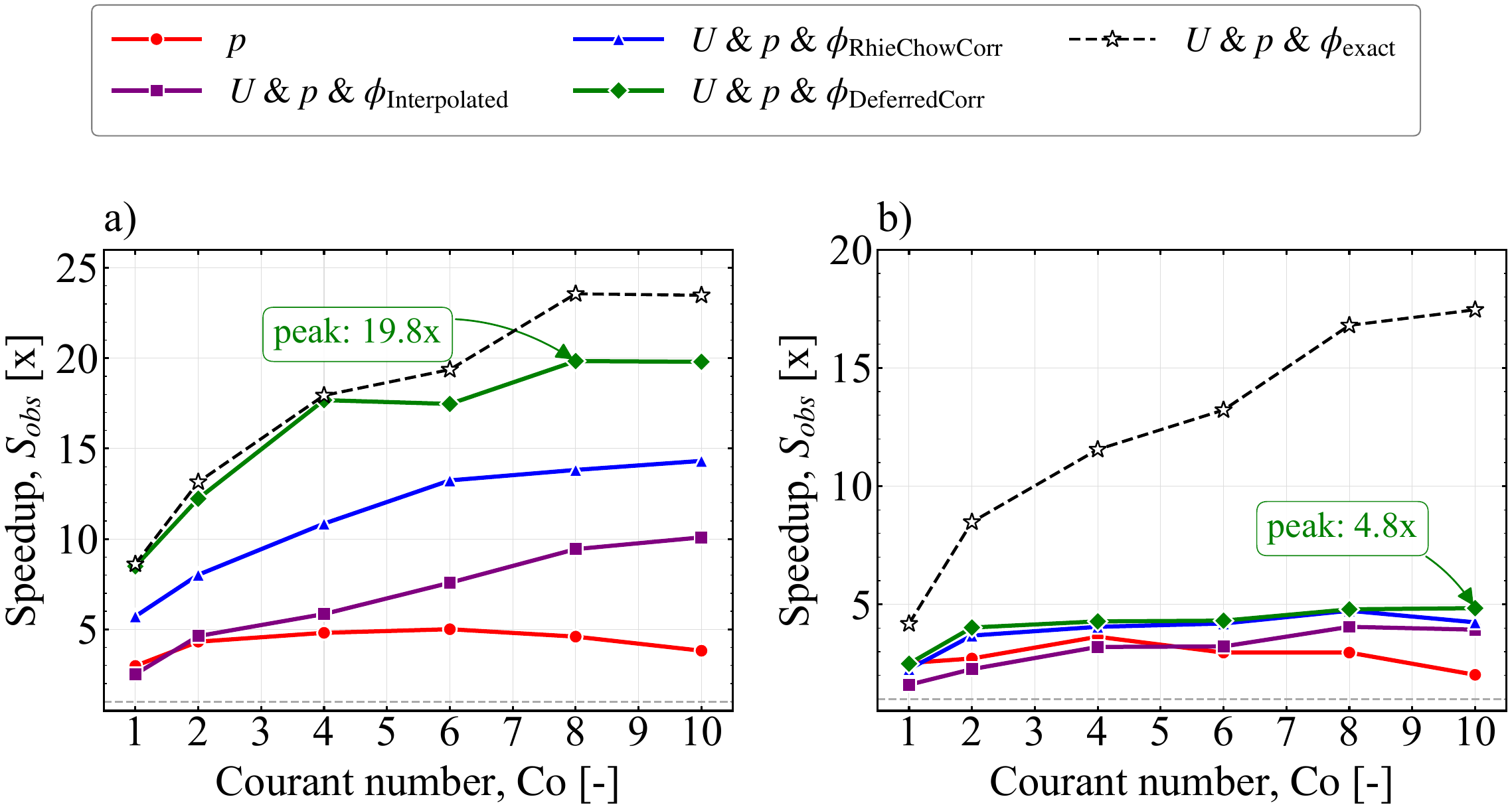}
\caption{Observed speedup $S_{\mathrm{obs}}$ using perfect guess as a function of the Courant number for the four injection modes: (a) 2D cylinder at $Re = 100$ (200\,k cells); (b) 3D cylinder at $Re = 300$ (630\,k cells). In the legend, $p$ denotes \texttt{GUESS\_P}, and $U$ \& $p$ with $\phi_{\mathrm{Interpolated}}$, $\phi_{\mathrm{RhieChowCorr}}$, and $\phi_{\mathrm{DeferredCorr}}$ denote \texttt{GUESS\_UP}, \texttt{GUESS\_UP\_RC}, and \texttt{GUESS\_UP\_DC}, respectively. The dashed line ($\phi_{\mathrm{exact}}$) is the exact-flux reference, in which the converged baseline flux is injected instead of being corrected.}
\label{fig:bounds}
\end{figure}

The diagnostic framework of \cref{sec:method:perfPimple} was applied to both test cases, on the 200\,k mesh in 2D and on the 630\,k mesh in 3D, at $\mathrm{Co}_{\mathrm{max}} = 1$, 2, 4, 6, 8, and 10. \texttt{GUESS\_P} injects the converged pressure alone, whereas the three other modes inject the converged pressure and velocity and differ only in the face flux, which is reconstructed by linear interpolation (\texttt{GUESS\_UP}), by an explicit Rhie-Chow correction (\texttt{GUESS\_UP\_RC}), or by the deferred correction of \cref{eq:flux_deferred} (\texttt{GUESS\_UP\_DC}). An exact-flux reference, which also injects the converged flux, isolates the effect of flux consistency. \Cref{fig:bounds} reports the observed speedup $S_{\mathrm{obs}}$ of each mode, which bounds the speedup that a learned guess of the same fields can reach.

The decomposition of \cref{tab:bounds} shows where this speedup comes from. The solver iteration ratios $s_p$ and $s_{\mathbf{u}}$ remained between 0.82 and 1.38, so that the perfect guess barely shortened the individual linear solves, and the speedup followed instead the ratio $N_{\mathrm{base}}/N_{\mathrm{perf}}$ of outer iterations. In 2D at $\mathrm{Co} = 4$, for instance, the injected run needed 18.5 times fewer outer iterations than the baseline, for an observed speedup of 17.68. The estimate $S_{\mathrm{Amdahl}}$ of \cref{eq:amdahl_pimple} reproduced $S_{\mathrm{obs}}$ within 7\% in 2D and within 15\% in 3D, which supports this decomposition.

\begin{table}
    \centering
    \small
    \setlength{\tabcolsep}{4pt}
    \caption{Decomposition of the upper bounds for \texttt{GUESS\_UP\_DC}. $f_p$ and $f_{\mathbf{u}}$ are the fractions of the baseline wall-clock time spent in the pressure and momentum-predictor solver iterations, and $f_o = 1 - f_p - f_{\mathbf{u}}$ is the non-accelerable fraction. $N_{\mathrm{base}}/N_{\mathrm{perf}}$ is the ratio of the outer-iteration counts of the baseline and of the injected run, and $s_p$ and $s_{\mathbf{u}}$ are the corresponding ratios of the pressure and momentum solver iteration counts. $S_{\mathrm{Amdahl}}$ is the estimate of \cref{eq:amdahl_pimple}, and $S_{\mathrm{obs}}$ the observed speedup.}
    \label{tab:bounds}
    \begin{tabular}{ccccccccc}
    \toprule
    $\mathrm{Co}$ & $f_o$ & $f_{\mathbf{u}}$ & $f_p$ & $N_{\mathrm{base}}/N_{\mathrm{perf}}$ & $s_{\mathbf{u}}$ & $s_p$ & $S_{\mathrm{Amdahl}}$ & $S_{\mathrm{obs}}$ \\
    \midrule
    \multicolumn{9}{l}{\textit{2D cylinder, $Re = 100$}} \\
    \midrule
    1  & 0.809 & 0.042 & 0.149 &  8.54 & 0.91 & 1.38 &  8.87 &  8.49 \\
    2  & 0.821 & 0.043 & 0.136 & 12.44 & 0.98 & 1.05 & 12.52 & 12.23 \\
    4  & 0.815 & 0.046 & 0.139 & 18.51 & 0.99 & 1.02 & 18.56 & 17.68 \\
    6  & 0.801 & 0.053 & 0.146 & 18.44 & 1.00 & 1.09 & 18.66 & 17.47 \\
    8  & 0.798 & 0.048 & 0.154 & 19.46 & 1.01 & 1.14 & 19.85 & 19.84 \\
    10 & 0.782 & 0.051 & 0.167 & 19.59 & 1.02 & 1.25 & 20.30 & 19.80 \\
    \midrule
    \multicolumn{9}{l}{\textit{3D cylinder, $Re = 300$}} \\
    \midrule
    1  & 0.829 & 0.044 & 0.127 & 2.54 & 0.92 & 1.08 & 2.55 & 2.49 \\
    2  & 0.830 & 0.044 & 0.126 & 3.50 & 0.82 & 0.97 & 3.45 & 4.02 \\
    4  & 0.812 & 0.046 & 0.142 & 4.30 & 0.87 & 1.00 & 4.27 & 4.31 \\
    6  & 0.803 & 0.049 & 0.148 & 4.35 & 0.84 & 1.02 & 4.32 & 4.19 \\
    8  & 0.794 & 0.052 & 0.154 & 4.52 & 0.90 & 1.02 & 4.50 & 4.79 \\
    10 & 0.780 & 0.057 & 0.163 & 5.01 & 0.90 & 1.06 & 5.03 & 4.84 \\
    \bottomrule
    \end{tabular}
\end{table}

\subsubsection*{Role of the flux correction}
The flux correction, more than the choice of injected fields, sets the attainable speedup. With a linearly interpolated flux, an exact velocity performed worse than the pressure alone at low Courant numbers: at $\mathrm{Co} = 1$, the bound fell from 2.98 to 2.52 in 2D and from 2.52 to 1.60 in 3D. The interpolated fluxes are not consistent with the injected velocity, and the solver spends its first outer iterations restoring this consistency.

Both corrections largely removed this penalty, and the deferred correction gave the highest bound of the velocity-injection modes at every Courant number, on average 15.9 in 2D and 4.1 in 3D, against 11.0 and 3.9 for the Rhie-Chow correction. This advantage stems from the momentum coefficients. The Rhie-Chow expression evaluates them from the convective fluxes of the previous time step and therefore corrects the flux with an approximate operator, whereas the deferred correction transports the exact flux correction of the latest converged state.

The exact-flux reference locates the remaining limitation. In 2D, the deferred correction reached 84\% to 99\% of its bound, whereas in 3D it reached only 60\% at $\mathrm{Co} = 1$ and 28\% at $\mathrm{Co} = 10$, where this reference rose to 17.5. With an exact flux, the 3D case would thus offer a margin comparable to that of the 2D case so that its lower bound is set by the flux correction rather than by the solver.

\subsubsection*{Dependence on the Courant number}
The bounds of the velocity-injection modes generally increased with the Courant number. Larger time steps move the solution further between consecutive steps so that the baseline needs more outer iterations and a perfect guess removes more of them. The bound of the deferred correction rose from 8.5 at $\mathrm{Co} = 1$ to about 19.8 at $\mathrm{Co} = 8$ and 10 in 2D, and from 2.5 to 4.8 in 3D. Since $f_o$ remained close to 0.8 in both cases (\cref{tab:bounds}), the lower 3D bound does not reflect a larger non-accelerable fraction but the flux limitation revealed by the exact-flux reference.

\subsubsection*{Implications for the learned model}
Two requirements follow for the learned model. It must predict the velocity as well as the pressure, since an exact pressure alone caps the bound at 5.01 in 2D and 3.63 in 3D, and it must initialize the flux consistently, since an interpolated flux can make the guess worse than the pressure alone. \texttt{DeepLPIMPLE} meets both requirements (\cref{sec:method:framework,sec:method:flux}), and the bounds of the deferred correction serve as the reference for the trained model in \cref{sec:results:ml_vs_bound}.

\subsection{Quality of the learned initial guess}
\label{sec:results:guess}
\begin{figure}
\centering
\includegraphics[width=0.92\linewidth]{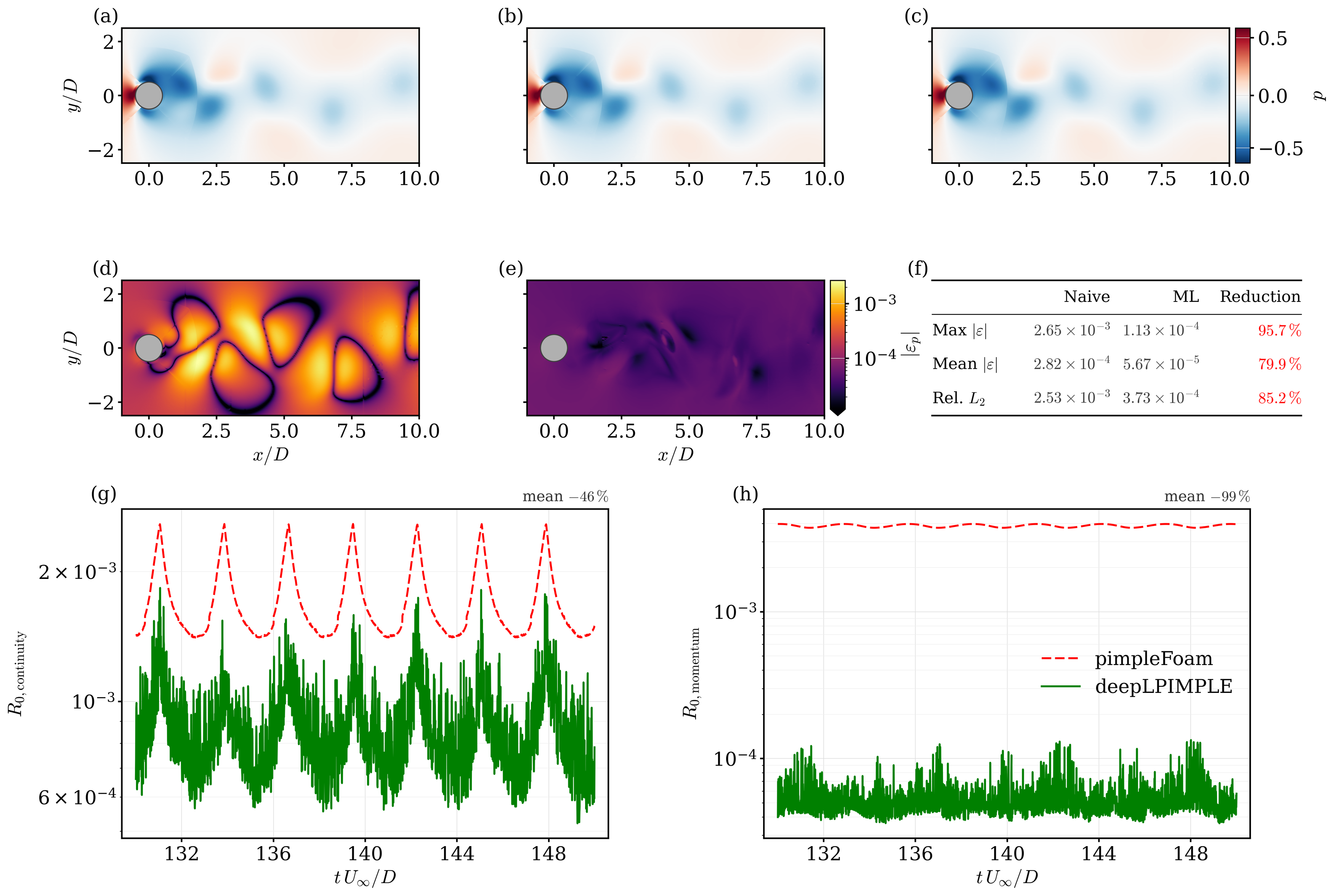}
\caption{Quality of the learned initial guess for the 2D cylinder at $Re = 100$ and $\mathrm{Co} = 1$. (a) Zeroth-order guess $p^{n-1}$ used by the baseline, (b) learned guess, and (c) converged pressure $p^n$, at the same time step. (d, e) Absolute pressure error $|\varepsilon_p|$ of the zeroth-order and learned guesses with respect to $p^n$, on a common logarithmic scale. (f) Maximum, mean, and relative $L_2$ norms of $\varepsilon_p$ for the zeroth-order (Naive) and learned (ML) guesses, with the corresponding reduction. (g, h) Initial residuals of the continuity and momentum equations for \texttt{pimpleFoam} and \texttt{DeepLPIMPLE}, with the mean reduction indicated above each subplot.}
\label{fig:guessCo1}
\end{figure}

\begin{figure}
\centering
\includegraphics[width=0.92\linewidth]{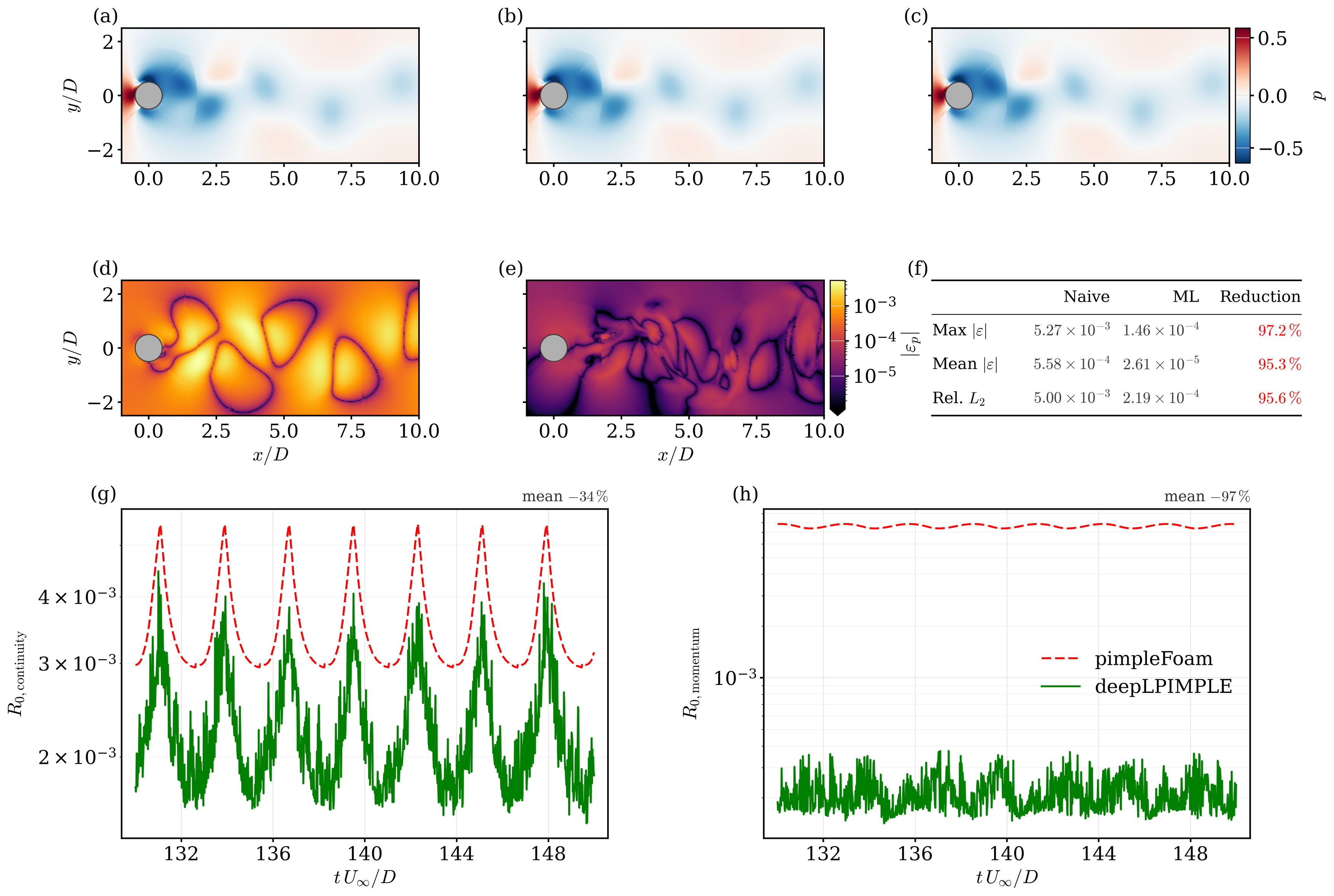}
\caption{Quality of the learned initial guess for the 2D cylinder at $Re = 100$ and $\mathrm{Co} = 4$. Panels as in \cref{fig:guessCo1}.}
\label{fig:guessCo4}
\end{figure}

The accuracy of the learned guess was assessed during the online phase on the 200\,k mesh at $\mathrm{Co} = 1$ and 4 (\cref{fig:guessCo1,fig:guessCo4}), at two levels: the pointwise error of the predicted pressure, and the initial residuals of the continuity and momentum equations, which drive the outer iterations.

The learned guess removes the coherent structure of the zeroth-order error. This error forms large lobes that follow the vortices of the wake (\cref{fig:guessCo1}d, \cref{fig:guessCo4}d), as the trace of the advection of the vortex street over one time step, whereas the error of the learned guess was nearly uniform, at about $10^{-4}$, at $\mathrm{Co} = 1$ (\cref{fig:guessCo1}e). The relative $L_2$ error fell accordingly from $2.53 \times 10^{-3}$ to $3.73 \times 10^{-4}$, a reduction of 85\%.

This reduction grew with the time step. From $\mathrm{Co} = 1$ to 4, the relative error of the zeroth-order guess doubled, to $5.00 \times 10^{-3}$, whereas that of the learned guess decreased, to $2.19 \times 10^{-4}$, so that the reduction rose from 85\% to 96\%. A plausible explanation is that the larger increments at $\mathrm{Co} = 4$ stand further above the error floor of the network, which dominates the remaining error at $\mathrm{Co} = 1$.

The initial residuals reveal an asymmetry between the two equations. The learned guess reduced the momentum residual by 99\% at $\mathrm{Co} = 1$ and 97\% at $\mathrm{Co} = 4$, but the continuity residual by only 46\% and 34\% (\cref{fig:guessCo1}g, \cref{fig:guessCo4}g, \cref{fig:guessCo1}h, \cref{fig:guessCo4}h). It lowered the continuity residual without removing its peaks, which occur at twice the shedding frequency, and added step-to-step fluctuations that are absent from the baseline.

This asymmetry is consistent with the spectral bias of the MLP \citep{Rahaman2019}. The continuity residual, which is the residual of the pressure equation, weighs the guess error with the discrete Laplacian, which amplifies short wavelengths. A network that captures the smooth part of the increment but leaves small-scale noise, as the step-to-step fluctuations suggest, therefore reduces the field error far more than this residual. The momentum matrix, dominated by its temporal term, weights the velocity error more uniformly.

\subsection{Classical and effective speedup}
\label{sec:results:speedup}
\begin{figure}
\centering
\includegraphics[width=0.96\linewidth]{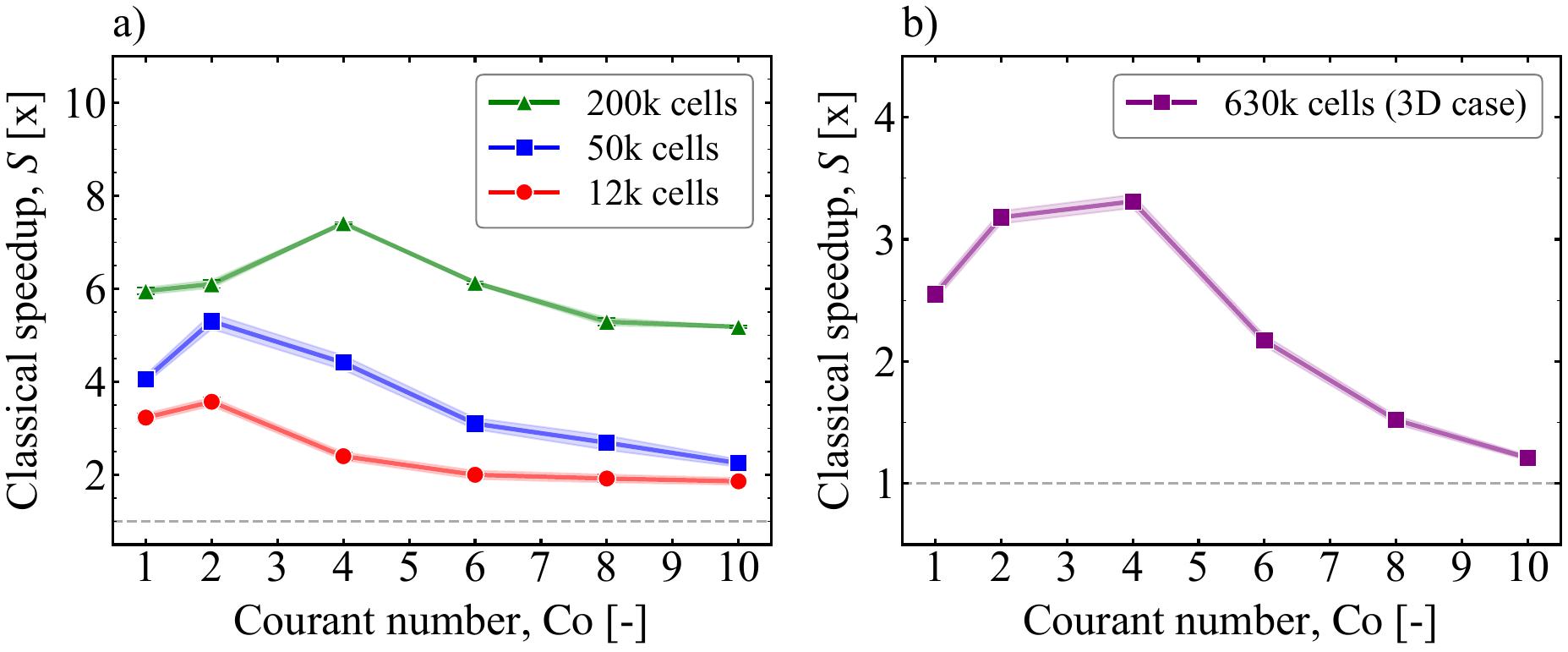}
\caption{Classical speedup $S$ of \texttt{DeepLPIMPLE} as a function of the Courant number: (a) 2D cylinder at $Re = 100$ on the three meshes; (b) 3D cylinder at $Re = 300$ (630\,k cells). The error bars and the shaded bands indicate the standard deviation of the measured speedup over 10 runs, and the dashed line marks $S = 1$.}
\label{fig:classicSpeedup}
\end{figure}

The trained model was run on the three 2D meshes and on the coarse 3D mesh. \Cref{fig:classicSpeedup} reports the classical speedup $S$ of \cref{eq:speedup_classic}, which excludes the cost of the model and is therefore comparable with the values published in the literature.

In every configuration, $S$ peaked at $\mathrm{Co} = 2$ or 4 and then decreased, for instance, from 5.30 at $\mathrm{Co} = 2$ to 2.25 at $\mathrm{Co} = 10$ on the 50\,k mesh, whereas the bounds of \cref{sec:results:bounds} kept increasing. The decline at large Courant numbers therefore comes from the learned guess and not from a lack of margin in the solver. The diagnostics of \cref{sec:results:guess} point to the continuity residual: from $\mathrm{Co} = 1$ to 4, the field error of the learned guess decreased, but the reduction of the continuity residual fell from 46\% to 34\%, which anticipates the decline of $S$ at larger Courant numbers.

The speedup grew with the mesh resolution. Its peak doubled from 3.57 on the 12\,k mesh to 7.41 on the 200\,k mesh, together with the outer-iteration reduction, which rose from 72.8\% to 88.2\% (\cref{tab:ML_performance}). The 3D cylinder reached a lower peak, 3.31 at $\mathrm{Co} = 4$, which reflects its narrower margin: the bound at this Courant number is 4.28, against 17.68 in 2D.

\begin{figure}
\centering
\includegraphics[width=0.95\linewidth]{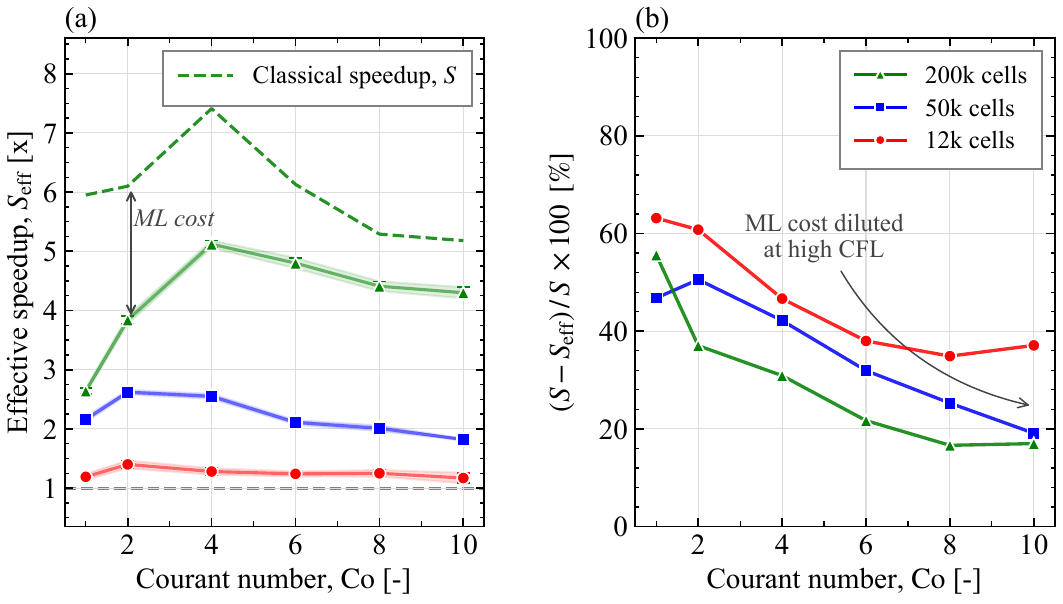}
\caption{Effective speedup of \texttt{DeepLPIMPLE} for the 2D cylinder at $Re = 100$, on the three meshes. (a) Classical speedup $S$ and effective speedup $S_{\mathrm{eff}}$ as functions of the Courant number. (b) Relative loss $(S - S_{\mathrm{eff}})/S$.}
\label{fig:effectiveSpeedup2D}
\end{figure}

\begin{figure}
\centering
\includegraphics[width=0.95\linewidth]{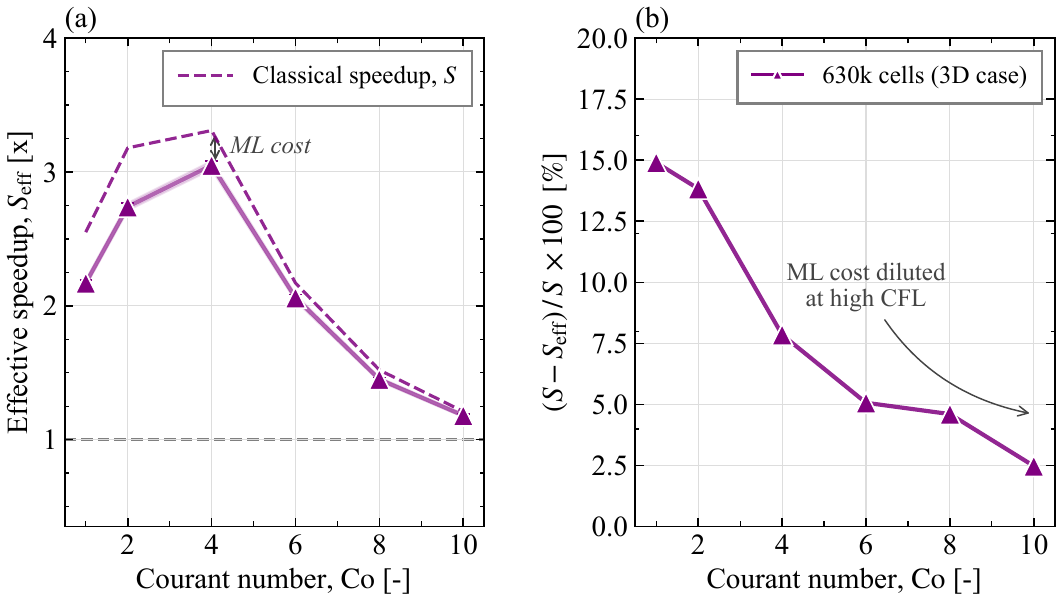}
\caption{Effective speedup of \texttt{DeepLPIMPLE} for the 3D cylinder at $Re = 300$. Panels as in \cref{fig:effectiveSpeedup2D}.}
\label{fig:effectiveSpeedup3D}
\end{figure}

\Cref{fig:effectiveSpeedup2D,fig:effectiveSpeedup3D} compare $S$ with the effective speedup $S_{\mathrm{eff}}$ of \cref{eq:speedup_eff}, which includes data processing, training, and inference.


The cost of the model weighed less as the mesh was refined. At the Courant number of maximum $S$, including this cost, lowered the speedup from 3.57 to 1.40 on the 12\,k mesh, a loss of 61\%, but only from 7.41 to 5.12 on the 200\,k mesh and from 3.31 to 3.05 in 3D. Both the training, which uses 30\% of the cells at each time step, and the inference scale linearly with the number of cells, whereas the solver time per time step grows faster, as the decrease of the inference overhead at $\mathrm{Co} = 2$ from $\eta = 9.81\%$ to 2.52\% between the 12\,k and 200\,k meshes shows (Appendix~\ref{app:allResults}). The relative loss also generally decreased with the Courant number, in 3D from 14.9\% at $\mathrm{Co} = 1$ to 2.5\% at $\mathrm{Co} = 10$ (\cref{fig:effectiveSpeedup3D}b), because each time step then requires more solver work for the same ML model cost.

\Cref{tab:ML_performance} summarizes these results at the Courant number of maximum classical speedup, together with the amortization factor $F$ of \cref{eq:amortization} and the break-even time $\tau^{*}$. The amortization factor remained below unity in all cases, so that every configuration produced a net gain within the measurement window. It nevertheless varied by an order of magnitude: the model consumed 60\% of the time it saved on the 12\,k mesh ($F = 0.60$), against 4\% in 3D ($F = 0.04$).

\begin{table}
    \centering
    \small
    \caption{Performance of \texttt{DeepLPIMPLE} at the Courant number $\mathrm{Co}^{*}$ of maximum classical speedup. $S$ and $S_{\mathrm{eff}}$ are the classical and effective speedups, $F$ is the amortization factor ($F < 1$ indicates a net gain), $\tau^{*}$ is the break-even time in shedding cycles, $\eta$ is the inference overhead, and $R_{\mathrm{outer}}$ is the reduction of the number of PIMPLE outer iterations relative to the baseline.}
    \label{tab:ML_performance}
    \begin{tabular}{lccccccc}
    \toprule
    \textbf{Case} & $\mathrm{Co}^{*}$ & $S$ & $S_{\mathrm{eff}}$ & $F$ & $\tau^{*}$ & $\eta$ (\%) & $R_{\mathrm{outer}}$ (\%) \\
    \midrule
    \multicolumn{8}{l}{\textit{2D cylinder, $Re = 100$}} \\
    \midrule
    12\,k cells & 2 & 3.57 & 1.40 & 0.60 & 8 & 9.81 & 72.79 \\
    50\,k cells & 2 & 5.30 & 2.62 & 0.24 & 2 & 3.51 & 82.83 \\
    200\,k cells & 4 & 7.41 & 5.12 & 0.07 & 1 & 1.58 & 88.23 \\
    \midrule
    \multicolumn{8}{l}{\textit{3D cylinder, $Re = 300$}} \\
    \midrule
    630\,k cells & 4 & 3.31 & 3.05 & 0.04 & 1 & 1.39 & 65.52 \\
    \bottomrule
    \end{tabular}
\end{table}

\subsection{ML performance versus upper bounds}
\label{sec:results:ml_vs_bound}
\begin{figure}
    \centering
\includegraphics[width=0.9\linewidth]{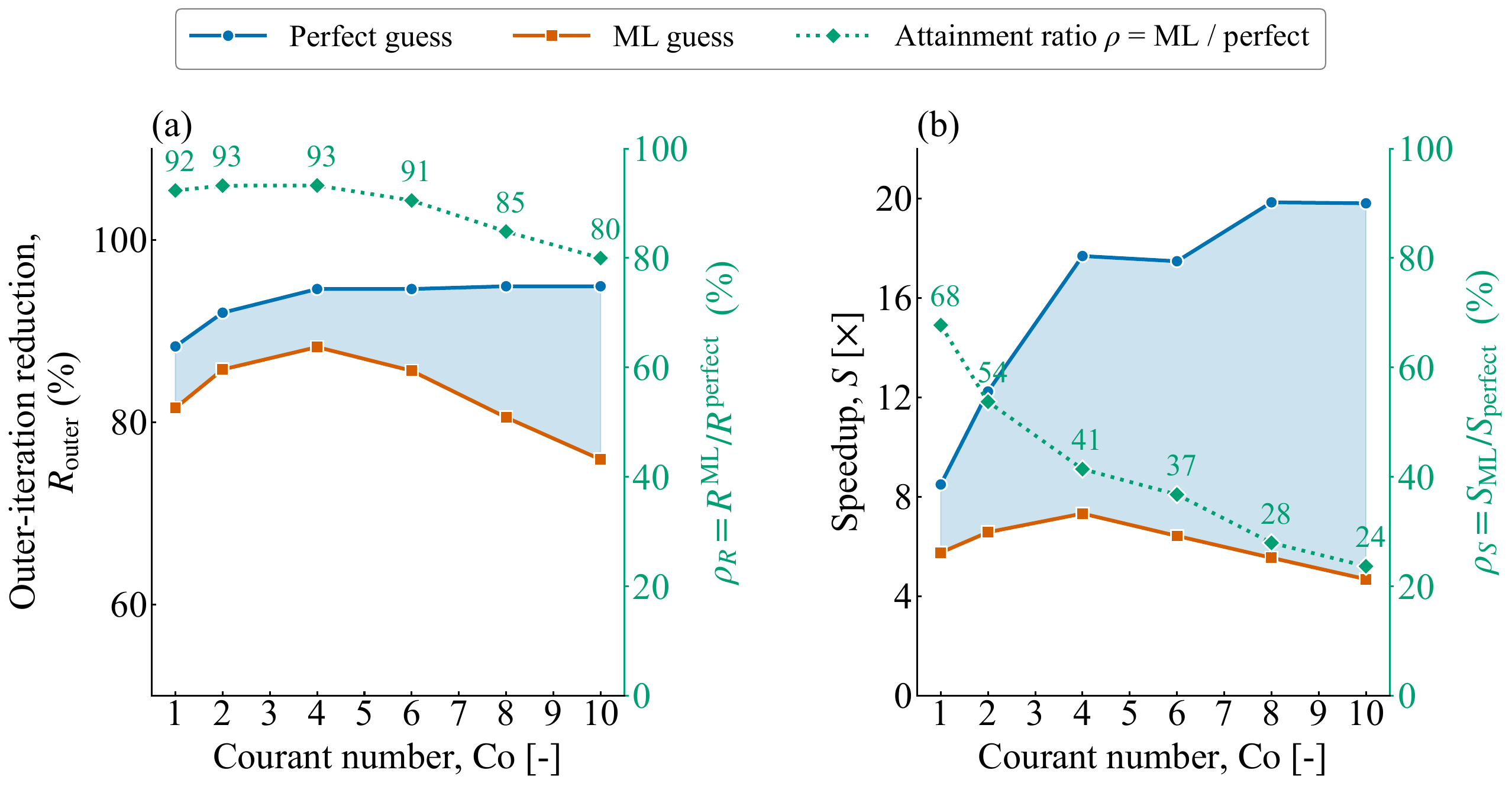}
    \caption{Comparison between the learned initial guess and the perfect guess for the 2D cylinder ($Re = 100$) as a function of the Courant number, over a window of four shedding periods.
    (a)~Reduction of PIMPLE outer iterations $R_{\mathrm{outer}}$ and (b)~speedup $S$ for the perfect and learned guesses; the shaded area is the gap between them.
    The right axes give the attainment ratios $\rho_R =R_{\mathrm{outer}}^{\mathrm{ML}}/R_{\mathrm{outer}}^{\mathrm{perfect}}$ and $\rho_S = S_{\mathrm{ML}}/S_{\mathrm{perfect}}$.}
    \label{fig:MLperform2D}
\end{figure}

\begin{figure}
    \centering
\includegraphics[width=0.9\linewidth]{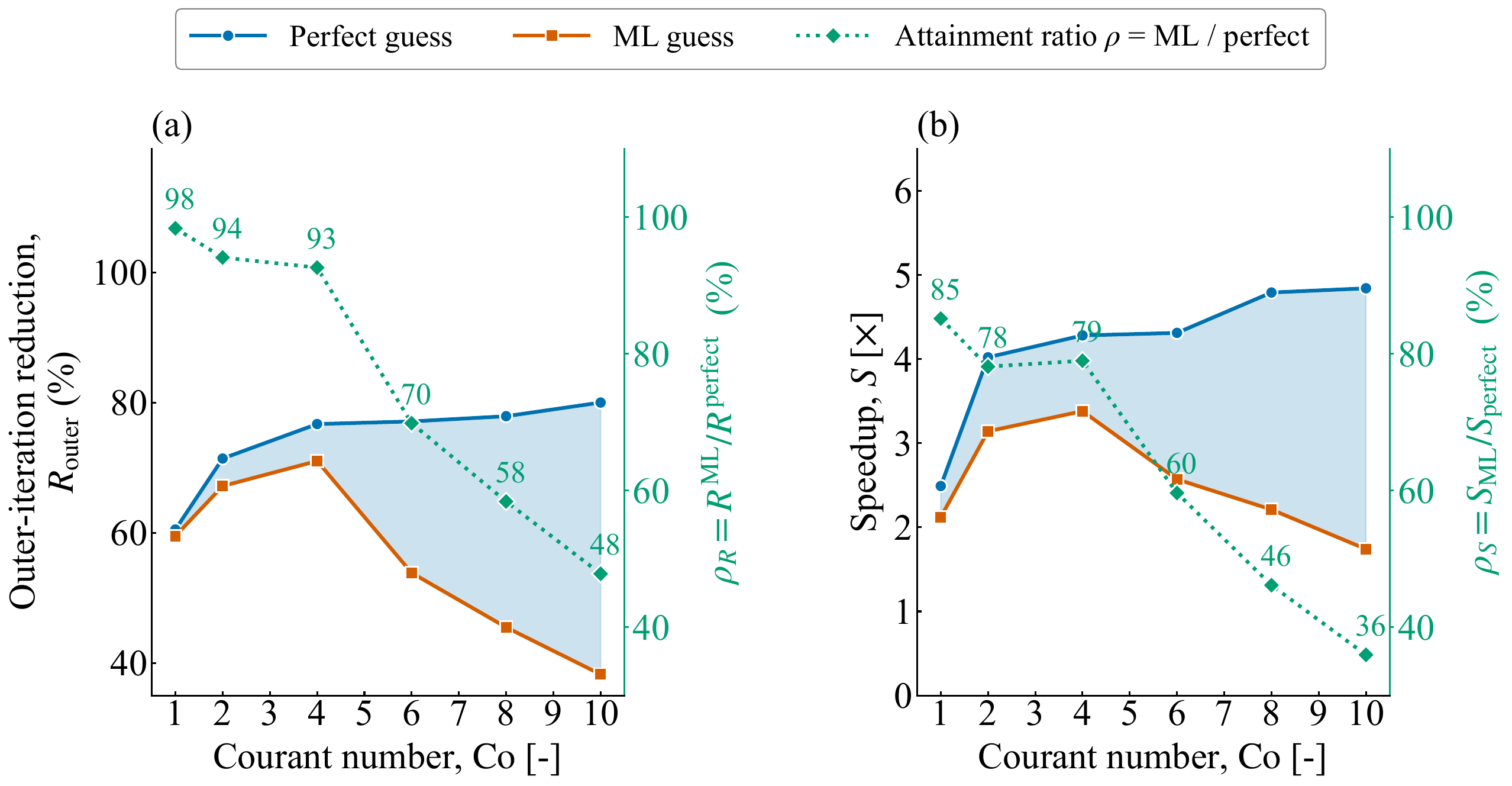}
    \caption{Comparison between the learned initial guess and the perfect guess for the 3D cylinder ($Re = 300$). Panels as in \cref{fig:MLperform2D}.}
    \label{fig:MLperform3D}
\end{figure}

The learned guess was compared with the perfect guess of the deferred correction, which is also the flux correction of \texttt{DeepLPIMPLE}, on the 200\,k mesh in 2D and on the 630\,k mesh in 3D (\cref{fig:MLperform2D,fig:MLperform3D}). Both guesses were evaluated over the same window of four shedding periods, to keep low the storage cost of converged fields. The speedups of the learned guess therefore differ from those of \cref{fig:classicSpeedup}, which are evaluated over the entire measurement window.

Up to $\mathrm{Co} = 4$, the learned guess recovered most of the outer-iteration reduction of the perfect guess but a much smaller share of its speedup: about 93\% of the reduction in 2D, but only 68\% to 41\% of the speedup. Near complete reduction, the speedup varies approximately as $1/(1 - R_{\mathrm{outer}})$, so that small differences in $R_{\mathrm{outer}}$ weigh heavily. At $\mathrm{Co} = 4$, the perfect guess left 5.4\% of the baseline outer iterations and the learned guess 11.8\%, which made its speedup 2.4 times lower despite a gap of only six percentage points in $R_{\mathrm{outer}}$.

Beyond $\mathrm{Co} = 4$, the learned guess departed from the bound in outer iterations as well. At $\mathrm{Co} = 10$, it recovered 80\% of the reduction and 24\% of the speedup in 2D, and 48\% and 36\% in 3D. At moderate Courant numbers, in contrast, it recovered 78\% to 85\% of the speedup in 3D, more than in 2D, because the 3D bound is itself limited by the flux correction that the learned guess shares. The learned guess thus operates close to the bound at moderate Courant numbers and departs from it at large ones, a limitation discussed in \cref{sec:discussion:regime}.

\subsection{Amortization and break-even}
\label{sec:results:amortization}
\begin{figure}
\centering
\includegraphics[width=0.92\linewidth]{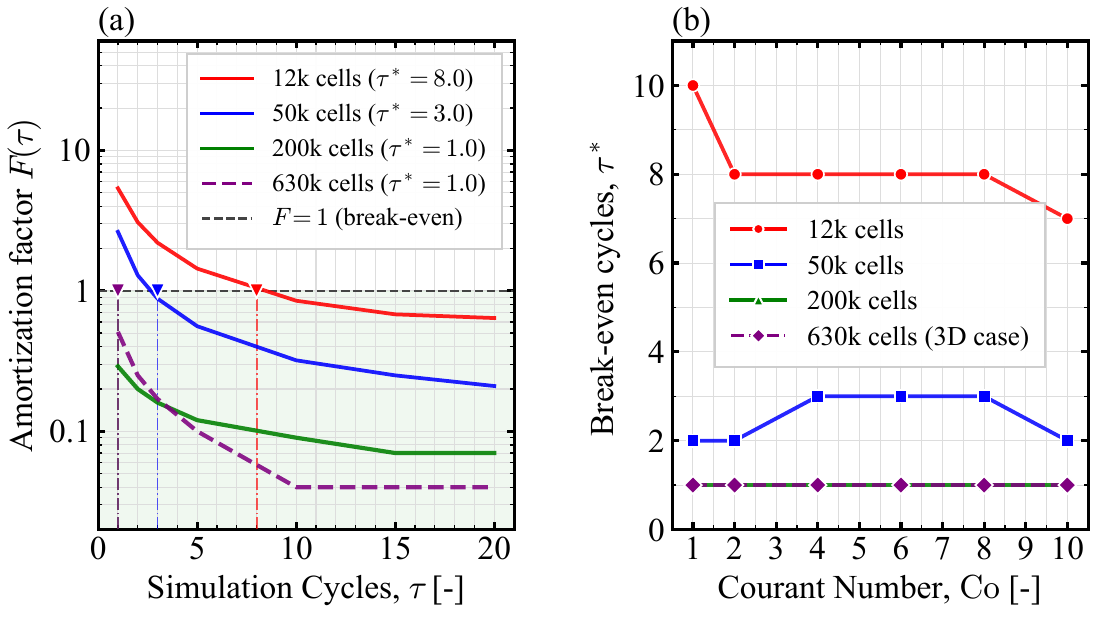}
\caption{Amortization factor $F(\tau)$ for the 2D and 3D cylinders. (a) Evolution with the number $\tau$ of shedding cycles elapsed since $t_{\mathrm{warm}}$, at $\mathrm{Co} = 4$; the shaded region marks $F < 1$, and the triangles mark the break-even time $\tau^{*}$. (b) Break-even time $\tau^{*}$ as a function of the Courant number.}
\label{fig:BreakEven}
\end{figure}

Since the warm-up cost is paid once, whereas the savings accumulate at every time step, the amortization factor varies during the run. \Cref{fig:BreakEven}a shows the cumulative factor $F(\tau)$ at $\mathrm{Co} = 4$, evaluated with the times accumulated over the first $\tau$ shedding cycles after $t_{\mathrm{warm}}$, and \cref{fig:BreakEven}b the resulting break-even time $\tau^{*}$ at each Courant number.

In all configurations, $F(\tau)$ decreased monotonically, most steeply over the first cycles, as the fixed cost of the warm-up was divided by a growing saving, and then approached the ratio of the per-cycle cost of the online training and inference to the per-cycle saving. The mesh set both levels. On the 12\,k mesh, the model cost five times more than it saved after the first cycle and broke even only after eight cycles; whereas on the 200\,k mesh and in 3D, $F$ was already below 0.6 after the first cycle and leveled off at 0.07 and 0.04, respectively.

\Cref{fig:BreakEven}b shows that the break-even time depended only weakly on the Courant number. It remained one cycle at every Courant number on the 200\,k mesh and in 3D, two to three cycles on the 50\,k mesh, and seven to ten cycles on the 12\,k mesh. On the larger meshes, a run of a few tens of cycles thus operates near its final amortization rate over most of its duration; whereas on the 12\,k mesh the run operates at a net loss until the break-even time of seven to ten cycles.

\subsection{Sensitivity to the Reynolds number}
\label{sec:results:reynolds}
To assess whether the acceleration persists when the wake dynamics change, the 2D cylinder was also simulated at $Re = 50$ and 150, on the 200\,k mesh at $\mathrm{Co} = 4$ (\cref{tab:Re_generalization}). Since each run trains its own network from scratch, this test probes the robustness of the procedure rather than the extrapolation of a trained model.

The acceleration persisted over the whole range. The classical speedup decreased from 9.35 at $Re = 50$ to 5.94 at $Re = 150$, but the effective speedup varied less, from 5.67 to 4.84, and the cost of the model was recovered within one shedding cycle at all three Reynolds numbers.

\begin{table}
    \centering
    \small
    \caption{Performance of \texttt{DeepLPIMPLE} for the 2D cylinder at three Reynolds numbers, on the 200\,k mesh at $\mathrm{Co} = 4$. Symbols as in \cref{tab:ML_performance}.}
    \label{tab:Re_generalization}
    \begin{tabular}{ccccc}
    \toprule
    $Re$ & $S$ & $S_{\mathrm{eff}}$ & $\tau^{*}$ & $R_{\mathrm{outer}}$ (\%) \\
    \midrule
    50 & 9.35 & 5.67 & 1 & 90.36 \\
    100 & 7.41 & 5.12 & 1 & 88.23 \\
    150 & 5.94 & 4.84 & 1 & 86.07 \\
    \bottomrule
    \end{tabular}
\end{table}

The decrease of $S$ comes from the learned guess. The outer-iteration reduction fell from 90.4\% to 86.1\%, a small loss that the $1/(1 - R_{\mathrm{outer}})$ dependence of \cref{sec:results:ml_vs_bound} amplifies. This degradation is consistent with the evolution of the wake: as the Reynolds number increases, the shedding frequency rises and the shear layers become thinner \citep{Williamson1996b} so that the increments carry more small-scale content, which the spectral bias of \cref{sec:results:guess} makes harder to capture.

\subsection{Adaptivity to non-stationary conditions}
\label{sec:results:nonstationary}
\Cref{sec:results:reynolds} varied the flow regime from one run to the next; this section examines whether the model adapts when the conditions change within a single run. The three non-stationary inflows of \cref{sec:cases:forced} were applied to the 2D cylinder on the 200\,k mesh at $\mathrm{Co} = 4$. Each run was branched at the forcing onset $t_0 = 130$: the adaptive branch continued the online training of \cref{sec:method:insitu}, whereas the frozen branch kept the parameters reached at $t_0$ and performed inference only. Since both branches share the same history up to $t_0$, their comparison isolates the contribution of the online updates.

\Cref{tab:multifreq} reports the baseline solver and both branches over the unforced and forced windows, and \cref{fig:multifreq_results} shows the time histories for the stochastic forcing. Before $t_0$, the two branches were indistinguishable, with 4.03 outer iterations per time step against 29.90 for the baseline.

Under forcing, the frozen network lost part of its efficiency but remained far more efficient than the baseline. Its initial residual rose by a factor of 2.1 to 2.6, and its speedup fell from 5.85 to between 4.39 and 4.90, a loss of 16\% to 25\%; it nevertheless still required about six times fewer outer iterations than the baseline, under inflows that it had never seen during training. The baseline, in contrast, kept nearly the same number of outer iterations so that this loss comes from the prediction error of a network whose training data no longer represent the flow, and not from a flow that is harder to solve. \Cref{fig:multifreq_results} shows that this error rises in bursts, which coincide with the rapid swings of the drag coefficient (\cref{fig:multifreq_results}a and \cref{fig:multifreq_results}d).

The adaptive network remained within 6\% of its unforced speedup under all three forcings. In outer iterations, which are less sensitive than wall-clock times to the variability of the machine, the forcing added 0.54 to 0.83 iterations per time step to the frozen network but only 0.03 to 0.09 to the adaptive one, so that the online training removed 87\% to 95\% of this excess.

The ordering of the forcings indicates what makes them difficult. For the frozen network, the stochastic forcing was the most penalizing in outer iterations and speedup, although its amplitude and rate of change are the smallest of the three signals (\cref{tab:forcings}); the penalty thus depends on the structure of the signal rather than on its intensity. For the adaptive network, the chaotic forcing was slightly the hardest, with 87\% of the excess removed against 94\% and 95\% for the other two, so that the determinism of the Lorenz signal brought no advantage. Since the chaotic and stochastic signals share the same spectrum, this difference reflects their determinism and amplitude distribution, and the deep, isolated excursions of the chaotic inflow are plausibly the hardest events to track.

\par\medskip
\noindent\begin{minipage}{\linewidth}
  \centering
  \includegraphics[width=0.92\linewidth]{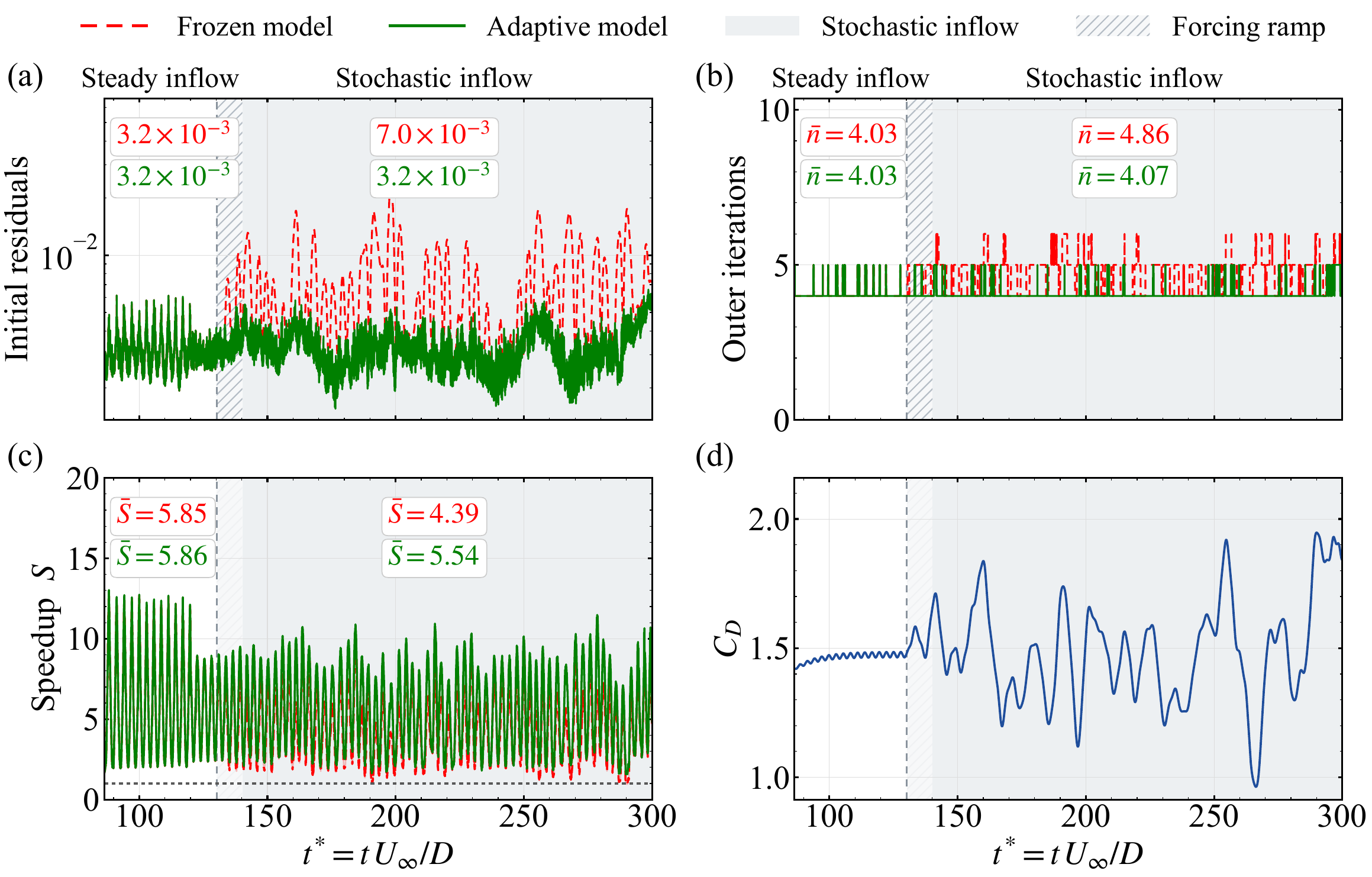}
  \captionof{figure}{Adaptive and frozen networks under the stochastic inflow of \cref{sec:cases:forced}. (a)~Initial residual, sum of the continuity and momentum normalized initial residuals; (b)~number of outer PIMPLE iterations; (c)~speedup per time step relative to \texttt{pimpleFoam}, with the window means indicated in each panel; (d)~drag coefficient.}
  \label{fig:multifreq_results}

  \vspace{1.5em}

  \captionof{table}{Baseline solver (\texttt{pimpleFoam}), adaptive and frozen networks under the three non-stationary inflows of \cref{sec:cases:forced}. Values are averaged over the unforced window $t \in [86.4,\,130]$ and over the forced window $t \in [140,\,300]$, which starts at the end of the ramp. The initial residual is the sum of the continuity and momentum initial residuals, $\bar n$ is the mean number of outer PIMPLE iterations, and $\bar S$ the mean classical speedup over the baseline solver.}
  \label{tab:multifreq}
  \begin{tabular}{lllccc}
    \toprule
    Window & Forcing & Method & Initial residual & $\bar n$ & $\bar S$ [$\times$] \\
    \midrule
    Unforced & --- & pimpleFoam & $1.256\times10^{-2}$ & $29.90$ & $1$ \\
             &     & frozen     & $3.157\times10^{-3}$ & $4.03$  & $5.85$ \\
             &     & adaptive   & $3.157\times10^{-3}$ & $4.03$  & $5.86$ \\
    \midrule
    Forced & Two-frequency & pimpleFoam & $1.202\times10^{-2}$ & $28.61$ & $1$ \\
           &               & frozen     & $8.302\times10^{-3}$ & $4.57$ & $4.90$ \\
           &               & adaptive   & $3.205\times10^{-3}$ & $4.06$ & $5.82$ \\
    \cmidrule(l){2-6}
           & \multicolumn{2}{l}{Ratio frozen / adaptive} & $2.590$ & $1.126$ & $0.842$ \\
    \cmidrule(l){2-6}
           & Chaotic       & pimpleFoam & $1.384\times10^{-2}$ & $29.20$ & $1$ \\
           &               & frozen     & $6.650\times10^{-3}$ & $4.71$  & $4.77$ \\
           &               & adaptive   & $3.168\times10^{-3}$ & $4.12$  & $5.74$ \\
    \cmidrule(l){2-6}
           & \multicolumn{2}{l}{Ratio frozen / adaptive} & $2.099$ & $1.143$ & $0.831$ \\
    \cmidrule(l){2-6}
           & Stochastic    & pimpleFoam & $1.299\times10^{-2}$ & $27.79$ & $1$ \\
           &               & frozen     & $7.036\times10^{-3}$ & $4.86$  & $4.39$ \\
           &               & adaptive   & $3.206\times10^{-3}$ & $4.07$  & $5.54$ \\
    \cmidrule(l){2-6}
           & \multicolumn{2}{l}{Ratio frozen / adaptive} & $2.195$ & $1.194$ & $0.792$ \\
    \bottomrule
  \end{tabular}
\end{minipage}
\par\medskip

\subsection{Parallel scalability}
\label{sec:results:scalability}
\subsubsection*{Parallel implementation}
The parallel training of \cref{sec:method:insitu} is implemented with \texttt{mpi4py} \citep{Dalcin2021}, on the same MPI library as the baseline solver. Since the training data never leave the rank that produced them, the all-reduce operation exchanges only the gradients, whose size is fixed by the architecture of \cref{sec:method:architecture} and is independent of the mesh size. A centralized alternative, in which one process collects the samples and drives the learning, would instead transfer the local fields at every time step, with a communication volume that grows with the number of ranks.

\subsubsection*{Scaling results}
\begin{figure}
    \centering
\includegraphics[width=0.97\linewidth]{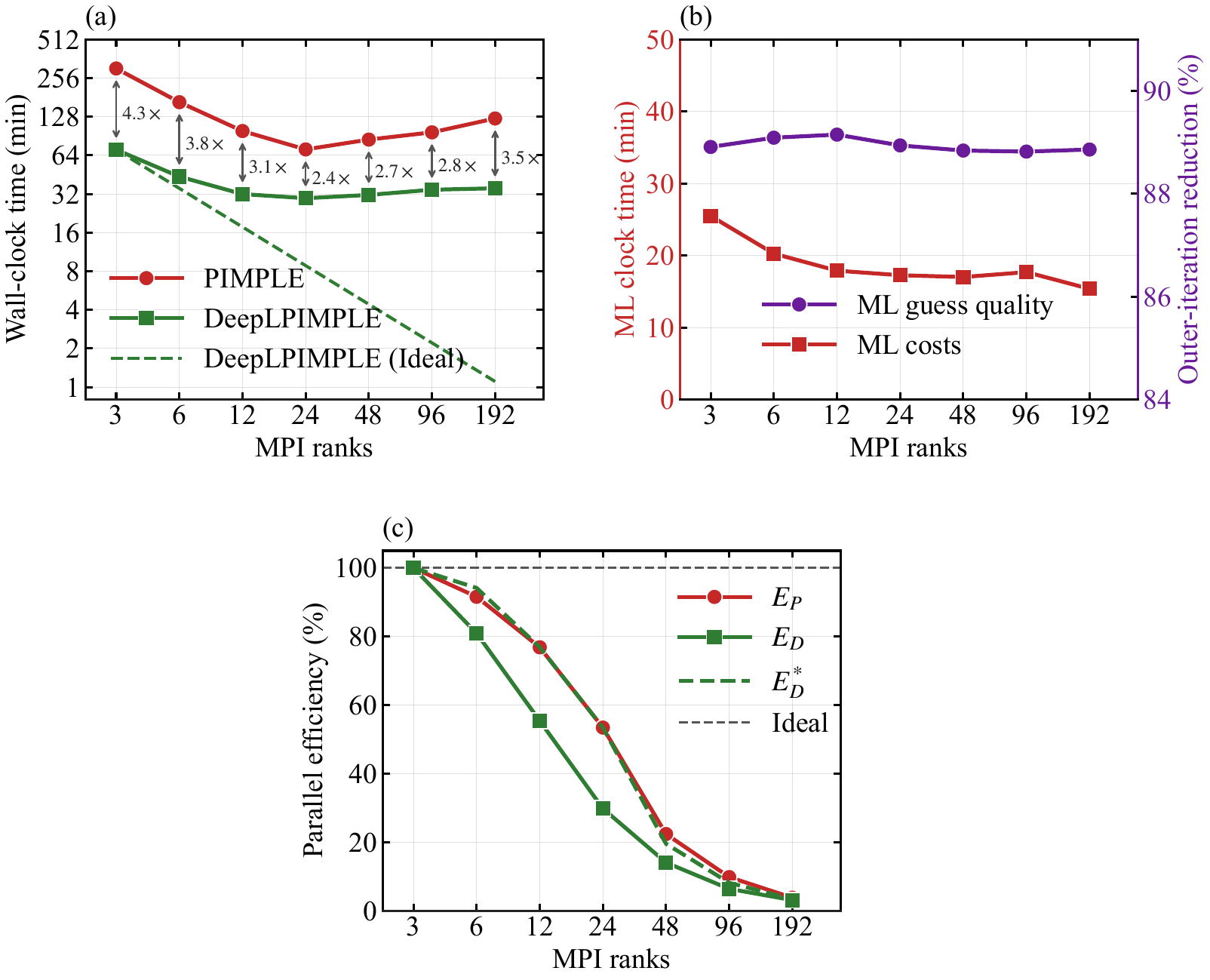}
    \caption{Parallel scalability of \texttt{DeepLPIMPLE} for the 2D cylinder (200\,k cells) at $\mathrm{Co} = 4$. (a)~Wall-clock time of the baseline solver, of \texttt{DeepLPIMPLE}, and ideal scaling of \texttt{DeepLPIMPLE}; the arrows indicate the effective speedup $S_{\mathrm{eff}}$ at each rank count. (b)~Total cost of the model (warm-up and online training) and reduction of PIMPLE outer iterations as functions of the number of MPI ranks. (c)~Parallel efficiency, relative to the smallest rank count, of the baseline solver ($E_P$), of \texttt{DeepLPIMPLE,} including the costs of the model ($E_D$), and of \texttt{DeepLPIMPLE} without it ($E_D^{*}$).}
\label{fig:Scaling_2D}
\end{figure}

\begin{figure}
    \centering
\includegraphics[width=0.97\linewidth]{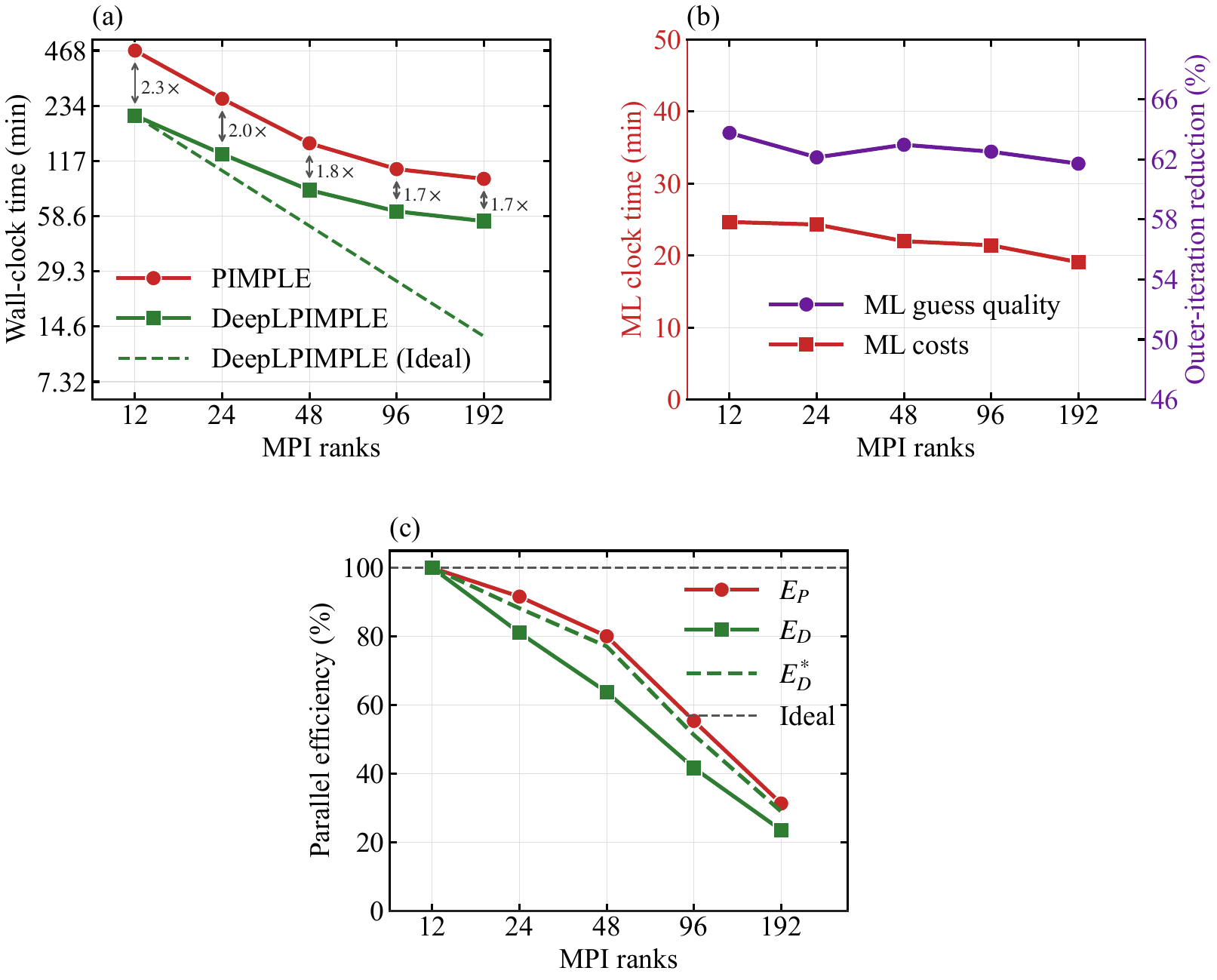}
    \caption{Parallel scalability of \texttt{DeepLPIMPLE} for the 3D cylinder (fine mesh, 1.94\,M cells) at $\mathrm{Co} = 4$. Panels as in \cref{fig:Scaling_2D}.}
    \label{fig:Scaling_3D}
\end{figure}

Scalability was assessed at $\mathrm{Co} = 4$ on the finest 2D mesh, of 200\,k cells, from 3 to 192 ranks, and on the fine 3D mesh, of 1.94\,M cells, from 12 to 192 ranks (\cref{fig:Scaling_2D,fig:Scaling_3D}). Except for the smallest 2D run, the rank counts are multiples of six, the number of NUMA memory domains of the compute node (\cref{sec:setup:numerics}), so that the ranks are distributed evenly over these domains and share the memory bandwidth equally.


The domain decomposition degraded neither the model’s cost nor its quality. The cost of the model decreased with the number of ranks, from 25.5 to 15.4\,min in 2D and from 24.7 to 19.1\,min in 3D (\cref{fig:Scaling_3D}b), and the gradient synchronization remains a small part of it, about 5\% of an online update on 192 ranks in 3D (Appendix~\ref{app:costs}). The outer-iteration reduction stayed between 88.8\% and 89.2\% in 2D and between 61.7\% and 63.8\% in 3D, and the classical speedup decreased only moderately.

The effective speedup nevertheless decreased with the number of ranks, because the cost of the model fell more slowly than the solver time. Since the global mini-batch size is fixed, the number of optimization steps does not decrease with the number of ranks: in 3D, an online update took 699\,ms on 12 ranks and still 550\,ms on 192, whereas an inference call fell from 150 to 23.6\,ms (Appendix~\ref{app:costs}). In 2D, from 3 to 24 ranks, the cost of the model grew from 8\% to 24\% of the baseline time, and $S_{\mathrm{eff}}$ dropped from 4.3 to 2.4; in 3D, $S_{\mathrm{eff}}$ dropped from 2.3 to 1.7. The parallel efficiencies confirm that the loss comes from the model: without its cost, \texttt{DeepLPIMPLE} scaled like the baseline, with $E_D^{*} = E_P = 53\%$ at 24 ranks in 2D, whereas its efficiency, including this cost, fell to $E_D = 30\%$.

Beyond 24 ranks, that is, below about 8000 cells per rank, the 2D baseline itself stopped scaling: the computation per rank became too small to outweigh the communication, which dominated at 192 ranks, with about 1000 cells per rank, and the wall-clock time rose from 71 to 124\,min. The cost of the model, nearly constant at about 17\,min, then weighed less, and $S_{\mathrm{eff}}$ recovered to 3.5. The learned guess is, therefore, most profitable where the solver time remains large compared with the cost of the model, and $S_{\mathrm{eff}}$ remained at least 2.4 in 2D and 1.7 in 3D over the whole range.

\section{Discussion}
\label{sec:discussion}
\subsection{Interpretation of $S$ versus $S_{\mathrm{eff}}$}
\label{sec:discussion:S_vs_Seff}
The gap between the two metrics is substantial. At the Courant number of maximum classical speedup, $S_{\mathrm{eff}}$ lies between 7.9\% and 60.8\% below $S$ (\cref{tab:ML_performance}), so that a ML-based initialization reported at $3.57\times$ delivers $1.40\times$ once its own cost is counted. Since most studies on ML-based initialization report only the equivalent of $S$, their figures describe the algorithmic potential of a strategy rather than the acceleration a user obtains, which makes the methods difficult to rank.

A large $S$ is, moreover, no guarantee of a large $S_{\mathrm{eff}}$. The 12\,k mesh in 2D and the 3D cylinder reach similar classical speedups, 3.57 and 3.31, but their effective speedups differ by more than a factor of two, 1.40 against 3.05, because the cost of the model weighs far more on the inexpensive 2D run. The same divergence appears in parallel, where $S$ decreases only moderately, whereas $S_{\mathrm{eff}}$ falls more sharply with the number of ranks (\cref{sec:results:scalability}). The gap between the two metrics is therefore largest where the solver is cheapest, on small meshes or at large rank counts, and $S$ alone cannot reveal it.

Reporting $S$ together with $S_{\mathrm{eff}}$ and the amortization factor $F$ removes this ambiguity at no additional experimental cost, since the three quantities derive from timings that any implementation already records, and would make the accelerations reported by different studies directly comparable.

\subsection{Regime of applicability}
\label{sec:discussion:regime}
In all configurations, the classical speedup peaks at a moderate Courant number, $\mathrm{Co} = 2$ or 4, and the agreement between the two test cases suggests that this range is a property of the method rather than of a particular case. The comparison with the bounds (\cref{sec:results:ml_vs_bound}) shows that the two sides of this range have different origins. On the low side, the speedup is limited by the margin that the solver leaves, since the bound itself is lowest at $\mathrm{Co} = 1$, where the learned guess recovers its largest share of it. On the high side, the bounds keep rising, whereas the share recovered by the learned guess decreases in speedup as in outer iterations, so that the decline of the measured speedup reflects a loss of prediction accuracy and not a saturation of the algorithmic margin.

This loss has a structural origin. When $\mathrm{Co} > 1$, a flow feature crosses more than one cell within a time step, so that the increment at a given cell depends in part on the state of cells that the model never sees. The cell-local architecture has a receptive field of a single cell, and the information required for an accurate prediction increasingly lies outside it as the time step grows. This interpretation is consistent with the weaker reduction of the continuity residual at $\mathrm{Co} = 4$ than at $\mathrm{Co} = 1$ (\cref{sec:results:guess}), and with the sharper decline of the outer-iteration reduction observed in 3D, where the spanwise structures of the wake add small-scale content to the increments. The limitation is therefore unlikely to be one of network capacity, and increasing the depth or the width of the network is not expected to remove it.

\subsection{Role of the in situ formulation}
\label{sec:discussion:insitu}
The transition from the 2D to the 3D cylinder changes the flow physics, the mesh topology, and the problem size, yet the framework is applied without any modification to its architecture, feature set, or training parameters (\cref{tab:sim_params}). The acceleration nonetheless carries over, with an effective speedup of 3.05 in 3D and between 4.8 and 5.7 across the Reynolds numbers considered in 2D (\cref{sec:results:speedup,sec:results:reynolds}).

We attribute this behavior to the in situ formulation. The training data are generated by the simulation being accelerated so that the model is exposed only to the flow regime it must predict, and no assumption is made about transferability between configurations. An offline approach would instead require a dataset covering the 3D wake, hence precursor simulations on a mesh of comparable size to the target run, and the acceleration would have to repay that cost before yielding any benefit. Here, the equivalent cost is that of the warm-up and online training (\cref{sec:method:insitu}), which is recovered within a single cycle on the two largest meshes and within ten cycles on the smallest one. The cell-local architecture, which does not depend on the mesh topology (\cref{sec:method:architecture}), contributes to the same outcome.

The frozen network also reveals what the model has learned. Trained only on the unforced wake, it still removed about 83\% of the outer iterations under the three forced inflows (\cref{sec:results:nonstationary}), which indicates that the network has learned a mapping between consecutive local increments rather than the particular trajectory of its training data. Two factors favor this generalization. The inputs describe the local evolution of the flow rather than its global state, so that a change of inflow modifies their distribution without changing the relation to be learned, and the forcings modulate the wake without altering its shedding mechanism (\cref{sec:cases:forced}). Whether the mapping transfers to a different flow regime, such as a transition in the wake, remains to be tested.

The same experiment isolates the role of online updates. A network frozen at the forcing onset, which behaves like a model trained once and then deployed, loses 16\% to 25\% of its speedup when the inflow starts to vary, whereas the adaptive network remains within 6\% of its unforced performance. Continuous training thus does more than amortize the initial cost: it keeps the model aligned with a flow that departs from its training data. With a buffer limited to the latest time step, the model acts as a reactive correction that follows the current flow, which explains why the determinism of the chaotic forcing brings no advantage over the stochastic one. The counterpart of this locality, in time as in space, is the limited receptive field discussed in \cref{sec:discussion:regime}.

\subsection{Comparison with prior work}
\label{sec:discussion:comparison}
\Cref{tab:literature} positions \texttt{DeepLPIMPLE} relative to prior initialization strategies. The comparison is only indicative, since the studies differ in solvers, hardware, and flow cases, and in the quantity they accelerate, from a single pressure corrector to the full time step.

\begin{table}
    \centering
    \footnotesize
    \setlength{\tabcolsep}{3pt}
    \caption{Comparison of \texttt{DeepLPIMPLE} with prior initialization strategies. The values are those reported in the cited studies and are only indicative, since the solvers, the hardware, and the accelerated quantity differ. For the classical methods, the reported times include the cost of the initial guess, so that $S_{\mathrm{eff}} = S$. For \texttt{DeepLPIMPLE}, the values correspond to $\mathrm{Co} = 4$, the range in parentheses being the tested one, on the 200\,k mesh in 2D and on the 630\,k mesh in 3D. $^{a}$First pressure corrector only: 3 with a Gauss-Seidel solver and 1.25 with GAMG. N.R.: not reported; n/a: not applicable.}
    \label{tab:literature}
    \begin{tabular}{>{\raggedright\arraybackslash}p{2.6cm}>{\raggedright\arraybackslash}p{3.0cm}cccc}
    \toprule
    \textbf{Study} & \textbf{Flow case} & $S$ & $S_{\mathrm{eff}}$ & \textbf{Online} & $\mathrm{Co}$ \\
    \midrule
    \multicolumn{6}{l}{\textit{Classical initial guesses}} \\
    \midrule
    \citet{Fischer1998} & 2D, 3D flows & up to 2 & up to 2 & n/a & N.R. \\
    \citet{Austin2021} & 3D fence, small $\Delta t$ & 1.5 to 1.9 & 1.5 to 1.9 & n/a & $\ll 1$ \\
    \citet{Austin2021} & 3D fence, max. $\Delta t$ & 1.03 to 1.27 & 1.03 to 1.27 & n/a & $\mathrm{Co}$ limit \\
    \midrule
    \multicolumn{6}{l}{\textit{Machine learning}} \\
    \midrule
    \citet{Jeon2024} & Buoyant flow & 11 & 1.9 & \checkmark & N.R. \\
    \citet{Sousa2024} & 2D cylinders & 8 & N.R. & $\times$ & $< 1$ (PISO) \\
    \citet{Caron2024} & 2D buoyant plume & 1.25 to 3$^{a}$ & N.R. & $\times$ & $< 1$ (PISO) \\
    \midrule
    \texttt{DeepLPIMPLE} & 2D cylinder, $Re = 100$ & 7.41 & 5.12 & \checkmark & 4 (1 to 10) \\
    \texttt{DeepLPIMPLE} & 3D cylinder, $Re = 300$ & 3.31 & 3.05 & \checkmark & 4 (1 to 10) \\
    \bottomrule
    \end{tabular}
\end{table}

Classical techniques set the reference for an inexpensive initial guess. Projection reduces the solution time by up to a factor of two \citep{Fischer1998}, and the stabilized polynomial extrapolation of \citet{Austin2021} reaches speedups of 1.5 to 1.9 on a GPU spectral-element solver, at a cost of about one tenth of a single Krylov iteration, so that its classical and effective speedups coincide. These speedups, however, are obtained with a time step about twenty times smaller than the stability limit. At the largest stable time step, extrapolation yields only 1.03 to 1.27, and in the least restrictive case, none of the tested methods does much better than the solution of the previous time step \citep{Austin2021}. \texttt{DeepLPIMPLE} behaves in the opposite way, since it is most effective at moderate Courant numbers, $\mathrm{Co} = 2$ to 4, where its effective speedup reaches 5.12 in 2D and 3.05 in 3D, with all costs included. The difference results from what is predicted. An extrapolation combines past snapshots linearly and struggles to follow the non-linear evolution of the flow over a large time step, whereas the learned increment adapts to the current flow (\cref{sec:discussion:insitu}). On the present 2D cylinder (200\,k cells), a first-order extrapolation yielded speedups of 2.27, 1.21, and 0.96 at $\mathrm{Co} = 1$, 4, and 10, against effective speedups of 2.64, 5.12, and 4.30 for \texttt{DeepLPIMPLE}, while the second-order extrapolation oscillated from $\mathrm{Co} = 4$. At $\mathrm{Co} = 1$, the cost of the model offsets most of the advantages of the learned guess, whose classical speedup is 5.95, so that the two methods are nearly equivalent; the net advantage then grows with the time step.

Among machine-learning initializations, the reported speedups are of the same order as those of \texttt{DeepLPIMPLE}, up to 8 for DLpisoFoam \citep{Sousa2024} and between 1.25 and 3 for the first pressure corrector of \citet{Caron2024}, depending on the linear solver. Both studies, however, rely on the PISO algorithm, which is usually run at small time steps, whereas \texttt{DeepLPIMPLE} is assessed for up to $\mathrm{Co} = 10$, and neither reports an effective speedup that includes training costs. In a later study, \citet{Sousa2026} expressed the inference cost as an equivalent number of pressure-correction iterations, which yields average net reductions of these iterations between $-3.4\%$ at $Re = 100$ and $9.2\%$ at $Re = 5000$, the offline training being excluded. RePIT is the only study that reports both speedups, its acceleration falling from 11 to 1.9 once the network updates are counted \citep{Jeon2024}, that is, 17\% of its classical speedup. On the two largest meshes, \texttt{DeepLPIMPLE} retains 69\% of its classical speedup in 2D and 92\% in 3D at the Courant number of maximum $S$.

\subsection{Current limitations}
\label{sec:discussion:limitations}

The present assessment is restricted to laminar flows past a circular cylinder. The 3D case at $Re = 300$ contains three-dimensional and small-scale structures, but it remains a transitional wake rather than a turbulent flow. Extending the method to turbulent flows would raise specific questions. With a RANS model, the initial guess would also have to cover the transported turbulence quantities, whose equations are solved within the same outer loop; whereas, in a large-eddy simulation, the increments would carry broadband small-scale content, which the spectral bias of the MLP makes harder to capture (\cref{sec:results:guess,sec:results:reynolds}). A single geometry, moreover, does not establish the behavior of the method on industrial configurations with complex boundaries.

The cell-local architecture also limits the range of efficient Courant numbers (\cref{sec:discussion:regime}). Supplying each prediction with the state of the immediate neighborhood, through a stencil-based input, would match the support of the model to the distance traveled by the flow during one time step. A compact stencil remains compatible with the halo exchange already performed by the solver and introduces no additional communication in distributed-memory execution. In 3D, the flux correction is a second limitation, since the deferred correction recovers only 28\% to 60\% of the exact-flux bound (\cref{sec:results:bounds}), and a more accurate correction would raise the attainable speedup. Quantifying the gain of either extension is left to future work.

\section{Conclusion and future work}
\label{sec:conclusion}
This work addressed whether an in situ machine-learning framework can reduce the number of outer PIMPLE iterations of a transient incompressible solver, preserve robust convergence, and deliver a net wall-clock gain. The answer is positive for the laminar configurations considered. \texttt{DeepLPIMPLE} embeds a cell-level MLP, trained and queried during the simulation, in the PIMPLE loop of OpenFOAM, and supplies at each time step a learned guess of the velocity and pressure increments together with a consistent face flux. Since only the starting point of the outer loop is modified, the converged solution is unchanged: the drag, lift, and Strouhal number obtained with the learned guess deviate from those of the baseline solver by less than $10^{-2}\%$.

The upper-bound analysis first established what any initial guess can achieve within PIMPLE. The speedup comes almost entirely from the suppression of outer iterations, since the iteration counts of the individual linear solves hardly change, and it depends on the consistency of the face flux rather than on the fields that are injected. Injecting the exact pressure alone caps the speedup at about 5 in 2D and 3.6 in 3D, whereas injecting both fields with the deferred flux correction raises the bound to about 20 in 2D and 4.8 in 3D. In 3D, this bound remains well below the one obtained when the exact flux is also injected so that the flux correction, and not the solver, limits the attainable acceleration.

The trained model then recovers a large share of this margin at moderate Courant numbers. At $\mathrm{Co} = 4$, it reduces the number of outer iterations by 88\% on the finest 2D mesh and by 66\% in 3D, which yields classical speedups of 7.41 and 3.31 and, once data processing, training, and inference are included, effective speedups of 5.12 and 3.05. The cost of the model is recovered within a single shedding cycle on the two largest meshes, and its weight decreases as the mesh is refined, since the solver time grows faster than the number of cells. The method is therefore most beneficial for the larger configurations, whereas on the coarsest 2D mesh the cost of the model absorbs most of the gain. The acceleration persists across flow regimes and conditions. The effective speedup remains between 4.8 and 5.7 from $Re = 50$ to 150, and under non-stationary inflows the online updates keep the speedup within 6\% of its unforced value, whereas a network frozen at the onset of the forcing loses up to 25\% but still removes most of the outer iterations, which indicates that the model has learned a transferable local mapping rather than its training trajectory. In parallel, the cost of the model decreases with the number of ranks, and the guess quality is insensitive to the domain decomposition.

These results also show that the classical speedup alone can misrepresent the practical benefit. Two configurations with similar classical speedups can differ by more than a factor of two in effective speedup, and the gap between the two metrics grows as the solver becomes cheaper, on small meshes or at large rank counts. Reporting the effective speedup and the amortization factor alongside the classical speedup would make the published accelerations comparable.

The main limitations, discussed in \cref{sec:discussion:limitations}, are the restriction to laminar flows and the receptive field of the cell-local model, which reduces the share of the bound recovered beyond $\mathrm{Co} = 4$. The extension to turbulent and industrial configurations is the main next step, together with stencil-based inputs and a more accurate flux correction.

\newpage

\appendix
\section{Ablation study of the input features}
\label{app:ablation}
\begin{figure}
    \centering
\includegraphics[width=0.99\linewidth]{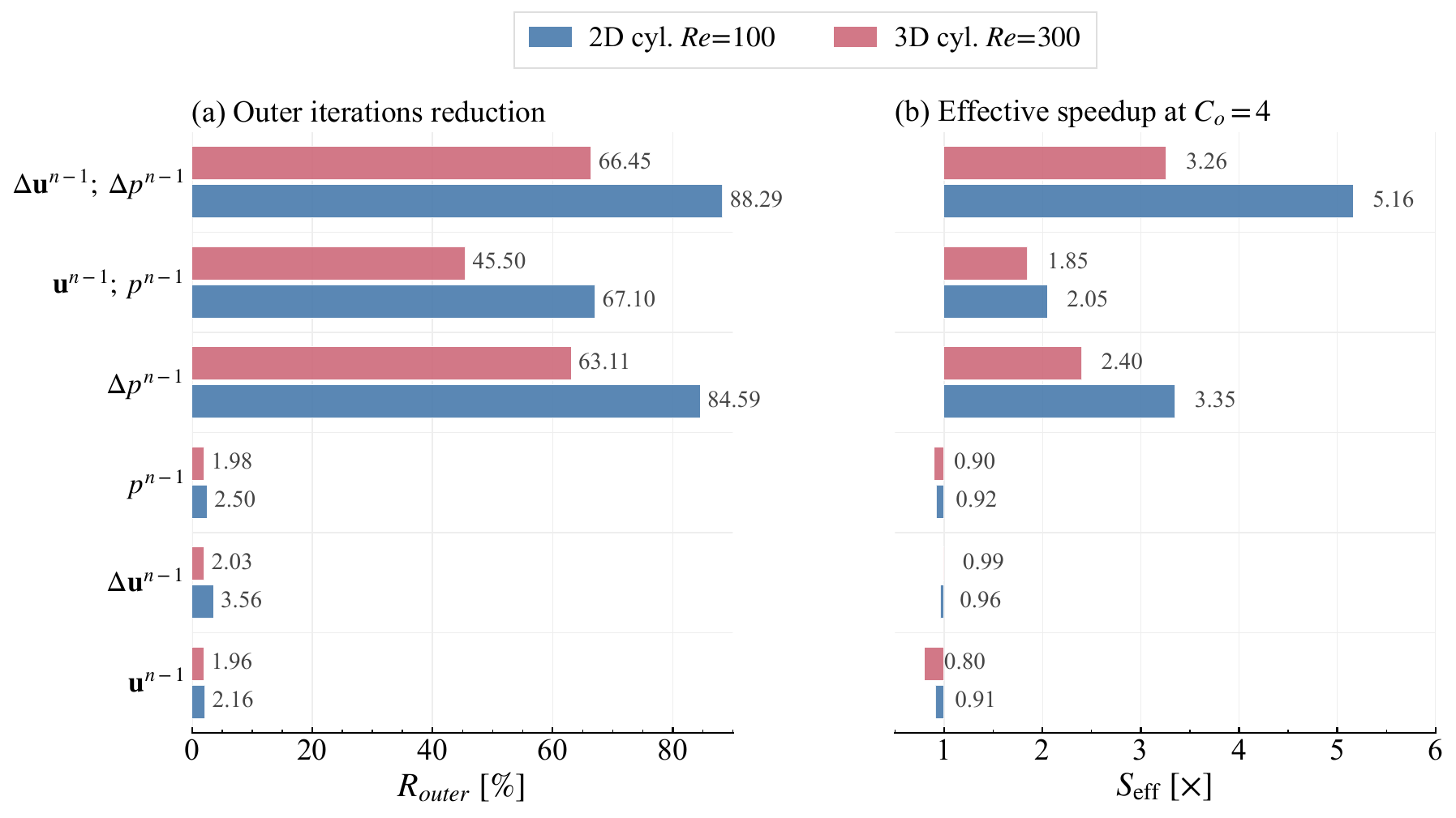}
    \caption{Ablation study of the input features of the network for the 2D cylinder ($Re = 100$) and the 3D cylinder ($Re = 300$) at $\mathrm{Co} = 4$, over half of the measurement window. (a)~Reduction of the number of outer iterations $R_{\mathrm{outer}}$. (b)~Effective speedup $S_{\mathrm{eff}}$. Each row gives the input features of the model, which predicts the fields it receives.}
    \label{fig:ablationStudy}
\end{figure}

\Cref{fig:ablationStudy} compares the full model, whose input and output are the increments of velocity and pressure (\cref{eq:mlp_input,eq:mlp_output}), with five variants that differ in their input features. Each variant predicts the field it receives: a model fed with $\mathbf{u}^{n-1}$ or $\Delta \mathbf{u}^{n-1}$ predicts the velocity, a model fed with $p^{n-1}$ or $\Delta p^{n-1}$ predicts the pressure, and the field that is not predicted keeps the standard guess.

The pressure carries most of the gain. Predicting the pressure increment alone already reduces the number of outer iterations by 84.59\% in 2D and 63.11\% in 3D, close to the 88.29\% and 66.45\% of the full model, whereas predicting the velocity alone, in either form, removes less than 4\% of them and yields $S_{\mathrm{eff}} < 1$, since the cost of the model is then not recovered. This hierarchy agrees with the upper bounds of \cref{sec:results:bounds}, in which the exact pressure alone already provides a large share of the attainable speedup. Adding the velocity increment raises $R_{\mathrm{outer}}$ by only about 3.5 points in both cases, but $S_{\mathrm{eff}}$ from 3.35 to 5.16 in 2D and from 2.40 to 3.26 in 3D, because the $1/(1 - R_{\mathrm{outer}})$ dependence of \cref{sec:results:ml_vs_bound} amplifies a small reduction more strongly when $R_{\mathrm{outer}}$ is already high.

The form of the input matters as much as the field. With the absolute fields, $R_{\mathrm{outer}}$ falls to 67.10\% in 2D and 45.50\% in 3D, and the absolute pressure alone brings almost no gain. Unlike a field value, which recurs twice per shedding period and is therefore ambiguous for a cell-local model without memory, the increment also carries the direction of change, and it varies over a narrower range than the fields, which are dominated by the mean flow.

\section{Sensitivity to the safety factors $\alpha$ and $\beta$}
\label{app:alpha}
\Cref{tab:sensitivity} reports the sensitivity of \texttt{DeepLPIMPLE} to the safety factors $\alpha$ (continuity) and $\beta$ (momentum) of the acceptance criterion. The factor $\beta$ has no effect, because the learned guess reduces the momentum residual by more than 90\% at every time step, so that the acceptance depends only on the continuity residual, which the guess reduces less (\cref{sec:results:guess}). Values of $\alpha$ below one, in contrast, reject guesses that still start closer to the solution than the standard guess, and the acceptance rate falls from 100\% at $\alpha = 0.9$ to 44.72\% at $\alpha = 0.5$. When every guess is rejected ($\alpha = 0.1$), the loss is limited to the cost of the model, with $S_{\mathrm{eff}} = 0.96$. These results justify the choice $\alpha = \beta = 1$ in all the other runs.

\begin{table}
    \centering
    \small
    \caption{Sensitivity of \texttt{DeepLPIMPLE} to the safety factors $\alpha$ and $\beta$ of the acceptance criterion for the 2D cylinder on the 200\,k mesh at $\mathrm{Co} = 4$. Each value of $\alpha$ was tested with $\beta = 1$, 0.9, 0.5, and 0.1; the acceptance rate and $R_{\mathrm{outer}}$ did not depend on $\beta$, and $S_{\mathrm{eff}}$ is given as the range over the four values of $\beta$.}
    \label{tab:sensitivity}
    \begin{tabular}{cccc}
    \toprule
    $\alpha$ & Acceptance rate (\%) & $R_{\mathrm{outer}}$ (\%) & $S_{\mathrm{eff}}$ \\
    \midrule
    1   & 100   & 88.23 & 5.07 to 5.12 \\
    0.9 & 100   & 88.23 & 5.08 to 5.16 \\
    0.5 & 44.72 & 37.26 & 1.62 to 1.67 \\
    0.1 & 0     & 0     & 0.95 to 0.97 \\
    \bottomrule
    \end{tabular}
\end{table}

\section{Performance at all Courant numbers}
\label{app:allResults}
\Cref{tab:ML_perfAll} extends \cref{tab:ML_performance} to all the Courant numbers tested, with the same notation. The values after $\pm$ are the standard deviations of $S$ and $S_{\mathrm{eff}}$ over 10 runs, and the trends with the mesh size and the Courant number are discussed in \cref{sec:results:speedup}.

\begin{table}
    \centering
    \small
    \caption{Performance of \texttt{DeepLPIMPLE} at all the Courant numbers tested. The notation is that of \cref{tab:ML_performance}, and the values after $\pm$ are the standard deviations of $S$ and $S_{\mathrm{eff}}$ over 10 runs.}
    \label{tab:ML_perfAll}
    \setlength{\tabcolsep}{5pt}
    \begin{tabular}{lccccccc}
    \toprule
    \textbf{Case} & $\mathrm{Co}$ & $S$ & $S_{\mathrm{eff}}$ & $F$ & $\tau^{*}$ & $\eta$ (\%) & $R_{\mathrm{outer}}$ (\%) \\
    \midrule
    \multicolumn{8}{l}{\textit{2D cylinder, $Re = 100$}} \\
    \midrule
    12\,k cells & 1 & $3.23 \pm 0.085$ & $1.19 \pm 0.050$ & 0.77 & 10 & 16.68 & 72.16 \\
    12\,k cells & 2 & $3.57 \pm 0.092$ & $1.40 \pm 0.066$ & 0.60 & 8 & 9.81 & 72.79 \\
    12\,k cells & 4 & $2.40 \pm 0.086$ & $1.28 \pm 0.054$ & 0.63 & 8 & 11.79 & 55.07 \\
    12\,k cells & 6 & $2.00 \pm 0.091$ & $1.24 \pm 0.041$ & 0.61 & 8 & 6.45 & 50.81 \\
    12\,k cells & 8 & $1.92 \pm 0.085$ & $1.25 \pm 0.055$ & 0.58 & 8 & 6.04 & 48.37 \\
    12\,k cells & 10 & $1.86 \pm 0.074$ & $1.17 \pm 0.089$ & 0.70 & 7 & 5.87 & 45.03 \\
    \midrule
    50\,k cells & 1 & $4.06 \pm 0.094$ & $2.16 \pm 0.047$ & 0.28 & 2 & 4.39 & 75.62 \\
    50\,k cells & 2 & $5.30 \pm 0.165$ & $2.62 \pm 0.037$ & 0.24 & 2 & 3.51 & 82.83 \\
    50\,k cells & 4 & $4.41 \pm 0.154$ & $2.55 \pm 0.041$ & 0.21 & 3 & 1.82 & 77.87 \\
    50\,k cells & 6 & $3.10 \pm 0.120$ & $2.11 \pm 0.037$ & 0.22 & 3 & 1.56 & 68.63 \\
    50\,k cells & 8 & $2.69 \pm 0.155$ & $2.01 \pm 0.047$ & 0.20 & 3 & 1.29 & 61.83 \\
    50\,k cells & 10 & $2.25 \pm 0.081$ & $1.82 \pm 0.015$ & 0.18 & 2 & 1.13 & 53.66 \\
    \midrule
    200\,k cells & 1 & $5.95 \pm 0.075$ & $2.64 \pm 0.048$ & 0.25 & 1 & 4.42 & 81.77 \\
    200\,k cells & 2 & $6.10 \pm 0.085$ & $3.84 \pm 0.070$ & 0.12 & 1 & 2.52 & 85.67 \\
    200\,k cells & 4 & $7.41 \pm 0.026$ & $5.12 \pm 0.062$ & 0.07 & 1 & 1.58 & 88.23 \\
    200\,k cells & 6 & $6.13 \pm 0.035$ & $4.80 \pm 0.089$ & 0.05 & 1 & 1.02 & 85.26 \\
    200\,k cells & 8 & $5.29 \pm 0.083$ & $4.41 \pm 0.082$ & 0.05 & 1 & 1.00 & 78.99 \\
    200\,k cells & 10 & $5.18 \pm 0.022$ & $4.30 \pm 0.094$ & 0.05 & 1 & 0.77 & 74.63 \\
    \midrule
    \multicolumn{8}{l}{\textit{3D cylinder, $Re = 300$}} \\
    \midrule
    630\,k cells & 1 & $2.55 \pm 0.047$ & $2.17 \pm 0.024$ & 0.11 & 1 & 3.11 & 59.13 \\
    630\,k cells & 2 & $3.18 \pm 0.052$ & $2.74 \pm 0.028$ & 0.07 & 1 & 1.99 & 70.79 \\
    630\,k cells & 4 & $3.31 \pm 0.055$ & $3.05 \pm 0.032$ & 0.04 & 1 & 1.39 & 65.52 \\
    630\,k cells & 6 & $2.17 \pm 0.044$ & $2.06 \pm 0.024$ & 0.05 & 1 & 1.26 & 50.88 \\
    630\,k cells & 8 & $1.52 \pm 0.035$ & $1.45 \pm 0.015$ & 0.09 & 1 & 1.24 & 22.44 \\
    630\,k cells & 10 & $1.21 \pm 0.022$ & $1.18 \pm 0.012$ & 0.12 & 1 & 1.18 & 16.47 \\
    \bottomrule
    \end{tabular}
\end{table}

\section{Breakdown of the cost of the model}
\label{app:costs}
\begin{figure}
    \centering
    \includegraphics[width=0.95\linewidth]{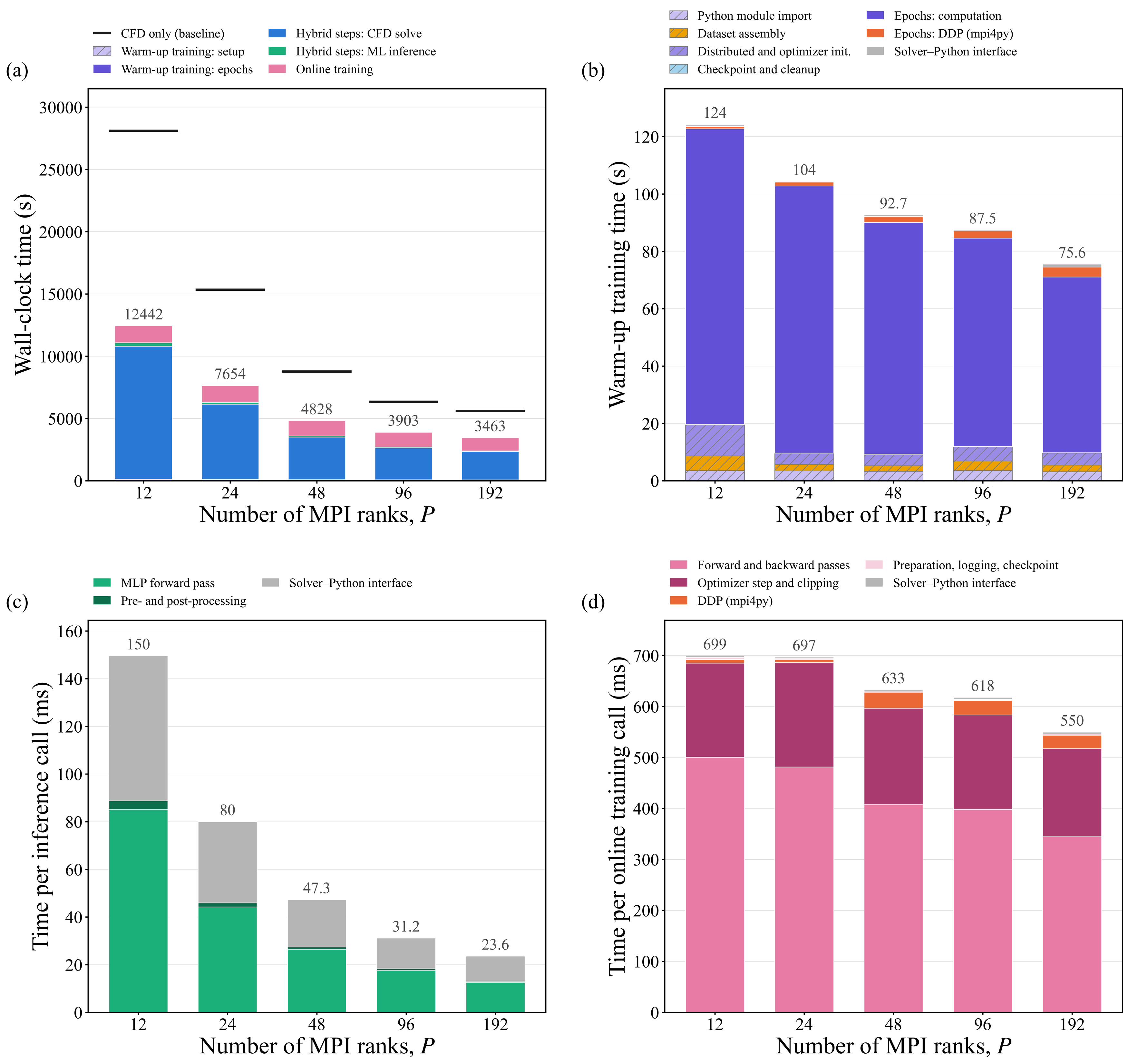}
    \caption{Cost breakdown of \texttt{DeepLPIMPLE} as a function of the number of MPI ranks for the 3D cylinder (fine mesh, 1.94\,M cells) at $\mathrm{Co} = 4$. (a)~Wall-clock time of the hybrid run and of the baseline (horizontal bars). (b)~Warm-up training time. (c)~Time per inference call. (d)~Time per online training call.}
    \label{fig:costBreakdown}
\end{figure}

\Cref{fig:costBreakdown} details the cost of \texttt{DeepLPIMPLE} in the 3D scalability runs of \cref{sec:results:scalability}.

\printcredits

\section*{Funding sources}
This project was funded by the Mitacs Accelerate program (project no.\ IT46960) in partnership with Tensoris Inc. and by the Natural Sciences and Engineering Research Council of Canada (NSERC/BESC D). Primary computing resources were provided by the Digital Research Alliance of Canada on the Nibi cluster (MO).

\section*{Acknowledgments}
The authors thank Tensoris Inc. for their financial support, research collaboration, and dedicated computing resources. The authors also gratefully acknowledge Frédérik Chan for helpful discussions and feedback on this work.

\section*{Declaration of generative AI and AI-assisted technologies in the manuscript preparation process}
During the preparation of this work, the authors used Copilot in order to improve readability and language. After using this tool, the authors reviewed and edited the content as needed and take full responsibility for the content of the published article.

\bibliographystyle{cas-model2-names}

\bibliography{references}
\end{document}